\documentclass[letterpaper]{article} 
\makeatletter
\let\aaai@orig@addcontentsline\addcontentsline
\makeatother
\usepackage[preprint]{aaai2027}  
\usepackage[hyphens]{url}  
\usepackage{graphicx} 
\usepackage{natbib}  
\usepackage{caption} 
\usepackage{algorithm}
\usepackage{algorithmic}

\usepackage{newfloat}
\usepackage{listings}
\usepackage{lstlinebgrd}
\usepackage{amsmath}
\usepackage{amssymb}
\usepackage{colortbl}
\usepackage{makecell}
\usepackage{multirow}
\usepackage{array}
\usepackage{tabularx}
\usepackage{siunitx}
\usepackage{xspace}
\usepackage{booktabs}
\usepackage{tcolorbox}

\providecommand{\texorpdfstring}[2]{#1}
\providecommand{\nolinkurl}[1]{\url{#1}}

\DeclareCaptionStyle{ruled}{labelfont=normalfont,labelsep=colon,strut=off} 
\floatstyle{ruled}
\newfloat{listing}{tb}{lst}{}
\floatname{listing}{Listing}

\NewDocumentCommand{\todo}
{ mO{} }{\textcolor{magenta}{\textsuperscript{\textit{TODO}}\textsf{\textbf{\small[#1]}}}}
\NewDocumentCommand{\rev}{m}{#1}
\NewDocumentCommand{\workname}{}{\rev{QiMeng-KernelAgent}\xspace}
\NewDocumentCommand{\worknamen}{}{\rev{QiMeng-KernelAgent}}

\definecolor{codebackground}{HTML}{F7F8FA}
\definecolor{codeframe}{HTML}{CBD2D9}
\definecolor{codekeyword}{HTML}{005CC5}
\definecolor{codetype}{HTML}{6F42C1}
\definecolor{codeconstant}{HTML}{B31D28}
\definecolor{codecomment}{HTML}{22863A}
\definecolor{codestring}{HTML}{B31D28}
\definecolor{codefield}{HTML}{0B7285}
\definecolor{codelinenumber}{HTML}{6A737D}
\definecolor{codediffdelete}{HTML}{FFE8E8}
\definecolor{codediffadd}{HTML}{E6FFEC}

\lstdefinelanguage{PlanDSL}{
  sensitive=true,
  alsoletter={_},
  morekeywords=[1]{plan,kernel,execution,parallel,for,if,in,on,blocks,tiles,async,load,wait,compute,store,from,to},
  morekeywords=[2]{Clusters,Cores,GlobalMemory,ClusterMemory,CoreMemory,Registers,MatrixUnit,GeneralUnit},
  morekeywords=[3]{true,false},
  keywordstyle=[1]\color{codekeyword}\bfseries,
  keywordstyle=[2]\color{codetype}\bfseries,
  keywordstyle=[3]\color{codeconstant}\bfseries,
  morecomment=[l]{//},
  morecomment=[l]{\% },
  morestring=[b]"
}

\lstdefinelanguage{FPAReport}{
  sensitive=true,
  alsoletter={_},
  morekeywords=[1]{estimated_total_time,lower_bound_time,avoidable_time,global_load_bytes,global_store_bytes,reload_bytes,materialization_bytes,max_parallel_tasks,max_waves,wait_bubble,resource_queue_bubble,plan_valid},
  morekeywords=[2]{true,false},
  keywordstyle=[1]\color{codefield}\bfseries,
  keywordstyle=[2]\color{codeconstant}\bfseries
}

\lstdefinelanguage{PromptSpec}{
  sensitive=true,
  alsoletter={_},
  morekeywords=[1]{SYSTEM,INPUT,OUTPUT,REQUIREMENTS},
  morekeywords=[2]{plan,fpa,operator,workloads,hardware,previous_plan,feedback,history,dimension,bottleneck,evidence,revision_direction,preserve,failures,scope,baseline,candidate,facts,verdict,checks,category,dsl_evidence,cuda_evidence,blockers,timing,profile,decision,affected_dsl,physical_mapping,semantic_risks,history_best,measurement,recommendation},
  morekeywords=[3]{pass,fail,stop,within_dsl,requires_dsl_deviation},
  keywordstyle=[1]\color{codekeyword}\bfseries,
  keywordstyle=[2]\color{codefield}\bfseries,
  keywordstyle=[3]\color{codeconstant}\bfseries,
  morecomment=[l]{\#},
  morestring=[b]"
}

\lstdefinestyle{mystyle}{
  basicstyle=\ttfamily\scriptsize,
  backgroundcolor=\color{codebackground},
  keywordstyle=\color{codekeyword}\bfseries,
  commentstyle=\color{codecomment}\itshape,
  stringstyle=\color{codestring},
  identifierstyle=\color{black},
  numbers=left,
  numberstyle=\tiny\color{codelinenumber},
  xleftmargin=2em,
  framexleftmargin=2em,
  numbersep=7pt,
  aboveskip=\medskipamount,
  belowskip=\medskipamount,
  breakatwhitespace=false,
  breaklines=true,
  captionpos=b,
  keepspaces=true,
  showspaces=false,
  showstringspaces=false,
  showtabs=false,
  tabsize=2,
  columns=fullflexible,
  frame=single,
  rulecolor=\color{codeframe},
  framerule=0.4pt,
  framesep=4pt
}

\makeatletter
\newif\iflstDiffLineMatch
\newcommand{\lstDiffContains}[1]{%
  \lstDiffLineMatchfalse
  \edef\lstDiffCurrent{\number\value{lstnumber}}%
  \@for\lstDiffLine:=#1\do{%
    \ifnum\lstDiffCurrent=\lstDiffLine\relax
      \lstDiffLineMatchtrue
    \fi
  }%
}
\newcommand{\lstDiffBackground}[2]{%
  \lstDiffContains{#1}%
  \iflstDiffLineMatch
    \color{codediffdelete}%
  \else
    \lstDiffContains{#2}%
    \iflstDiffLineMatch
      \color{codediffadd}%
    \else
      \color{codebackground}%
    \fi
  \fi
}
\newcommand{\appendixtoc}{%
  \@starttoc{toc}%
}
\makeatother

\title{QiMeng-KernelAgent: Closing the Feedback--Action Loop \\ for High-Performance Kernel Generation}

\author{
    \rev{Wenyi Li\textsuperscript{\rm 1,\rm 2},
    Shaohui Peng\textsuperscript{\rm 1,\rm 2}\corresponding,
    Jiangwei Liu\textsuperscript{\rm 1,\rm 2},
    Rulan Ai\textsuperscript{\rm 1,\rm 2},
    Yuanbo Wen\textsuperscript{\rm 3},}\\
    \rev{Pucheng Dang\textsuperscript{\rm 1},
    Qi Guo\textsuperscript{\rm 3},
    Yunji Chen\textsuperscript{\rm 2,\rm 3},
    Ling Li\textsuperscript{\rm 1,\rm 2}}\corresponding
}
\affiliations{
    \rev{\textsuperscript{\rm 1}Institute of Software, Chinese Academy of Sciences}\\
    \rev{\textsuperscript{\rm 2}University of Chinese Academy of Sciences}\\
    \rev{\textsuperscript{\rm 3}Institute of Computing Technology, Chinese Academy of Sciences}\\
    \rev{liwenyi2023@iscas.ac.cn, pengshaohui@iscas.ac.cn, liling@iscas.ac.cn}
}

\begin{document}

\maketitle
\thispagestyle{plain}

\begin{abstract}
High-performance GPU kernels are critical to modern AI systems, yet their development traditionally requires substantial hardware expertise. Recent large language model (LLM) agents can generate, validate, and optimize kernels using runtime and profiling feedback, but performance optimization remains token-intensive and often falls far short of expert practice. We find that the central bottleneck is a broken feedback--action loop: hardware profiles expose execution symptoms but do not provide a reliable causal mapping to bottlenecks or actionable program revisions. Consequently, existing agents largely perform black-box trial-and-error over an enormous, coupled CUDA optimization space, leading to redundant iterations and high token consumption.
We propose \worknamen, a dual-layer closed-loop framework that aligns performance feedback with targeted optimization actions. Its upper layer introduces PlanDSL, a domain-specific language that explicitly represents parallel decomposition, dataflow, and pipeline structure in a unified hardware-execution space. A Formal Performance Analyzer deterministically models data movement, computation, resource utilization, and pipeline overlap, enabling agents to diagnose structural bottlenecks and iteratively refine execution plans. Its lower layer freezes the optimized PlanDSL program and reliably lowers it into efficient CUDA implementations while preserving freedom for hardware-specific realization.
Across kernels from FlashInferBench and KernelBench on NVIDIA A800 and H100 GPUs, \workname achieves geometric-mean speedups of up to 5.24$\times$ over expert libraries and outperforms the strongest kernel agents by up to 2.64$\times$. On a DSA kernel optimization task, \workname reduces token consumption by 87.9\% while delivering 1.62$\times$ the speedup of the strongest baseline.
\end{abstract}

\section{Introduction}
\label{sec:introduction}

\begin{figure}[t]
    \centering
    \includegraphics[width=1\linewidth]{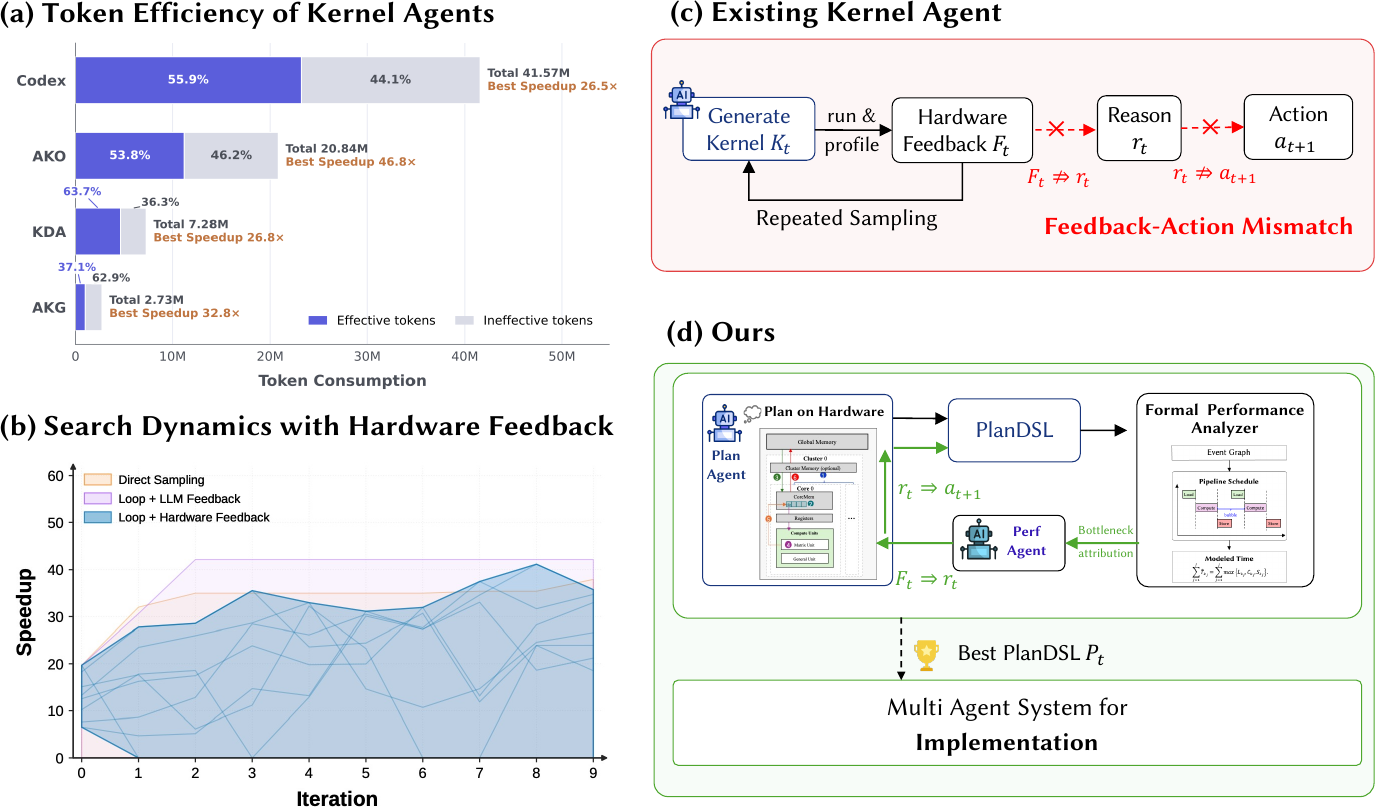}
\caption{
(a) Existing kernel agents waste tokens on ineffective exploration.
(b) Hardware feedback alone provides limited guidance for search.
(c) Existing kernel agents struggle to translate hardware feedback into reliable actions, reducing iterative optimization to repeated sampling.
(d) \workname restores the feedback--action loop \rev{via PlanDSL-centered planning and implementation.}
}
    \label{fig:teaser}
\end{figure}

High-performance GPU kernels are critical to modern AI systems but traditionally require substantial human expertise.
LLM agents with loop engineering can now generate, debug, and optimize kernels with hardware feedback~\cite{zhang2025cudaforge,dai2026cudaagent}, yet stable performance optimization remains costly and far below expert~\cite{lange2025towards,li2026cudahercules}.
Figure~\ref{fig:teaser}(a) quantifies this inefficiency on a DeepSeek Sparse Attention (DSA) kernel optimization case: despite containing only $\sim$300  lines of code, optimizing this single kernel consumes up to 41.57M tokens ($\sim$45\$), while 44.1\% of the consumed tokens fail to contribute to the final speedup, \rev{indicating repeated ineffective exploration.}

To understand why repeated agent iterations do not consistently translate into performance gains, we examine a representative CudaForge~\cite{zhang2025cudaforge} optimization trace under three search strategies: direct sampling, LLM-only feedback, and LLM with hardware feedback.
Figure~\ref{fig:teaser}(b) shows that the candidate region explored by \emph{LLM + Hardware Feedback} largely overlaps with those explored by the other two strategies, without forming a consistently advancing or dominant search frontier.
Thus, hardware feedback changes individual candidates but does not provide a reliable optimization direction.
To investigate this behavior, we analyze the workflow commonly adopted by existing kernel agents: execute each candidate, validate correctness, collect runtime and hardware profiles, and return this evidence to the LLM for another revision~\cite{zhang2025cudaforge,dai2026cudaagent,zhu2026qimengkernel,qimengattention,cao2026ksearch,han2026egg}.
This workflow operates over an enormous and highly coupled CUDA optimization space.
With \(n\) coupled decisions and \(k\) choices per decision, the search space grows \(\Theta(k^n)\)~\cite{schoonhoven2022benchmarking}.
However, combinatorial size alone does not explain this behavior: profiles report hardware symptoms without an actionable inverse mapping to performance-improving revisions.
The loop breaks at two stages illustrated in Figure~\ref{fig:teaser}(c).
First, \emph{feedback does not reliably identify a cause}: the same profiling symptom can arise from multiple coupled execution decisions.
For example, low occupancy may result from tile size, pipeline depth, register pressure, shared-memory usage, or parallel mapping.
Second, \emph{a diagnosis does not reliably determine an action}: even when an agent proposes a plausible cause, the diagnosis does not specify which program decision should be changed, how it should be changed, or whether that change will improve end-to-end performance.
Consequently, existing agents use feedback mainly to evaluate candidates rather than derive targeted actions, reducing \rev{it} to black-box trial-and-error over a combinatorial space \rev{instead of} a closed generation--perception--optimization loop.

Our key insight is that kernel optimization requires a closed loop: diagnose execution bottlenecks and their causes from hardware observations, then derive next optimization actions that improve the kernel.
The evolution from conventional attention kernels to the FlashAttention series provides supporting evidence: successive performance gains have come from identifying hardware bottlenecks and reorganizing execution around them~\cite{dao2022flashattention,dao2024flashattention2,shah2024flashattention3,zadouri2026flashattention4}.
To close the same loop, a kernel agent must connect program behavior, measured hardware symptoms, bottleneck diagnosis, and corrective optimization actions.
For example, when a kernel fails to hide memory latency, human experts link serialized load--compute execution to memory stalls, diagnose a pipeline bubble, and introduce asynchronous prefetching and double buffering.
Therefore, closing this loop requires a unified hardware-execution space that maps code into its parallelism, data movement, and pipeline behavior.
These behaviors must also be analyzed quantitatively, enabling the agent to identify bottlenecks, attribute them to specific design decisions, and derive targeted optimization actions.

To address these challenges, we propose \worknamen, a dual-layer closed-loop planning and implementation framework for high-performance kernel generation.
\workname introduces two key components into kernel agents: \emph{PlanDSL}, a domain-specific language for describing an algorithm's hardware execution flow, and a \emph{Formal Performance Analyzer} (FPA) designed specifically for PlanDSL.
PlanDSL captures parallel decomposition, dataflow, and pipeline structure at an abstract level, establishing a unified hardware-execution space in which agents generate and optimize programs that describe an algorithm's intended execution behavior rather than low-level implementation details.
Given a PlanDSL program, the FPA deterministically analyzes its execution behavior and estimates its performance by modeling data movement, computation, resource utilization, and pipeline overlap.
Together, PlanDSL and the FPA enable agents to perform closed-loop optimization within a unified hardware-execution space. 
Specifically, \workname adopts a two-layer architecture, as illustrated in Figure~\ref{fig:teaser}(d). In the upper layer, the Plan Agent and the Performance Agent form a closed loop around PlanDSL and the FPA, iteratively generating, analyzing, and refining the hardware execution plan. 
In the lower layer, the optimized PlanDSL program is lowered into concrete CUDA code, \rev{then verified and tuned on target hardware.}


Our contributions are summarized as follows:
\begin{itemize}
\item \textbf{Diagnosis of the true optimization bottleneck.}
We identify the essential problem behind the large token cost and limited speedup of existing kernel agents: a broken feedback--action loop, where profiles reveal symptoms but not causal diagnoses or actionable revisions, so optimization collapses into \rev{repeated best-so-far sampling.}
\item \textbf{\rev{Dual-layer closed-loop optimization.}}
\rev{We propose \worknamen, which pairs PlanDSL with formal performance analysis to close a plan-level feedback--action loop before code generation, while limiting hardware-guided search to plan-preserving lowering.}


\item \textbf{Extensive evaluation.} 
Compared with the corresponding expert libraries, \workname achieves geometric-mean speedups of \(5.24\times\) and \(4.40\times\) over FlashInfer on A800 and H100, respectively, and \(1.77\times\) and \(1.53\times\) over torch.compile on KernelBench. Compared with the strongest state-of-the-art kernel agent, \workname improves performance by \(1.37\times\) and \(2.64\times\) on FlashInferBench, and by \(1.32\times\) and \(1.50\times\) on KernelBench. On the DSA task, compared with the strongest baseline, \workname reduces token consumption by \(87.9\%\) while delivering \(1.62\times\) the speedup.

\end{itemize}

\section{Related Work}
\label{sec:related}

\paragraph{Feedback-guided kernel optimization.}
CudaForge~\cite{zhang2025cudaforge} iteratively revises CUDA kernels using
correctness, latency, and Nsight Compute feedback. PRAGMA~\cite{lei2025pragma}
combines profiling semantics with verification results and optimization
history, while KernelPro~\cite{gai2026kernelpro} couples semantic
micro-profiling with domain-adapted MCTS over measured candidates.
CUDA-LLM~\cite{chen2025cudallm} uses empirical correctness and latency for
feature search and reinforcement, whereas CUDA Agent~
\cite{dai2026cudaagent} improves the generation policy through data synthesis,
a skill-augmented environment, and agentic reinforcement learning.
KDA~\cite{kda2026} and AKO~\cite{ako2026} provide practical workflows for
agent-based kernel development and optimization. These systems strengthen
diagnosis, search, generation policies, or agent infrastructure, but generally
apply feedback directly to code candidates or search state without explicitly
separating structural plan revision from low-level realization.

\paragraph{Plan-guided search and execution representations.}
K-Search~\cite{cao2026ksearch} co-evolves a world model over optimization hypotheses, attempted implementations, and observed outcomes. QiMeng-GEMM~\cite{zhou2025qimenggemm} organizes GEMM
optimization techniques through adaptive meta-prompts and searches their
combinations, while EGG~\cite{han2026egg} separates algorithmic structure
design from hardware-specific tuning. AKG Kernel Agent~\cite{du2025akg}
introduces a Unified Sketch between its Designer and multi-backend Coder.
QiMeng-TensorOp~\cite{zhang2025qimengtensorop} generates primitive-level
operators from hardware information and tunes their implementations with
LLM-assisted MCTS. Other structured representations support macro-level
strategy design in QiMeng-Kernel~\cite{zhu2026qimengkernel},
reference-guided reconstruction in CuBridge~\cite{ma2026cubridge}, and
compiler-checked data-flow constraints in ARGUS~\cite{mai2026argus}.
QiMeng-Attention~\cite{qimengattention} further uses an intermediate language
to describe attention data movement and tensor computation. \workname
uses PlanDSL as a shared representation for structural evaluation, plan
revision, and constrained implementation, separating high-level
optimization from low-level tuning and aligning feedback with the decisions it
updates. 
\section{Method}
\label{sec:method}

\begin{figure*}[t]
    \centering
    \includegraphics[width=0.9\linewidth]{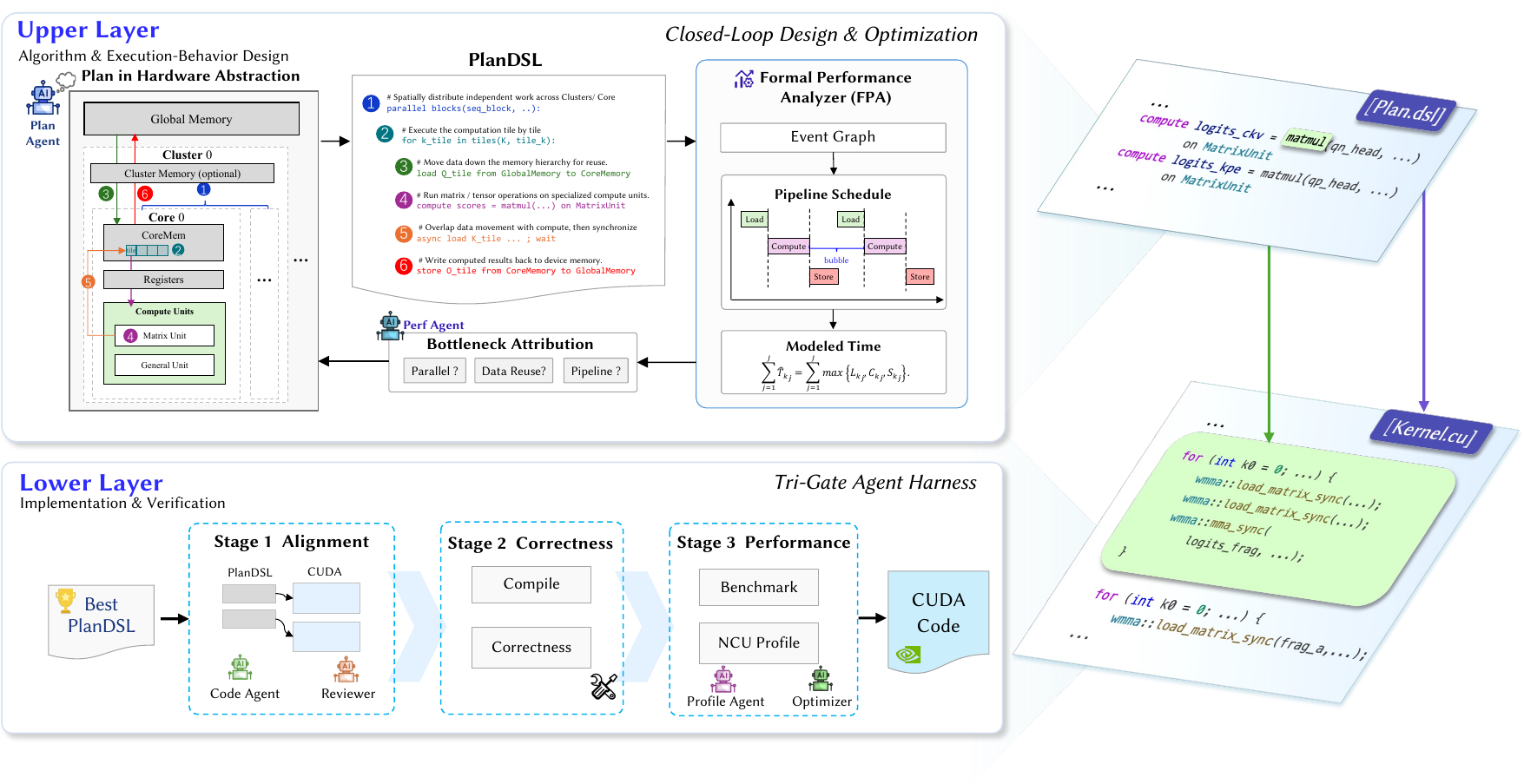}
    \caption{\textbf{Overview of \worknamen.} The Upper Layer performs iterative search over PlanDSL programs guided by Formal Performance Analyzer (FPA), while the Lower Layer instantiates the resulting PlanDSL as verified, optimized CUDA via a Tri-Gate Agent Harness.}
    \label{fig:main}
\end{figure*}



\subsection{Overview}






Given an operator contract and hardware description, \workname separates kernel generation into two layers, as shown in Figure~\ref{fig:main}: the \emph{Upper Layer} searches for the algorithm and execution behavior, while the \emph{Lower Layer} realizes the selected result as verified, optimized CUDA.
In this section, we first introduce PlanDSL and its representation of algorithm--hardware execution flows, followed by the Formal Performance Analyzer (FPA) for analyzing their performance. We then present the upper-level FPA-feedback-driven PlanDSL program optimization loop and the lower-level plan-aligned CUDA realization process.

\subsection{PlanDSL}
\label{sec:plandsl}

PlanDSL is a domain-specific language for describing an algorithm's hardware execution flow. It exposes spatial parallelism, data reuse, and time pipelining while leaving threads, warps, layouts, instructions, and physical synchronization to the Lower Layer.
PlanDSL targets an accelerator-independent hierarchy, as shown in the upper left in Figure~\ref{fig:main}.

As shown in Tab~\ref{tab:plandsl-primitives}, PlanDSL comprises a compact set of primitives to describe an operator's high-performance design intent and execution behavior on hardware. These primitives capture only plan-level semantics, leaving low-level implementation details unspecified.


\begin{table}[t]
\caption{PlanDSL primitives and exposed hardware execution information.}
\centering
\scriptsize
\setlength{\tabcolsep}{3pt}
\begin{tabular}{@{}p{0.18\columnwidth}p{0.37\columnwidth}p{0.35\columnwidth}@{}}
\toprule
\textbf{Category} & \textbf{Primitives} & \textbf{Exposed Information} \\
\midrule
\textbf{Partition} & \texttt{blocks}, \texttt{tiles} & Task ownership, local tiling, reuse scope \\
\textbf{Control} & \texttt{parallel}, \texttt{for}, \texttt{if} & Concurrency, traversal, static specialization \\
\textbf{Coord.} & \texttt{async}, \texttt{wait} & Completion, dependency, overlap \\
\textbf{Memory} & \texttt{load}, \texttt{store} & Traffic, memory scope, materialization \\
\textbf{Compute} & \texttt{compute ... on unit} & Mathematical work, abstract compute unit \\
\bottomrule
\end{tabular}
\label{tab:plandsl-primitives}
\end{table}

\subsection{Formal Performance Analyzer (FPA)}
\label{sec:fpa}

PlanDSL makes an algorithm's hardware execution flow explicit, but closed-loop optimization requires deterministic evidence about plan validity, execution behavior, and performance bottlenecks.
Given an operator definition \(O\), a PlanDSL program \(P_i\), a workload shape \(x\), and a hardware profile \(H\), the \emph{Formal Performance Analyzer} (FPA) validates the program, estimates its execution time, and produces source-linked structural feedback before CUDA generation.

\paragraph{Event-Based Performance Modeling.}
The FPA first binds symbolic dimensions to the target workload and performs fail-closed validation, rejecting programs with undefined objects, unsupported operations, incomplete outputs, illegal data ownership, or violations of hardware constraints.
For each valid program, it expands PlanDSL operations into an event graph \(\mathcal{E}\), where events represent data movement, computation, synchronization, and control-flow operations together with their dependencies and resource demands.
It then constructs a resource-aware pipeline schedule \(\mathcal{S}\):
{\small
\begin{equation}
(O,P_i,x,H)
\longrightarrow
\mathcal{E}
\longrightarrow
\mathcal{S}
\longrightarrow
\{L_k,C_k,S_k\}_k
\longrightarrow
\widehat{T}(P_i;x,H),
\label{eq:analysis-chain}
\end{equation}}
where \(L_k\), \(C_k\), and \(S_k\) denote the device-wide memory bound, compute bound, and schedule-derived time of kernel \(k\), respectively.
The schedule explicitly models resource contention, synchronization, asynchronous overlap, execution waves, and pipeline bubbles.

\paragraph{Modeled Time and Feedback.}
For each kernel, the FPA estimates
{\small
\begin{equation}
\widehat{T}_k=\max\{L_k,C_k,S_k\},
\qquad
\widehat{T}(P_i;x,H)
=
\sum_{j=1}^{J}\widehat{T}_{k_j},
\label{eq:plan-time}
\end{equation}}
where \(J\) is the number of kernel invocations in the PlanDSL program.
Beyond the scalar estimate, the FPA reports source-linked structural facts, including parallelism, execution waves, memory traffic, intermediate materialization, resource utilization, and pipeline bubbles.
These facts attribute performance bottlenecks to specific PlanDSL decisions in parallel decomposition, data reuse, and pipeline structure, providing deterministic feedback for the upper-level optimization loop.
Complete PlanDSL specifications, validity rules, and FPA event-cost formulations are provided in the Appendix.

\subsection{Feedback-Aligned PlanDSL Optimization}
\label{sec:upper-loop}

As shown in Figure~\ref{fig:main}, the Plan Agent, PlanDSL, FPA, and Performance Agent form a closed optimization loop.
Starting from a PlanDSL program \(P_i\), the FPA validates its execution flow and reports modeled time together with source-linked structural facts.
The Performance Agent attributes the dominant bottleneck to one of three plan-level dimensions: insufficient parallelism, ineffective data reuse, or inefficient pipelining.
Based on this attribution, the Plan Agent revises the corresponding PlanDSL decisions while preserving operator semantics, producing the next program \(P_{i+1}\):
{\small
\begin{equation}
P_i
\xrightarrow{\mathrm{FPA}}
F_i^P
\xrightarrow{\mathrm{Performance\ Agent}}
r_i^P
\xrightarrow{\mathrm{Plan\ Agent}}
P_{i+1},
\label{eq:upper-loop}
\end{equation}}
where \(F_i^P\) denotes the formal performance feedback and \(r_i^P\) the attributed bottleneck.

Each revised program is returned to the same FPA for validation and performance analysis.
This keeps generation, analysis, and optimization within the unified hardware-execution space defined by PlanDSL, allowing the loop to progressively improve parallel decomposition, dataflow, and pipeline structure before CUDA implementation.
After the iteration budget is exhausted, the valid program with the lowest modeled time over the target workloads is selected as the best PlanDSL program and passed to the lower layer.

\subsection{PlanDSL-Aligned CUDA Realization}
\label{sec:lower}

As shown in Figure~\ref{fig:main}, the Lower Layer realizes the best PlanDSL program through a three-stage agent harness.
The PlanDSL program remains fixed throughout this process, while CUDA-level implementation details are generated, verified, and optimized. \rev{Freezing the plan avoids shifting search spaces, aiding controlled convergence within budget.}

\paragraph{Stage 1: Alignment.}
The Code Agent generates a CUDA implementation from the selected PlanDSL program.
The Reviewer then checks whether the implementation preserves its planned parallel decomposition, dataflow, memory placement, synchronization, and pipeline structure.
Misaligned implementations are returned to the Code Agent for revision.

\paragraph{Stage 2: Correctness.}
Aligned implementations are compiled and tested against the reference operator over the target workloads.
Compilation errors and numerical mismatches are returned to the Code Agent for repair.

\paragraph{Stage 3: Performance.}
Correct implementations are benchmarked and profiled with NCU.
The Profile Agent analyzes the measured performance and profiling results, while the Optimizer improves CUDA-level details such as thread mapping, memory access, vectorization, instruction selection, and resource usage without changing the PlanDSL program.

Each revised implementation re-enters the three stages.
Only implementations that remain aligned and correct are compared by measured runtime, and the fastest candidate is returned as the final CUDA code.
Detailed agent prompts, verification rules, and search budgets for both layers are provided in the Appendix.
\section{Experiments}
\label{sec:experiments}


\subsection{Evaluation Setup}


\paragraph{Benchmarks and platforms.}
FlashInferBench contains challenging, production-oriented LLM inference subgraphs with specialized attention and normalization workloads, whereas KernelBench provides broad coverage of commonly used operators, including individual operators, fused operator chains, and complete computational graphs.
Due to limited resources, we evaluate \workname on fixed, representative subsets of them.
To ensure a fair and representative evaluation, we select tasks according to three principles: covering the major operator families and execution patterns in each benchmark, spanning diverse workload shapes and difficulty levels, and evaluating all methods on exactly the same tasks and inputs without using final performance as a selection criterion.
The resulting subsets include complex inference operators, individual operators, fused chains, and complete computational graphs; the exact tasks, workloads, and selection details are provided in the Appendix.
All generated kernels are evaluated on NVIDIA A800 and H100 GPUs.

\paragraph{Comparison baselines.}
We compare \workname against a comprehensive set of strong baselines spanning five categories: expert libraries, including FlashInfer and \texttt{torch.compile}; direct generation with leading frontier LLMs, including GPT-5.5, Claude Opus 4.8, and GLM-5.2; widely used coding-agent harnesses, including Codex, ClaudeCode, and OpenCode; recent state-of-the-art kernel-generation and optimization agents, including KDA~\cite{kda2026}, AKO~\cite{ako2026}, CUDA-LLM~\cite{chen2025cudallm}, CUDAForge~\cite{zhang2025cudaforge}, and AKG~\cite{du2025akg}; and the recent evolution-based kernel search method KSearch~\cite{cao2026ksearch}. \rev{All methods share identical tasks, inputs, and GPUs. All agents use GPT-5.5 as the base model. Each method runs until convergence under its own stopping criterion.}

%

\definecolor{sectiongray}{HTML}{ECECEC}
\definecolor{oursrow}{HTML}{ECEBFF}

\providecommand{\invalid}{}
\renewcommand{\invalid}{\textcolor{gray!65}{invalid}}
\providecommand{\napp}{}
\renewcommand{\napp}{\textcolor{gray!65}{N/A}}
\providecommand{\missing}{}
\renewcommand{\missing}{\textcolor{gray!65}{--}}

\providecommand{\best}{}
\renewcommand{\best}[1]{{\bfseries #1}}
\renewcommand{\second}[1]{\underline{#1}}

\providecommand{\speedup}{}
\renewcommand{\speedup}[1]{%
  \num[
    round-mode=places,
    round-precision=2,
    minimum-decimal-digits=2,
    number-mode=text,
    reset-text-series=false,
    reset-text-family=false
  ]{#1}\,$\times$%
}

\providecommand{\category}{}
\renewcommand{\category}[1]{%
  \multicolumn{5}{>{\columncolor{sectiongray}[0pt][0pt]}l}{%
      \textit{\textbf{#1}}%
    } \\
}

\begin{table}[t]
\centering
\caption{Geometric-mean speedup vs.\ FlashInfer (FlashInferBench) and \texttt{torch.compile} (KernelBench); \textbf{best}, \underline{second}. \rev{Valid tasks only (PyTorch Eager if no expert).}
}
\label{tab:fb_kb_geomean}
\small
\renewcommand{\arraystretch}{1.2}
\resizebox{\columnwidth}{!}{%
\begin{tabular}{lcccc}
\toprule
\multirow{2}{*}{\textbf{Method}}
  & \multicolumn{2}{c}{\textbf{A800}}
  & \multicolumn{2}{c}{\textbf{H100}} \\
\cmidrule(lr){2-3}\cmidrule(lr){4-5}
  & \textbf{FlashInferBench}
  & \textbf{KernelBench}
  & \textbf{FlashInferBench}
  & \textbf{KernelBench} \\
\midrule
\category{LLM-direct}
GPT-5.5
  & \speedup{2.337359} & \speedup{0.704717}
  & \speedup{0.772849} & \speedup{0.793981} \\
Claude-Opus-4.8
  & \speedup{1.829939} & \speedup{0.334016}
  & \speedup{0.728620} & \speedup{0.455464} \\
GLM-5.2
  & \speedup{1.680513} & \speedup{0.254785}
  & \speedup{1.199091} & \speedup{0.621532} \\
\cmidrule(lr){1-5}
\category{Official Harness}
Codex (GPT-5.5-xhigh)
  & \speedup{3.011735} & \speedup{1.106230}
  & \speedup{1.181744} & \speedup{0.955778} \\
OpenCode (GLM-5.2)
  & \speedup{2.979615} & \speedup{1.100234}
  & \speedup{1.360476} & \second{\speedup{1.020398}} \\
ClaudeCode (Opus 4.8)
  & \speedup{2.198434} & \speedup{0.910097}
  & \speedup{0.641957} & \speedup{0.475990} \\
\cmidrule(lr){1-5}
\category{Kernel Agent}
KDA
  & \speedup{3.138125} & \speedup{1.159375}
  & \second{\speedup{1.668229}} & \speedup{0.892438} \\
AKO
  & \second{\speedup{3.826476}} & \speedup{1.153923}
  & \speedup{1.085154} & \speedup{0.948588} \\
CUDA-LLM
  & \speedup{1.350538} & \speedup{1.169548}
  & \speedup{1.342201} & \speedup{0.585960} \\
CUDAForge
  & \speedup{1.944252} & \speedup{0.340374}
  & \speedup{1.297063} & \speedup{0.406711} \\
AKG
  & \speedup{2.133822} & \speedup{0.859568}
  & \speedup{1.184358} & \speedup{0.719259} \\
\cmidrule(lr){1-5}
\category{Evolve}
KSearch
  & \speedup{1.505476} & \second{\speedup{1.340883}}
  & \speedup{0.485002} & \speedup{0.641141} \\
\cmidrule(lr){1-5}
\category{Ours}
\rowcolor{oursrow}
\workname
  & \best{\speedup{5.244515}} & \best{\speedup{1.773908}}
  & \best{\speedup{4.402775}} & \best{\speedup{1.533737}} \\
\bottomrule
\end{tabular}%
}
\end{table}

\begin{figure}[ht]
    \centering
    \includegraphics[width=1\linewidth]{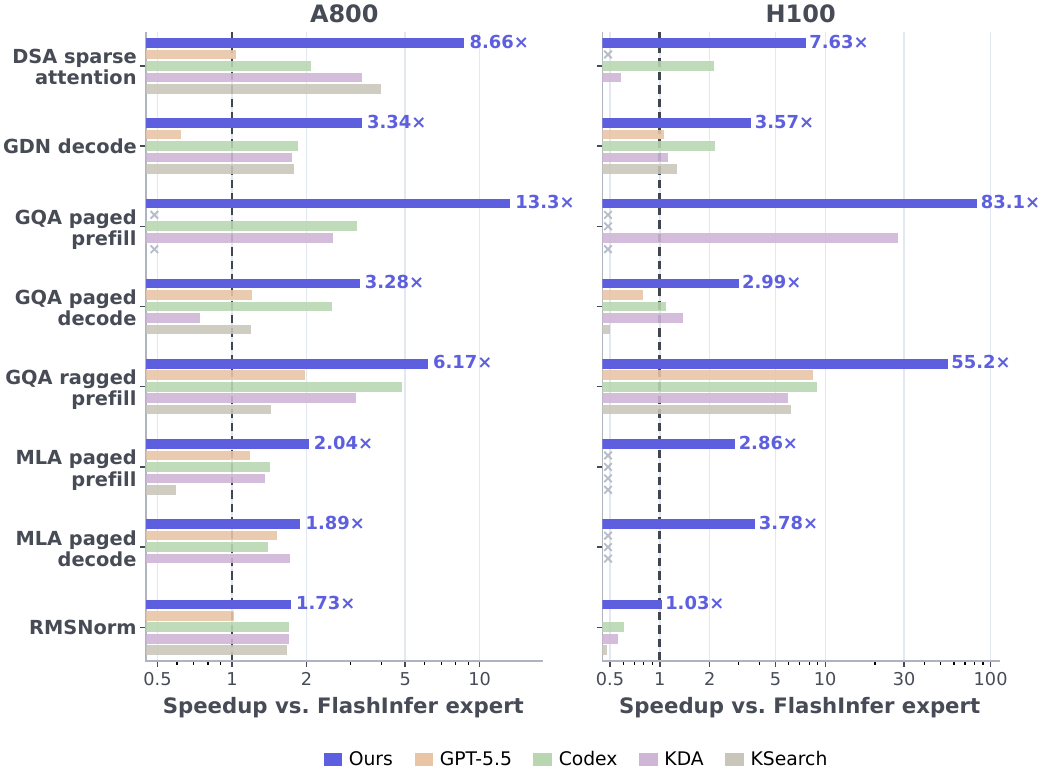}
    \caption{Speedup over the FlashInfer expert baseline across operator categories and NVIDIA GPUs.}
    \label{fig:flashinfer-relative}
\end{figure}

\begin{figure}[t]
    \centering
    \includegraphics[width=1.0\linewidth]{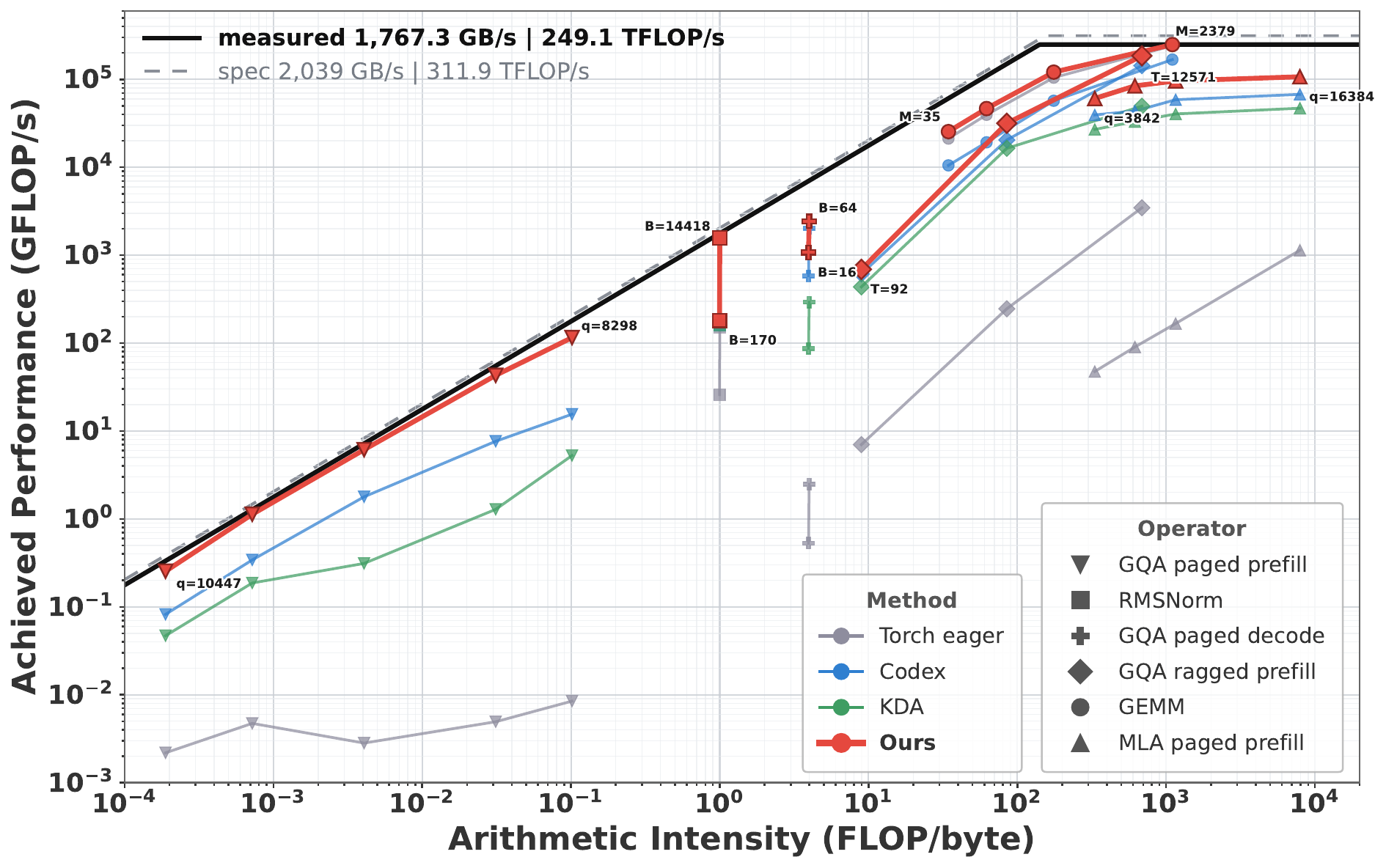}
\caption{
Roofline analysis of FlashInferBench results on NVIDIA A800 (BF16). Arithmetic intensity is computed from identical algorithmic FLOP and byte counts for all methods on each workload. 
}
    \label{fig:roofline}
\end{figure}

\subsection{Overall Performance}
As shown in Tables~\ref{tab:fb_kb_geomean} and~\ref{tab:kb_geomean_by_level} and Figure~\ref{fig:flashinfer-relative}, \workname achieves geometric-mean speedups of \(5.24\times\) and \(4.40\times\) over FlashInfer on A800 and H100, respectively, and \(1.77\times\) and \(1.53\times\) over torch.compile on KernelBench. Complete per-task results and representative kernel analyses are provided in the Appendix.

\paragraph{\workname achieves the highest performance among two benchmarks and hardware.}
Table~\ref{tab:fb_kb_geomean} and Table~\ref{tab:kb_geomean_by_level} show, on A800, \workname achieves geometric-mean speedups of \(5.24\times\) on FlashInferBench and \(1.77\times\) on KernelBench, outperforming the strongest baselines \(3.83\times\) AKO  and \(1.34\times\) KSearch\, respectively). 
On H100, it reaches \(4.40\times\) and \(1.53\times\), compared with\(1.67\times\)  KDA  and  \(1.02\times\) OpenCode(GLM-5.2).
Overall, \workname delivers \(1.37\times\), \(1.32\times\), \(2.64\times\), and \(1.50\times\) improvements over the strongest competing methods.
These consistent gains across diverse tasks and GPUs validate the effectiveness and robustness of \workname's closed-loop optimization in the PlanDSL space and plan-consistent implementation. 

\paragraph{\workname enables iterative optimization, substantially surpassing expert-written kernels \rev{and operating closer to hardware ceilings}.}
Figure~\ref{fig:flashinfer-relative} reports speedups over the FlashInfer expert library. \workname exceeds \(1\times\) in every expert-supported operator category on both GPUs, with gains ranging from \(1.73\times\) to \(13.3\times\) on A800 and from \(1.03\times\) to \(83.1\times\) on H100. 
The largest improvements occur on GQA paged and ragged prefill, while \workname also matches or surpasses the highly optimized RMSNorm implementation. 
Moreover, the roofline comparison (Fig.~\ref{fig:roofline}) shows that, across diverse tasks, the implementations generated by \workname operate substantially closer to the \rev{idealized} hardware performance ceiling than those produced by strong coding-agent harnesses and kernel-optimization agents.
Notably, the GEMM implementation used by PyTorch Eager invokes cuBLAS, which is widely regarded as a highly optimized reference for hardware utilization; \rev{yet \workname remains closer to the ceiling on GEMM.}
These results show that \workname effectively uncovers optimization opportunities arising from the interplay between algorithmic characteristics and hardware architecture across diverse kernel-generation tasks, validating PlanDSL as a general representation for expressing and optimizing algorithm--hardware execution structures on diverse tasks.


%

\definecolor{sectiongray}{HTML}{ECECEC}
\definecolor{oursrow}{HTML}{ECEBFF}

\providecommand{\invalid}{}
\renewcommand{\invalid}{\textcolor{gray!65}{invalid}}
\providecommand{\napp}{}
\renewcommand{\napp}{\textcolor{gray!65}{N/A}}
\providecommand{\missing}{}
\renewcommand{\missing}{\textcolor{gray!65}{--}}

\providecommand{\best}{}
\renewcommand{\best}[1]{{\bfseries #1}}
\renewcommand{\second}[1]{\underline{#1}}

\providecommand{\speedup}{}
\renewcommand{\speedup}[1]{%
  \num[
    round-mode=places,
    round-precision=2,
    minimum-decimal-digits=2,
    number-mode=text,
    reset-text-series=false,
    reset-text-family=false
  ]{#1}\,$\times$%
}

\providecommand{\category}{}
\renewcommand{\category}[1]{%
  \multicolumn{7}{@{}>{\columncolor{sectiongray}[0pt][0pt]}l@{}}{%
      \hspace{\tabcolsep}\textit{\textbf{#1}}%
    } \\
}

\begin{table}[t]
\centering
\caption{Geometric-mean speedup of kernel-generation methods over PyTorch
Eager on KernelBench Levels 1--3 across NVIDIA A800 and H100 GPUs.}
\label{tab:kb_geomean_by_level}
\small
\setlength{\tabcolsep}{4.5pt}
\renewcommand{\arraystretch}{1.15}
\resizebox{\columnwidth}{!}{%
\begin{tabular}{@{}l *{6}{c}@{}}
\toprule
\multirow{2}{*}{\textbf{Method}}
  & \multicolumn{3}{c}{\textbf{A800}}
  & \multicolumn{3}{c}{\textbf{H100}} \\
\cmidrule(lr){2-4}\cmidrule(l){5-7}
  & \textbf{L1}
  & \textbf{L2}
  & \textbf{L3}
  & \textbf{L1}
  & \textbf{L2}
  & \textbf{L3} \\
\midrule
\category{Expert / Library}
torch.compile
  & \speedup{1.355616} & \speedup{1.372710} & \speedup{1.284948}
  & \speedup{1.574922} & \speedup{1.715792} & \speedup{1.292860} \\
\cmidrule(l){1-7}
\category{LLM-direct}
GPT-5.5
  & \speedup{1.058767} & \speedup{0.544063} & \speedup{2.902896}
  & \speedup{1.375307} & \speedup{1.124308} & \speedup{1.398214} \\
Claude Opus 4.8
  & \speedup{0.524104} & \speedup{0.150653} & \speedup{1.580970}
  & \speedup{1.015831} & \speedup{0.996441} & \speedup{0.251929} \\
GLM-5.2
  & \speedup{0.670903} & \speedup{0.115656} & \missing
  & \speedup{0.993488} & \speedup{1.134620} & \speedup{1.461540} \\
\cmidrule(l){1-7}
\category{Official Harness}
Codex (GPT-5.5-xhigh)
  & \speedup{1.374955} & \speedup{1.441726} & \speedup{2.444379}
  & \speedup{1.288804} & \second{\speedup{1.564471}} & \speedup{1.955071} \\
OpenCode (GLM-5.2)
  & \speedup{1.254562} & \speedup{1.384140} & \speedup{2.483247}
  & \second{\speedup{1.526264}} & \speedup{1.294919} & \speedup{2.359425} \\
Claude Code (Opus 4.8)
  & \speedup{1.117161} & \missing & \speedup{2.336273}
  & \speedup{0.944230} & \speedup{0.278606} & \speedup{1.734627} \\
\cmidrule(l){1-7}
\category{Kernel Agent}
KDA~\cite{kda2026}
  & \speedup{1.598275} & \speedup{1.185387} & \speedup{2.222270}
  & \speedup{1.244407} & \speedup{1.035019} & \second{\speedup{2.814869}} \\
AKO~\cite{ako2026}
  & \speedup{1.535059} & \speedup{1.141984} & \second{\speedup{2.539087}}
  & \speedup{1.460966} & \speedup{1.232980} & \speedup{1.966759} \\
CUDA-LLM~\cite{chen2025cudallm}
  & \speedup{1.610821} & \speedup{1.258892} & \speedup{2.080103}
  & \speedup{1.507710} & \speedup{0.243867} & \speedup{1.858717} \\
CUDAForge~\cite{zhang2025cudaforge}
  & \speedup{0.479444} & \speedup{0.192864} & \speedup{1.498496}
  & \speedup{0.782965} & \speedup{0.284365} & \speedup{1.223644} \\
AKG~\cite{du2025akg}
  & \speedup{1.890064} & \speedup{0.431205} & \speedup{0.875675}
  & \speedup{0.778945} & \speedup{2.182100} & \speedup{1.465177} \\
\cmidrule(l){1-7}
\category{Evolve}
KSearch~\cite{cao2026ksearch}
  & \second{\speedup{1.637341}} & \second{\speedup{1.725210}} & \speedup{3.364716}
  & \speedup{1.275606} & \speedup{0.237884} & \speedup{1.979319} \\
\cmidrule(l){1-7}
\category{Ours}
\rowcolor{oursrow}
\textbf{\workname}
  & \best{\speedup{1.914945}} & \best{\speedup{2.531919}} & \best{\speedup{3.799149}}
  & \best{\speedup{1.773961}} & \best{\speedup{2.462094}} & \best{\speedup{4.740613}} \\
\bottomrule
\end{tabular}%
}
\end{table}

\begin{table}[t]
  \centering
  \caption{Ablation of plan form, feedback mechanism, and lowering implementation on FlashInferBench on A800. GeoMean(GM) is relative to the FlashInfer expert library. }

\label{tab:fb_ablation}
  \scriptsize
  \setlength{\tabcolsep}{4pt}
  \renewcommand{\arraystretch}{1.12}
  \resizebox{\columnwidth}{!}{%
    \begin{tabular}{@{}c*{9}{c}c@{}}
      \toprule
      \multirow{2}{*}{\textbf{\#}}
        & \multicolumn{2}{c}{\textbf{Plan}}
        & \multicolumn{2}{c}{\textbf{Feedback}}
        & \multicolumn{3}{c}{\textbf{Lower}}
        & \multirow{2}{*}{\makecell{\textbf{Correct}\\\textbf{(\%)}}}
        & \multirow{2}{*}{\makecell{\textbf{GM vs.}\\\textbf{Expert}}}\\
      \cmidrule(lr){2-3}\cmidrule(lr){4-5}\cmidrule(lr){6-8}
        & \makecell{\textbf{Plan}\\\textbf{DSL}}
        & \makecell{\textbf{NL}\\\textbf{Plan}}
        & \makecell{\textbf{Ours}\\\textbf{FPA}}
        & \makecell{\textbf{LLM}\\\textbf{Reviewer}}
        & \makecell{\textbf{Ours}\\\textbf{Harness}}
        & \makecell{\textbf{Direct}\\\textbf{LLM}}
        & \textbf{Codex}
        &
        &\\
      \midrule
      1 & $\checkmark$ & -- & $\checkmark$ & -- & $\checkmark$ & -- & --
        & 100.00 & \textbf{5.24$\times$}  \\
      2 & $\checkmark$ & -- & -- & $\checkmark$ & $\checkmark$ & -- & --
        & 90.00 & 2.92$\times$  \\
      3 & -- & $\checkmark$ & -- & $\checkmark$ & $\checkmark$ & -- & --
        & 90.00 & 2.60$\times$ \\
      \midrule
      4 & $\checkmark$ & -- & $\checkmark$ & -- & -- & $\checkmark$ & --
        & 0.00 & \textit{N/A}  \\
      5 & $\checkmark$ & -- & $\checkmark$ & -- & -- & -- & $\checkmark$
        & 70.00 & 0.47$\times$  \\
      \bottomrule
    \end{tabular}%
  }
\end{table}

\begin{figure*}[t]
    \centering
    \includegraphics[width=0.8\linewidth]{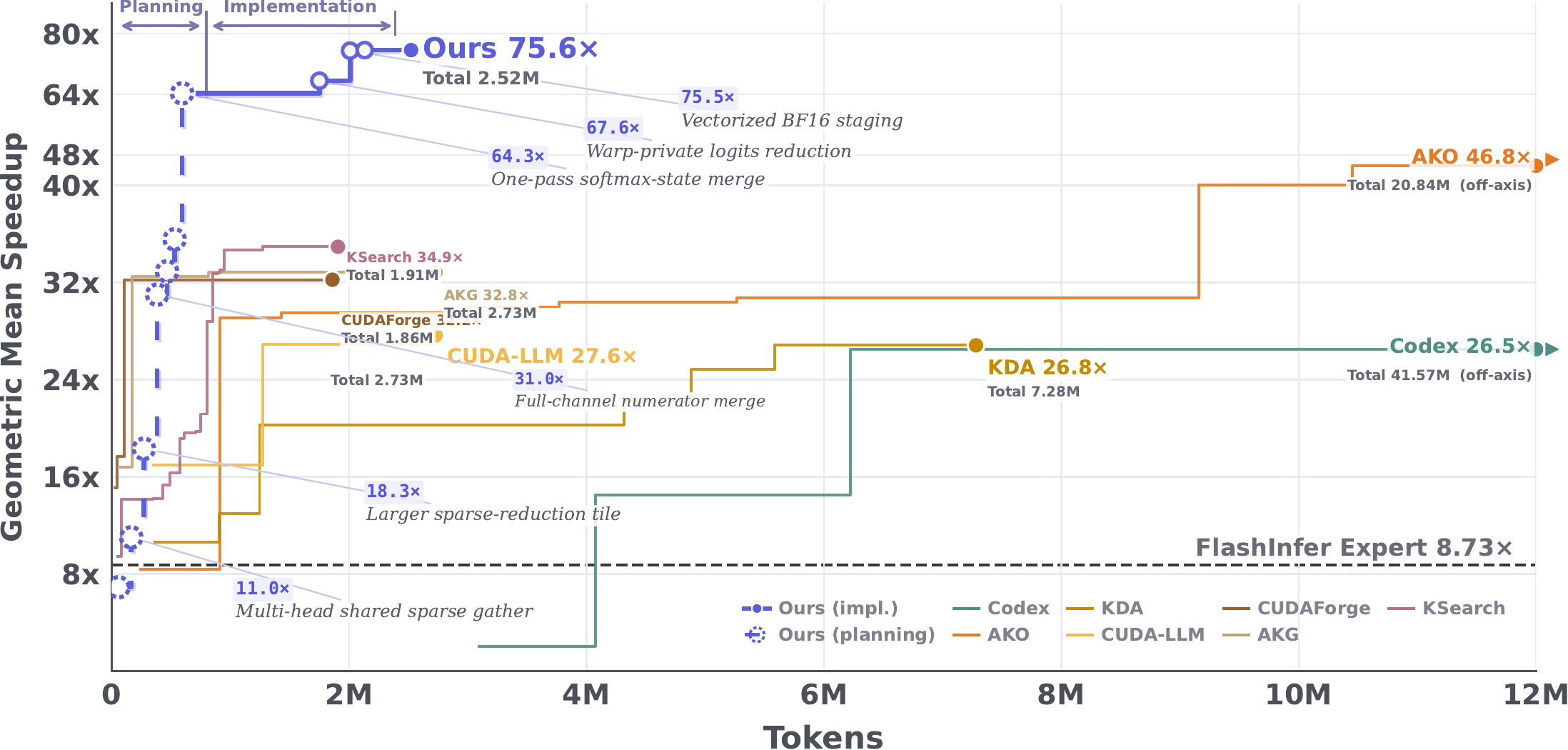}
\caption{
Kernel optimization trajectory over token consumption on DSA sparse attention.
Curves report the best-so-far geometric-mean speedup; dashed blue markers denote
planning-stage estimates, while the solid blue curve shows measured implementation
results.
}
    \label{fig:kernelevolve}
\end{figure*}

\subsection{Ablation Study \rev{and FPA Validation}}

As Table~\ref{tab:fb_ablation} shows, to analyze the effectiveness and contribution of PlanDSL, FPA, and the implementation harness in \workname, we conduct a component ablation study on FlashInferBench on A800 \rev{and validate FPA's ranking fidelity against NCU measurements}.

\paragraph{Ablation on Plan Representation.}
PlanDSL defines the optimization space of an algorithm's hardware execution flow, providing the foundation for closed-loop, high-performance optimization.
The comparison among Rows~1--3 demonstrates the foundational role of PlanDSL. In Row~3, replacing PlanDSL with a natural-language plan also makes the PlanDSL-specific FPA inapplicable, forcing the system to rely on a generic LLM reviewer; although correctness remains acceptable, performance drops sharply relative to the full system. Row~2 retains PlanDSL without FPA and still performs better than the natural-language variant, showing that PlanDSL not only enables formal performance analysis but also provides a structured optimization space that establishes a stronger performance floor for the entire closed-loop optimization process.

\paragraph{Ablation on Performance Feedback.}
The FPA enables sustained closed-loop refinement, allowing the agent to systematically explore execution plans and approach the upper bound of hardware utilization.
The comparison between Rows~1 and~2 shows that, unlike a generic LLM reviewer, only the FPA---which formally identifies and analyzes performance bottlenecks in the hardware execution flow---can drive genuine, sustained closed-loop optimization and progressively push performance toward the hardware limit.

\paragraph{Ablation on Lowering Implementation.} 
Only under explicit plan--implementation consistency constraints can correctness verification and implementation-level optimization be effective. The comparison of Rows~4 and~5 validates our three-stage implementation harness: in Row~4, direct LLM generation fails because the model cannot reliably interpret and realize the high-level optimization plan. Although the stronger Codex harness in Row~5 achieves substantially higher correctness, the absence of consistency enforcement prevents it from faithfully lowering the optimized plan, resulting in severe performance degradation.

\paragraph{\rev{Validation of FPA Ranking Accuracy.}}
\rev{To verify that FPA reliably guides plan selection prior to CUDA generation, we compare FPA-predicted rankings against measured NCU execution-time metrics on paired PlanDSL--CUDA variants reflecting structural decisions from FB-10/KB-10 searches (see the Appendix for details). Over the 39 semantics-preserving plan-selection variants, FPA closely matches measured hardware rankings (Spearman $\rho=0.9978$, Kendall $\tau_b=0.9801$, pairwise ranking accuracy $99.31\%$); across all 72 family-normalized cases, agreement remains high ($\rho=0.9739$, pair accuracy $95.04\%$, with CUDA-Event cross-validation $\rho=0.9977$).}

\subsection{Case Study \rev{and Hardware Portability}}
We use the optimization trace of DeepSeek Sparse Attention (DSA) on A800 to provide a more detailed analysis of the optimization process and results\rev{, and further evaluate cross-architecture portability on Cambricon MLU}.

\paragraph{\workname's two-level closed-loop optimization jointly improves kernel performance and token efficiency.}
As shown in Figure~\ref{fig:kernelevolve}, \workname reaches \(75.6\times\) speedup with only \(2.4\)M tokens end-to-end, whereas the strongest baseline, AKO, spends \(20.84\)M tokens to reach \(46.8\times\), wasting most iterations without effective gains. This efficiency stems from our complementary two-level design. FPA-guided planning restructures the sparse-attention dataflow and exposes parallelism, enabling the first PlanDSL-aligned implementation to achieve approximately \(64\times\) speedup and surpass FlashInfer and all baselines before low-level tuning. The implementation stage then preserves this structure while refining thread mapping, memory layout, and vectorization to deliver the final \(75.6\times\) speedup. Table~\ref{tab:ours-token-distribution} further breaks down the token budget, showing that \(52.35\%\) is spent on NCU-guided implementation tuning while upper-layer planning and plan-aligned lowering remain lightweight.

\begin{table}[t]
  \centering
  \caption{Token consumption breakdown of \workname optimization process.}
  \label{tab:ours-token-distribution}
  \scriptsize
  \setlength{\tabcolsep}{7pt}
  \begin{tabular}{lrr}
    \toprule
    Stage & Tokens (M) & Share \\
    \midrule
    \textbf{Plan Agent}
      & \textbf{0.431} & \textbf{17.10\%} \\
    \quad Plan generation
      & 0.216 & 8.55\% \\
    \quad Reflection
      & 0.216 & 8.55\% \\
     \midrule
    \textbf{Perf Agent}
      & 0.365 & \textbf{14.47\%} \\
     \midrule
    \textbf{Implementation Pipeline}
      & \textbf{1.726} & \textbf{68.43\%} \\
    \quad Stage 1 Alignment
      & 0.325 & 12.90\% \\
    \quad Stage 2 Correctness
      & 0.080 & 3.18\% \\
    \quad Stage 3 NCU optimization
      & 1.320 & 52.35\% \\
    \midrule
    \textbf{Complete run}
      & \textbf{2.522} & \textbf{100\%} \\
    \bottomrule
  \end{tabular}
\end{table}


\begin{table}[t]
\centering
\caption{Cross-architecture portability on Cambricon MLU across FlashInferBench-10 (grouped by operator family), reporting geometric-mean speedup over MLU PyTorch.}
\label{tab:mlu_portability}
\scriptsize
\setlength{\tabcolsep}{3pt}
\resizebox{\columnwidth}{!}{%
\begin{tabular}{@{}lccccccc@{}}
\toprule
\textbf{Method} & \textbf{GQA} & \textbf{MLA} & \textbf{DSA} & \textbf{GDN} & \textbf{GEMM} & \textbf{RMSNorm} & \textbf{GM} \\
\midrule
GPT 5.5 & 3.63$\times$ & 5.27$\times$ & 3.84$\times$ & 19.98$\times$ & 0.40$\times$ & 2.43$\times$ & 5.74$\times$ \\
\textbf{Ours} & \textbf{13.98$\times$} & \textbf{33.01$\times$} & \textbf{12.25$\times$} & \textbf{102.47$\times$} & \textbf{0.67$\times$} & \textbf{3.41$\times$} & \textbf{23.77$\times$} \\
\bottomrule
\end{tabular}%
}
\end{table}

\paragraph{\rev{\workname transfers effectively to Cambricon MLU.}}
\rev{To verify that PlanDSL and FPA are not tied to NVIDIA GPUs, we evaluate \workname on a Cambricon MLU accelerator using the same backend-neutral hardware abstraction, guiding PlanDSL refinement with the MLU profile and lowering the selected plans to BANG C kernels. As shown in Table~\ref{tab:mlu_portability}, on FlashInferBench-10, \workname achieves a $23.77\times$ geometric-mean speedup over MLU PyTorch versus $5.74\times$ for direct GPT-5.5 generation. These results demonstrate the framework's cross-architecture portability. Full DSA optimization trajectories, per-task token breakdowns, and per-operator MLU results are provided in the Appendix.}

\section{Conclusion}
\label{sec:conclusion}

We present \workname, a dual-layer closed-loop framework that translates performance feedback into targeted revisions of both a kernel's \rev{execution plan} and its concrete implementation. Across FlashInferBench and KernelBench on NVIDIA A800 and H100 GPUs, \workname outperforms expert libraries and prior kernel agents by up to 2.64$\times$, showing that feedback-aligned optimization can move kernel agents beyond repeated trial-and-error toward genuine recursive self-improvement across workloads and hardware. \rev{It also transfers effectively to non-NVIDIA accelerators such as Cambricon MLU.}
\paragraph{Future Work.} \rev{We leave two directions for future work: extending our framework to AMD GPUs and TPUs with architecture-specific analyzers and lowering backends, and enabling controlled cross-level feedback from implementation back to plan revision.}

\section*{\rev{Acknowledgments}}
\rev{This work is supported by the Strategic Priority Research Program of the Chinese Academy of Sciences (Grant Nos. XDA0700203, XDA0700200, and XDA0700000), and the National Natural Science Foundation of China (Grant No. 92364202).}

\bibliography{ref}

\clearpage
\onecolumn
\raggedbottom
\renewcommand{\topfraction}{0.85}
\renewcommand{\textfraction}{0.10}
\setcounter{section}{0}
\setcounter{secnumdepth}{3}
\setcounter{tocdepth}{2}
\urlstyle{same}
\lstset{style=mystyle}

\makeatletter
\def\aaai@sec@dot#1{\expandafter\ifx\csname aaai@dot@#1\endcsname\relax\else.\fi}
\def\aaai@dot@section{.}
\def\@seccntformat#1{\csname the#1\endcsname\aaai@sec@dot{#1}\hspace{0.6em}}
\renewcommand\section{\@startsection{section}{1}{\z@}{-1.6em plus -0.3em minus -0.2em}{0.6em plus 0.1em}{\large\bfseries\raggedright}}
\renewcommand\subsection{\@startsection{subsection}{2}{\z@}{-1.2em plus -0.2em minus -0.1em}{0.4em plus 0.1em}{\normalsize\bfseries\raggedright}}
\renewcommand\subsubsection{\@startsection{subsubsection}{3}{\z@}{-1.0em plus -0.2em minus -0.1em}{0.3em plus 0.1em}{\normalsize\bfseries\raggedright}}
\makeatother

\noindent
{\LARGE\bfseries Appendix}

\vspace{0.4em}
\noindent\rule{\textwidth}{0.8pt}
\vspace{0.6em}

\appendixtoc

\vspace{0.8em}

\makeatletter
\let\addcontentsline\aaai@orig@addcontentsline
\makeatother

\clearpage

\section{Detailed PlanDSL Specification}
\label{app:plandsl-details}

\subsection{Hardware Abstraction: Motivation and Design}

\begin{figure}[h]
\centering
\includegraphics[width=0.8\textwidth]{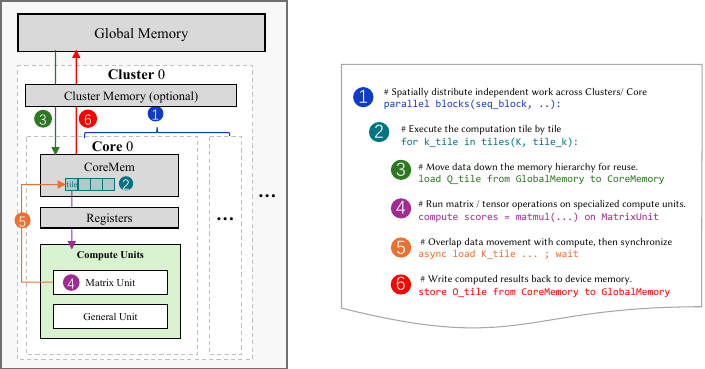}
\caption{Hardware abstraction and the six hardware-facing PlanDSL steps.}
\label{fig:app-hardware-plandsl-overview}
\end{figure}

\paragraph{Why an abstract hardware model is needed.}
Kernel optimization must reason about where independent work executes, where data resides, which compute resource performs an operation, and whether data movement can overlap computation.
Expressing these choices directly with CUDA blocks, warps, instructions, and cache-specific mechanisms would couple the planning space to one backend and mix algorithmic decisions with implementation details.
Conversely, omitting the hardware hierarchy would leave the FPA without the resource, visibility, and cost information needed to turn a bottleneck into a structural PlanDSL revision.
We therefore retain performance-relevant hardware distinctions while deferring their physical realization to Lower.

The same backend-neutral abstraction vocabulary can admit profile mappings for accelerators with substantially different organizations; our main implementation and evaluation target NVIDIA A800 and H100 GPUs, \rev{and we further instantiate the same abstraction on a Cambricon MLU accelerator, where agent-generated PlanDSL programs are lowered to BANG C.}
PlanDSL expresses logical ownership, memory visibility, data movement, compute capability, and dependency structure above backend-specific programming constructs.
A concrete hardware profile maps this vocabulary to the resources and costs of one target.
This separation lets Upper optimize at a stable algorithm--hardware level while Lower chooses the target-specific implementation.

\paragraph{What the abstraction contains.}
The spatial hierarchy is \(\texttt{Card}\rightarrow[\texttt{Cluster}]\rightarrow\texttt{Core}\).
\texttt{Card} is the device-wide resource and visibility boundary, \texttt{Cluster} is an optional multi-Core collaboration domain, and \texttt{Core} is an independently schedulable execution resource.
The corresponding storage hierarchy contains card-visible \texttt{GlobalMemory}, optional cluster-visible \texttt{ClusterMemory}, owner-local \texttt{CoreMemory}, and \texttt{Registers}.
Computation is assigned to either a \texttt{GeneralUnit} or a specialized \texttt{MatrixUnit}.
These entities denote capability, placement, visibility, and cost rather than fixed CUDA constructs.
A hardware profile supplies their counts, capacities, bandwidths, latencies, throughputs, synchronization costs, and supported capabilities.

\begin{table}[t]
\centering
\caption{Mappings from the backend-neutral hardware abstraction to NVIDIA GPU, Google TPU, and Cambricon MLU resources.}
\label{tab:app-hardware-abstraction}
\scriptsize
\setlength{\tabcolsep}{3pt}
\renewcommand{\arraystretch}{1.12}
\begin{tabularx}{\textwidth}{@{}p{0.13\textwidth}X p{0.17\textwidth}p{0.17\textwidth}p{0.18\textwidth}@{}}
\toprule
\textbf{Abstraction} & \textbf{Backend-neutral meaning} & \textbf{NVIDIA GPU} & \textbf{Google TPU} & \textbf{Cambricon MLU} \\
\midrule
\texttt{Card} & Entire accelerator and device-wide resource boundary & GPU device & Google TPU device or chip & MLU accelerator \\
\texttt{GlobalMemory} & Off-chip memory visible across the Card & HBM / global memory & HBM & GDRAM \\
\texttt{Cluster} & Optional collaboration scope containing multiple Cores & H100 Thread Block Cluster & Omitted when no matching scope is exposed & MLU Cluster \\
\texttt{ClusterMemory} & Optional local storage shared by Cores in one Cluster & H100 distributed shared memory (DSMEM) & Omitted with the Cluster level & SRAM \\
\texttt{Core} & Independently schedulable execution resource & Streaming Multiprocessor (SM) & Google TPU Core & MLU Core \\
\texttt{CoreMemory} & On-chip storage shared within one Core & SM shared memory & On-chip buffer & NRAM / WRAM \\
\texttt{Registers} & Innermost private register resource & Per-thread registers & Core-local registers & General-purpose registers (GPRs) \\
\texttt{GeneralUnit} & General scalar, vector, indexing, and reduction capability & CUDA cores / SIMT ALUs & Scalar / vector unit & ALU / vector functional unit (VFU) \\
\texttt{MatrixUnit} & Specialized matrix or tensor contraction capability & Tensor Cores & Systolic array / matrix multiply unit (MXU) & Tensor functional unit (TFU) \\
\bottomrule
\end{tabularx}
\end{table}

\subsection{PlanDSL Through Six Hardware-Facing Steps}

PlanDSL describes an \rev{execution plan} as the path taken by work and data through the abstract machine.
The numbered operations in Figure~\ref{fig:app-hardware-plandsl-overview} form the following six-step vocabulary.

\begin{enumerate}
\item \textbf{Spatially distribute independent work.}
\texttt{parallel blocks(seq\_block, ...)} creates logical owners and distributes independent work across available Clusters or Cores.
It specifies coverage and independence but does not prescribe a CUDA block, warp, or thread mapping.

\item \textbf{Traverse the computation tile by tile.}
\texttt{for k\_tile in tiles(K, tile\_k)} decomposes an owner's work into local tiles.
Tiling makes temporal traversal, live storage, and reuse visible to the FPA without choosing a loop-unrolling or thread-indexing scheme.

\item \textbf{Move data down the memory hierarchy.}
\texttt{load Q\_tile from GlobalMemory to CoreMemory} explicitly stages data into a narrower visibility scope for reuse.
The source, destination, bytes, access pattern, and multiplicity become FPA events, while the cache behavior, transaction shape, and physical layout remain Lower decisions.

\item \textbf{Execute on an abstract compute unit.}
\texttt{compute scores = matmul(...) on MatrixUnit} binds mathematical work to a compatible hardware capability.
Basic \texttt{dot}, \texttt{matvec}, and \texttt{matmul} contractions may select \texttt{MatrixUnit}, while indexing, elementwise operations, reductions, updates, and other expressions use \texttt{GeneralUnit}.

\item \textbf{Overlap data movement and computation, then synchronize.}
\texttt{async load K\_tile ...; wait} expresses an asynchronous dependency whose issue, useful overlap, and exposed wait time can be scheduled by the FPA.
The named completion must be consumed exactly once, while the physical pipeline and synchronization instruction are deferred to Lower.

\item \textbf{Materialize results back to device-visible memory.}
\texttt{store O\_tile from CoreMemory to GlobalMemory} writes final outputs or cross-kernel intermediates to card-visible storage.
This makes output traffic and kernel-boundary materialization explicit and prevents hidden dataflow between independently launched kernels.
\end{enumerate}

Together, these steps cover the principal execution-flow decisions optimized by Upper: ownership, tiling, memory placement, compute-resource selection, overlap, and materialization.
They intentionally stop before physical backend mapping, which is selected and verified by Lower.

\subsection{Example of a PlanDSL Program}

A PlanDSL file contains exactly one \texttt{plan}, one or more uniquely named \texttt{kernel} bodies, and exactly one nonempty \texttt{execution} section.
Every declared kernel must be referenced by the execution, and every reference must resolve to one declared kernel.
Execution order is deterministic and sequential, with only shape- or hardware-static \texttt{for} and \texttt{if} control.
Arguments, workspace management, launch geometry, and concurrent launches are outside the language.

Listing~\ref{lst:app-plandsl-example} gives an abbreviated PlanDSL program derived from the DSA Kernel on NVIDIA A800.
Ellipses omit repetitive arithmetic and boundary handling while retaining spatial partitioning, tiled traversal, explicit loads, compute-unit selection, asynchronous synchronization, stores, and cross-kernel materialization.

\begin{lstlisting}[language=PlanDSL,caption={A PlanDSL example for DSA Kernel.},label={lst:app-plandsl-example}]
plan dsa_sparse_attention_plan:

  kernel sparse_attention_partials:
    parallel (
      token_block in blocks(num_tokens, 1),
      qo_head_block in blocks(num_qo_heads, 16),
      sparse_block in blocks(topk, 128)
    ) on Cores:
      %ld_q = async load q_tile = q_nope[
          token_block, qo_head_block, :]
        from GlobalMemory to CoreMemory
      %ld_idx = async load sparse_idx = sparse_indices[
          token_block, sparse_block]
        from GlobalMemory to CoreMemory
      wait [%ld_q, %ld_idx]

      compute logits = matmul(q_tile, ...)
        on MatrixUnit
      compute local_m = reduce_max(logits)
        on GeneralUnit
      ...
      store partial_num[
          token_block, qo_head_block, sparse_block, :] = local_num
        from Registers to GlobalMemory

  kernel sparse_attention_output:
    parallel (
      token_block in blocks(num_tokens, 1),
      qo_head_block in blocks(num_qo_heads, 2),
      ckv_dim_block in blocks(head_dim_ckv, 512)
    ) on Cores:
      ...
      for sparse_tile in tiles(topk, 128):
        load partial_num_tile = partial_num[
            token_block, qo_head_block, sparse_tile, ckv_dim_block]
          from GlobalMemory to CoreMemory
        compute num_acc = num_acc + partial_num_tile * ...
          on GeneralUnit
      store output[
          token_block, qo_head_block, ckv_dim_block] = output_bf16
        from Registers to GlobalMemory

  execution:
    sparse_attention_partials
    sparse_attention_output
\end{lstlisting}

\section{Details of Formal Performance Analyzer (FPA)}
\label{app:fpa-details}

\subsection{What Is the Formal Performance Analyzer?}

PlanDSL makes an algorithm's hardware execution flow explicit, and the \emph{Formal Performance Analyzer} (FPA) turns that representation into deterministic validity and performance evidence before CUDA generation.
Given an operator definition \(O\), a PlanDSL program \(P\), a workload shape \(x\), and a hardware profile \(H\), the FPA validates the program and returns modeled time together with source-linked structural feedback.
As a PlanDSL-specific static analyzer, the FPA evaluates execution structure without compiling or executing candidate kernels, producing deterministic analytical evidence in the same PlanDSL decision vocabulary. \rev{This design separates concerns across the two layers: FPA models plan-level structure under profiled hardware parameters, while implementation-level effects such as warp divergence, bank conflicts, and L2 cache reuse are optimized by NCU-guided profiling in the Lower Layer.}

The FPA first binds symbolic dimensions and applies fail-closed validation for syntax, declared objects, registered operations, output coverage, ownership, memory capacity, synchronization, and hardware capabilities.
For a valid program, each PlanDSL operation is then expanded into events carrying dependencies, resource demand, work or bytes, multiplicity, and a PlanDSL source location.
These events form an event graph, which a resource-aware scheduler places on load, store, \texttt{GeneralUnit}, \texttt{MatrixUnit}, and synchronization resources.
The complete analysis chain is identical to that in the main paper:
\begin{equation}
(O,P,x,H)
\longrightarrow
\mathcal{E}
\longrightarrow
\mathcal{S}
\longrightarrow
\{L_k,C_k,S_k\}_k
\longrightarrow
\widehat{T}(P;x,H),
\label{eq:app-fpa-chain}
\end{equation}
Here, the event graph and pipeline schedule retain the structural information needed to trace the final modeled time back to individual PlanDSL decisions.

\subsection{How the FPA Computes Time for Each Semantic}

\texttt{blocks} and \texttt{parallel} first determine each kernel's logical task count, owner scope, and scheduling waves, while \texttt{tiles}, \texttt{for}, and static \texttt{if} determine the repetition and order of owner-local events.
\texttt{load}, \texttt{store}, and \texttt{compute} produce events with nonzero resource costs, while \texttt{async} and \texttt{wait} determine how much of those costs can overlap and how much waiting remains exposed.
Table~\ref{tab:app-fpa-semantic-costs} summarizes the timing role of each semantic class.

\begin{table}[t]
\centering
\caption{Timing semantics used by the Formal Performance Analyzer for PlanDSL primitives.}
\label{tab:app-fpa-semantic-costs}
\scriptsize
\setlength{\tabcolsep}{4pt}
\renewcommand{\arraystretch}{1.12}
\begin{tabularx}{\textwidth}{@{}p{0.17\textwidth}p{0.25\textwidth}X@{}}
\toprule
\textbf{PlanDSL semantic} & \textbf{Generated scheduling object} & \textbf{Timing rule} \\
\midrule
\texttt{parallel}, \texttt{blocks} & Logical tasks and owner scope & Multiply block counts to obtain \(N_k\), bind tasks to the selected spatial scope, and expand the representative task schedule over the required waves. \\
\texttt{tiles}, \texttt{for}, \texttt{if} & Repeated or selected event subgraph & Expand statically known iterations and branches, attach their multiplicity to enclosed work, and preserve program order within the owner. \\
\texttt{load}, \texttt{store} & Memory event on the corresponding pipe & Charge profiled access latency plus transferred bytes divided by effective bandwidth, using the declared source, destination, dtype, access class, and multiplicity. \\
\texttt{compute} on \texttt{GeneralUnit} & General-compute event & Charge profiled issue latency plus issued scalar, vector, indexing, elementwise, or reduction work divided by effective GeneralUnit throughput. \\
\texttt{compute} on \texttt{MatrixUnit} & Matrix-compute event & Charge profiled issue latency plus issued contraction work divided by dtype-specific MatrixUnit throughput, utilization, and packing efficiency. \\
\texttt{async}, \texttt{wait} & Named completion and dependency edge & Allow independent work to proceed after issue, then expose as a wait bubble only the interval between reaching \texttt{wait} and completion of all named dependencies. \\
\texttt{execution} & Ordered kernel invocations & Charge every explicit cross-kernel store and reload once, add the profiled launch cost for each invocation, and sum invocations in execution order. \\
\bottomrule
\end{tabularx}
\end{table}

For a data-movement event \(e\), the FPA computes its cost from access class, memory scope, bytes, resource bandwidth, and efficiency.
For a compute event, it uses issued work, utilization, dtype-specific throughput, and compute efficiency:
\begin{equation}
\begin{split}
\tau_e^{\mathrm{mem}}
  &=\ell(a_e,z_e)+\kappa_e\frac{b_e}{B_{r_e}\eta_e},\\
\tau_e^{\mathrm{comp}}
  &=\ell_{r_e}+\kappa_e\frac{o_e^{\mathrm{issued}}}{u_e\Theta_{r_e,\delta_e}\eta_e^{\mathrm{comp}}}.
\end{split}
\label{eq:app-fpa-event-cost}
\end{equation}
Here, \(a_e\) and \(z_e\) select the access class and memory scope, \(b_e\) is transferred bytes, \(B_{r_e}\) is resource bandwidth, \(o_e^{\mathrm{issued}}\) is issued work, \(u_e\) is utilization, \(\kappa_e\) is multiplicity, and the two \(\eta\) terms come from the hardware profile's efficiency classes.
When an access class depends on runtime values, the FPA uses the hardware profile's conservative default efficiency.

The scheduler places each event at the earliest time satisfying data dependencies, program order, and resource capacity.
If \(A(r_e)\) is the earliest time at which resource \(r_e\) has sufficient capacity, the event start and finish times are:
\begin{equation}
s_e=\max\!\left\{\max_{p\in\operatorname{pred}(e)}f_p,\ A(r_e)\right\},
\qquad
f_e=s_e+\tau_e.
\label{eq:app-fpa-event-schedule}
\end{equation}
An asynchronous event names its completion without immediately advancing the program frontier, while a \texttt{wait} lasts for the nonnegative gap between the latest named completion and the current frontier.
This rule makes overlap among load, compute, and store events, as well as intervening bubbles, explicit in the pipeline schedule.

For kernel \(k\), the FPA expands the schedule using logical task count \(N_k\), resident worker count \(Q_k\), and representative-task makespan \(m_k\):
\begin{equation}
S_k=\left\lceil\frac{N_k}{Q_k}\right\rceil m_k.
\label{eq:app-fpa-wave-time}
\end{equation}
The FPA also computes the device-wide memory bound \(L_k\) and compute bound \(C_k\), preventing a local schedule from underestimating total traffic or issued work.
As in the main paper, the modeled time of each kernel is the maximum of the three bounds plus the launch overhead from the hardware profile, and kernel invocations in \texttt{execution} are accumulated in order:
\begin{equation}
\widehat{T}(P;x,H)=
\sum_{j=1}^{J}\left[
\max\{L_{k_j},C_{k_j},S_{k_j}\}
+\lambda_H(k_j)
\right].
\label{eq:app-fpa-plan-time}
\end{equation}
Here, \(\lambda_H(k_j)\) is the launch overhead recorded by the hardware profile for the \(j\)-th kernel invocation.

\subsection{Case Study: From PlanDSL Input to FPA Output}

This case uses the worst selected workload from the final A800 DSA run, with 8 tokens, 16 query heads, 2,048 sparse positions, and a value dimension of 512.
The FPA expands this PlanDSL input into 113 events and records bytes or operations, resource, cost, dependencies, start and finish times, and source line for every event.
The program passes fail-closed validation on all evaluated workloads with no hard validity issues.
The following two trace excerpts demonstrate asynchronous-load overlap and serialization in a synchronous tiled loop, respectively.

\paragraph{Case A: Asynchronous loads followed by an exposed wait.}
The following PlanDSL fragment is extracted from the \texttt{sparse\_attention\_partials} kernel and retains the statements that determine the FPA schedule.

\begin{lstlisting}[language=PlanDSL,caption={Case A PlanDSL input: asynchronous query, index, and scale loads.},label={lst:app-fpa-case-async}]
parallel (
    token_block in blocks(num_tokens, 1),
    qo_head_block in blocks(num_qo_heads, 16),
    sparse_block in blocks(topk, 128)
) on Cores:
    %ld_qn = async load qn_bf =
        q_nope[token_block, qo_head_block, :]
        from GlobalMemory to CoreMemory
    %ld_qp = async load qp_bf =
        q_pe[token_block, qo_head_block, :]
        from GlobalMemory to CoreMemory
    %ld_idx = async load sparse_idx =
        sparse_indices[token_block, sparse_block]
        from GlobalMemory to CoreMemory
    %ld_scale = async load sm = sm_scale
        from GlobalMemory to Registers
    wait [%ld_qn, %ld_qp, %ld_idx, %ld_scale]
    ...
    compute logits_ckv = matmul(qn_mma, transpose(kc_mma))
        on MatrixUnit
    ...
    store partial_num[...] = local_num
        from Registers to GlobalMemory
\end{lstlisting}

For the first load, one owner reads \(16\times512\) BF16 elements, or \(16{,}384\) bytes.
Using the A800 profile's \(2\,\mu\mathrm{s}\) global-load latency, \(2.039\,\mathrm{TB/s}\) bandwidth, \(0.85\) contiguous-access efficiency, and four-way bandwidth sharing, the FPA obtains:
\begin{equation}
\tau_{\texttt{load\_qn\_bf}}
=2\,\mu\mathrm{s}
+\frac{16{,}384\ \mathrm{B}}{(2.039\,\mathrm{TB/s})\times0.85/4}
\approx2.037813\,\mu\mathrm{s}.
\label{eq:app-fpa-case-load}
\end{equation}
The remaining events are costed by the same rule and then placed on their earliest available resource lanes.

\begin{table}[H]
\centering
\caption{Event-level FPA output for Case A (\(\mu\mathrm{s}\)).}
\label{tab:app-fpa-case-a-events}
\scriptsize
\setlength{\tabcolsep}{3pt}
\renewcommand{\arraystretch}{1.12}
\begin{tabularx}{\textwidth}{@{}>{\raggedright\arraybackslash}p{0.19\textwidth}>{\raggedright\arraybackslash}p{0.13\textwidth}>{\raggedright\arraybackslash}p{0.16\textwidth}>{\raggedright\arraybackslash}p{0.23\textwidth}>{\raggedright\arraybackslash}X@{}}
\toprule
\textbf{Event} & \textbf{Work} & \textbf{Cost/bubble} & \textbf{Start--finish} & \textbf{Resource/unit} \\
\midrule
\texttt{load\_qn\_bf} & 16,384 B & 2.037813 & 0.000000--2.037813 & Load / 0 \\
\texttt{load\_qp\_bf} & 2,048 B & 2.004727 & 0.020000--2.024727 & Load / 1 \\
\texttt{load\_sparse\_idx} & 512 B & 2.001826 & 0.040000--2.041826 & Load / 2 \\
\texttt{load\_sm} & 4 B & 2.000009 & 0.060000--2.060009 & Load / 3 \\
\texttt{wait} & 4 signals & 0 / 1.980009 & 0.080000--2.060009 & Wait \\
\texttt{matmul logits\_ckv} & 2.10 Mops & 0.028402 & 3.638008--3.666410 & Matrix / 0 \\
\texttt{store partial\_num} & 32,768 B & 0.518907 & 5.197510--5.716417 & Store / 0 \\
\bottomrule
\end{tabularx}
\end{table}

In Table~\ref{tab:app-fpa-case-a-events}, Load, Matrix, and Store abbreviate \texttt{GlobalLoadPipe}, \texttt{MatrixUnit}, and \texttt{GlobalStorePipe}, and the number after the slash is the assigned unit.
The two values in the \texttt{wait} row are its zero nominal event cost and its \(1.980009\,\mu\mathrm{s}\) exposed bubble.

The four asynchronous loads enter four lanes at \(20\,\mathrm{ns}\) issue intervals, so their approximately \(2\,\mu\mathrm{s}\) latencies overlap instead of being summed.
The program reaches \texttt{wait} at \(0.080\,\mu\mathrm{s}\), while the final dependency completes at \(2.060009\,\mu\mathrm{s}\), so the FPA reports a \(1.980009\,\mu\mathrm{s}\) exposed bubble.
The later sparse K/V loads create another \(1.474260\,\mu\mathrm{s}\) wait, after which GeneralUnit, MatrixUnit, and store events advance the representative task to \(5.716417\,\mu\mathrm{s}\).
Because page locality, cache hits, and coalescing depend on unobserved sparse indices, the FPA marks these two K/V loads as value-dependent estimates and uses the hardware profile's default sparse-gather efficiency.

\begin{figure}[H]
\centering
\scriptsize
\setlength{\tabcolsep}{2pt}
\renewcommand{\arraystretch}{1.25}
\begin{tabularx}{\textwidth}{@{}p{0.16\textwidth}*{4}{>{\centering\arraybackslash}X}@{}}
\toprule
\textbf{Resource} & \textbf{0--2.060} & \textbf{2.060--3.610} & \textbf{3.610--4.197} & \textbf{4.197--5.716} \\
\midrule
\texttt{GlobalLoadPipe} & \cellcolor{green!18}\makecell{4 async loads\\Q/index/scale} & \cellcolor{green!18}\makecell{2 async loads\\sparse K/V} & -- & -- \\
\texttt{WaitBubble} & \cellcolor{blue!14}wait 1.980 & \cellcolor{blue!14}wait 1.474 & -- & -- \\
\texttt{GeneralUnit} & -- & \cellcolor{yellow!20}cast/index & \cellcolor{yellow!20}cast/reduce/softmax & -- \\
\texttt{MatrixUnit} & -- & -- & \cellcolor{violet!16}3 matmuls & -- \\
\texttt{GlobalStorePipe} & -- & -- & -- & \cellcolor{red!15}3 partial stores \\
\bottomrule
\end{tabularx}
\caption{Simplified per-task FPA schedule for \texttt{sparse\_attention\_partials}; time boundaries are exact, while event grouping and column widths are schematic.}
\label{fig:app-fpa-case-a-pipeline}
\end{figure}

\paragraph{Case B: A synchronous tiled load--compute loop.}
The second kernel reloads and merges the cross-kernel partial numerator through the following PlanDSL loop.

\begin{lstlisting}[language=PlanDSL,caption={Case B PlanDSL input: synchronous tiled reload and accumulation.},label={lst:app-fpa-case-tile}]
for sparse_tile in tiles(topk, 128):
    load partial_num_tile = partial_num[
        token_block, qo_head_block, sparse_tile, ckv_dim_block]
        from GlobalMemory to CoreMemory
    compute output_merge_scale = merge_scale_meta[sparse_tile]
        on GeneralUnit
    compute scaled_num = partial_num_tile * output_merge_scale
        on GeneralUnit
    compute num_acc = num_acc + scaled_num
        on GeneralUnit
\end{lstlisting}

Because \texttt{topk}=2,048 and the tile size is 128, the FPA expands the loop into 16 repeated event groups.
Each group contains one 4,096-byte synchronous load and three GeneralUnit events with costs of \(0.503652\), \(0.003564\), \(0.005000\), and \(0.005000\,\mu\mathrm{s}\), respectively.
Because the load is synchronous, the next tile starts only after the current load and all three computes finish, so the 16 groups do not overlap across tiles.
\begin{equation}
T_{\mathrm{tile\ loop}}
=16\times(0.503652+0.003564+0.005000+0.005000)
=8.275462\,\mu\mathrm{s}.
\label{eq:app-fpa-case-tile-loop}
\end{equation}
The first tile load starts at \(2.929476\,\mu\mathrm{s}\), the final accumulation ends at \(11.204939\,\mu\mathrm{s}\), and the final casts and store extend the representative-task makespan to \(11.716124\,\mu\mathrm{s}\).

The two event-level cases are finally aggregated into the three kernel-level time bounds shown in Table~\ref{tab:app-fpa-dsa-kernel-output}.
The three parallel axes generate \(8\times1\times16=128\) tasks for the partial kernel and \(8\times8\times1=64\) tasks for the output kernel.

\begin{table}[H]
\centering
\caption{Kernel-level FPA aggregation for the final A800 DSA case (\(\mu\mathrm{s}\)).}
\label{tab:app-fpa-dsa-kernel-output}
\scriptsize
\setlength{\tabcolsep}{4pt}
\renewcommand{\arraystretch}{1.12}
\begin{tabular}{@{}lrrrrrrrr@{}}
\toprule
\textbf{Kernel} & \textbf{Tasks} & \textbf{Workers} & \textbf{Waves} & \(\boldsymbol{L_k}\) & \(\boldsymbol{C_k}\) & \(\boldsymbol{S_k}\) & \(\boldsymbol{\widehat{T}_k}\) & \textbf{Limiter} \\
\midrule
\texttt{partials} & 128 & 108 & 2 & 40.876225 & 1.828286 & 11.432833 & 40.876225 & Memory \\
\texttt{output} & 64 & 108 & 1 & 3.825447 & 0.030046 & 11.716124 & 11.716124 & Schedule \\
\bottomrule
\end{tabular}
\end{table}

The \texttt{partials} and \texttt{output} rows denote \nolinkurl{sparse_attention_partials} and \nolinkurl{sparse_attention_output}, respectively. Their longer diagnostics are stated below to keep the numeric columns legible.
For \texttt{partials}, the memory bound dominates, two waits remain exposed, and the second wave uses only 20 of 108 workers.
For \texttt{output}, the schedule bound dominates, 16 synchronous tile reloads serialize, and the sole wave uses only 64 of 108 workers.

The two selected kernel bounds sum to \(52.592349\,\mu\mathrm{s}\), and two \(5\,\mu\mathrm{s}\) launch charges produce a final modeled time of \(62.592349\,\mu\mathrm{s}\).
The FPA additionally localizes spatial tail bubbles of \(4.657821\,\mu\mathrm{s}\) in the partial kernel's second wave and \(4.773236\,\mu\mathrm{s}\) in the output kernel's sole wave.
After population-weighted aggregation over all evaluated workloads, the plan's FPA objective is \(48.413219\,\mu\mathrm{s}\).
Beyond scalar time, the FPA reports \(25{,}510{,}400\) global-load bytes, \(4{,}342{,}272\) global-store bytes, and \(8{,}421{,}376\) bytes of cross-kernel materialization.
The output therefore identifies global traffic and exposed waits in the first stage and insufficient spatial parallelism and non-overlapped tile reloads in the second stage, rather than returning only a ranking scalar.

\section{Prompt for Upper Optimization Loop}
\label{app:upper-loop-details}

\subsection{Loop Overview}

The Upper Layer repeatedly analyzes, attributes, and revises within the PlanDSL decision space.
The FPA returns deterministic facts, the Performance Agent attributes one dominant bottleneck, and the Plan Agent uses planner-owned reflection to select one revision direction and produce the next complete program:
\begin{equation}
P_i
\xrightarrow{\mathrm{FPA}}
F_i^P
\xrightarrow{\mathrm{Performance\ Agent}}
r_i^P
\xrightarrow{\mathrm{Plan\ Agent}}
P_{i+1}.
\label{eq:app-upper-loop}
\end{equation}
The revised program re-enters the same fail-closed FPA, so an invalid revision never enters performance ranking.

\subsection{Prompt Summary}

The following templates retain the role, input, task, and output structure of the actual prompts while omitting the full DSL specification, operator definition, and large JSON evidence payloads.
Angle brackets denote artifacts injected at run time.

\noindent\textbf{Performance Agent prompt.}\par\smallskip

\begin{lstlisting}[language=PromptSpec,aboveskip=0.4em,belowskip=0.8em,caption={Simplified Performance Agent prompt.},label={lst:app-performance-agent-prompt}]
[SYSTEM]
You are the Performance Agent.
Use only FPA facts; never recompute modeled values.
Attribute bottlenecks, but do not select the next revision.

[INPUT]
plan: <current PlanDSL>
fpa:
  modeled_time: <weighted and worst time>
  kernel_bounds: <L_k, C_k, S_k>
  spatial: <tasks, waves, utilization>
  data_reuse: <traffic, reuse, materialization>
  pipeline: <schedule, waits, bubbles>
history: <prior directions and outcomes>

[OUTPUT]
dimension: <spatial | data_reuse | time_pipeline>
bottleneck: <one sentence>
evidence: <source-linked FPA facts>
preserve: <invariants>
\end{lstlisting}

\noindent\textbf{Plan Agent prompt.}\par\smallskip

\begin{lstlisting}[language=PromptSpec,aboveskip=0.4em,belowskip=0.8em,caption={Simplified Plan Agent prompt.},label={lst:app-plan-agent-prompt}]
[SYSTEM]
You are the Plan Agent.
Return PlanDSL, not CUDA or backend syntax.

[INPUT]
operator: <contract and reference semantics>
workloads: <shape contexts and weights>
hardware: <scopes, memories, compute units>
previous_plan: <complete PlanDSL or empty>
feedback: <dimension, bottleneck, evidence, invariants>
history: <attempted plan families>

[REQUIREMENTS]
- Select and apply one primary revision direction.
- Preserve semantics and cover every workload.
- Use only declared PlanDSL primitives.

[OUTPUT]
<one complete PlanDSL program; no prose>
\end{lstlisting}

\noindent\textbf{Validity-repair prompt.}\par\smallskip

\begin{lstlisting}[language=PromptSpec,aboveskip=0.4em,belowskip=0.8em,caption={Simplified validity-repair prompt.},label={lst:app-upper-repair-prompt}]
[SYSTEM]
Repair a candidate rejected by fail-closed validation.

[INPUT]
plan: <rejected PlanDSL>
failures: <source line, rule, required condition>

[OUTPUT]
<complete corrected PlanDSL; no prose>
\end{lstlisting}

\subsection{Compact Control Logic}

\begin{table}[H]
\centering
\caption{Frozen budgets and stopping rules for Upper PlanDSL optimization.}
\label{tab:app-upper-budgets}
\small
\setlength{\tabcolsep}{5pt}
\begin{tabular}{@{}p{0.35\textwidth}cp{0.40\textwidth}@{}}
\toprule
\textbf{Rule} & \textbf{Value} & \textbf{Meaning} \\
\midrule
Optimization rounds & 20 & Maximum Upper iterations \\
Candidate attempts per round & 3 & Maximum generation attempts, including same-round repairs \\
Convergence & 3 / \(2\%\) & Stop after three valid candidates each improve the historical best by less than \(2\%\) \\
Near-tie band & \(1\%\) & Compare worst-workload time, unresolved structural burden, then deterministic order \\
\bottomrule
\end{tabular}
\end{table}

\begin{algorithm}[H]
\caption{Compact FPA-feedback-driven Upper loop}
\label{alg:app-upper-loop}
\begin{algorithmic}[1]
\REQUIRE Operator \(O\), workload scope \(S\), hardware \(H\); budgets \(R=20\), \(A=3\)
\STATE \(P,F,r,\mathrm{history},\mathrm{candidates}\leftarrow\emptyset\)
\FOR{\(j=1,\ldots,R\)}
  \IF{the convergence rule is satisfied}
    \STATE \textbf{break}
  \ENDIF
  \STATE \(\mathrm{rejection}\leftarrow\emptyset\)
  \FOR{\(a=1,\ldots,A\)}
    \STATE \(P\leftarrow\mathrm{PlanAgent}(O,S,H,P,r,\mathrm{rejection},\mathrm{history})\)
    \STATE \(F\leftarrow\mathrm{FPA}(O,P,S,H)\)
    \IF{\(F\) reports that \(P\) is valid}
      \STATE \textbf{break}
    \ENDIF
    \STATE \(\mathrm{rejection}\leftarrow\mathrm{hard\_failures}(F)\)
  \ENDFOR
  \IF{\(F\) reports that \(P\) is invalid}
    \STATE fail the run
  \ENDIF
  \STATE \(r\leftarrow\mathrm{PerformanceAgent}(P,F,\mathrm{history})\)
  \STATE record valid \((P,F,r)\); update candidates and history
\ENDFOR
\RETURN the best valid program by weighted modeled time, with near ties resolved as above
\end{algorithmic}
\end{algorithm}

The selected program is frozen as \(P^\star\) and passed to Lower, while physical mapping, tiling, layouts, instructions, synchronization, and resource usage remain Lower decisions.

\section{Prompt for Lower Implementation}
\label{app:lower-details}

\subsection{Flow Overview}

The Lower Layer freezes the PlanDSL program selected by Upper as a logical contract and changes only CUDA-level realization details that preserve its obligations, such as physical mapping, micro-tiling, layout, instructions, synchronization, resource usage, and helper launches.
The Code Agent first generates a candidate implementation, which then passes through the Alignment, Correctness, and Performance stages:
\begin{equation}
P^\star
\xrightarrow{\mathrm{Code\ Agent}}
C_t
\xrightarrow{\mathrm{Alignment}}
C_t^{A}
\xrightarrow{\mathrm{Correctness}}
C_t^{V}
\xrightarrow{\mathrm{Timing/NCU}}
F_t^C.
\label{eq:app-lower-flow}
\end{equation}
The Alignment Reviewer checks whether the CUDA source realizes the frozen semantics, ownership, dataflow, dependencies, reuse, materialization, and compute hierarchy through permitted physical refinements.
A physical refinement may change micro-tiles, CTA mapping, workspace layout, synchronization, or decompose one logical kernel into helper launches, provided that the launches jointly realize the same logical stage without changing its observable dataflow.
The Correctness stage deterministically compiles the same source digest and compares it with the reference implementation, so it does not require an LLM prompt.
The Performance stage measures the same digest that passed the first two gates, and the NCU Reviewer reduces the profile evidence to one testable local revision.
Every repaired or optimized source receives a new digest and re-enters all gates, while a regression restores the fastest eligible historical version.

\subsection{Prompt Summary}

The following templates retain the roles, frozen inputs, constraints, and output structure of the actual prompts while omitting the full operator definition, PlanDSL specification, CUDA source, and large JSON evidence payloads.
Angle brackets denote artifacts injected at run time and not rewritten by the agent.

\noindent\textbf{CUDA Generator prompt.}\par\smallskip

\begin{lstlisting}[language=PromptSpec,aboveskip=0.4em,belowskip=0.8em,caption={Simplified CUDA Generator prompt.},label={lst:app-cuda-generator-prompt}]
[SYSTEM]
You are the CUDA Generator.
Realize the frozen PlanDSL as one complete CUDA source.

[INPUT]
operator: <semantics and ABI>
plan: <frozen PlanDSL>
scope: <workloads and target GPU>
baseline: <current source or empty>
feedback: <alignment, compilation, or correctness failures>

[REQUIREMENTS]
- Preserve semantics, owners, dependencies, and reuse.
- Lower every MatrixUnit to result-producing Tensor Core MMA.
- Physical micro-tiles and helper launches may refine a logical stage.
- Keep setup out of the steady-state runtime path.

[OUTPUT]
<complete compilable CUDA source; no prose>
\end{lstlisting}

\noindent\textbf{Alignment Reviewer prompt.}\par\smallskip

\begin{lstlisting}[language=PromptSpec,aboveskip=0.4em,belowskip=0.8em,caption={Simplified Alignment Reviewer prompt.},label={lst:app-alignment-reviewer-prompt}]
[SYSTEM]
You are an independent read-only Alignment Reviewer.
Judge the exact candidate digest against the frozen PlanDSL.

[INPUT]
operator: <semantics and ABI>
plan: <frozen PlanDSL>
candidate: <complete CUDA source and digest>
facts: <shape, hardware, and prior check results>

[OUTPUT]
verdict: <pass | fail>
checks:
  - category: <logical obligation or physical refinement>
    dsl_evidence: <minimal excerpt>
    cuda_evidence: <minimal excerpt>
blockers: <concrete repairs; empty on pass>
\end{lstlisting}

\noindent\textbf{NCU Reviewer prompt.}\par\smallskip

\begin{lstlisting}[language=PromptSpec,aboveskip=0.4em,belowskip=0.8em,caption={Simplified NCU Reviewer prompt.},label={lst:app-ncu-reviewer-prompt}]
[SYSTEM]
You are an independent read-only NCU Reviewer.
Use only same-digest measurements and recommend one action.

[INPUT]
plan: <frozen PlanDSL>
candidate: <aligned and correct source digest>
timing: <current result and compact history>
profile: <selected NCU metrics, at most 12>

[OUTPUT]
decision: <within_dsl | requires_dsl_deviation | stop>
bottleneck: <numeric evidence and attribution>
affected_dsl: <relevant clause>
physical_mapping: <one local transformation>
semantic_risks: <invariants to preserve>
\end{lstlisting}

\noindent\textbf{CUDA Optimizer prompt.}\par\smallskip

\begin{lstlisting}[language=PromptSpec,aboveskip=0.4em,belowskip=0.8em,caption={Simplified CUDA Optimizer prompt.},label={lst:app-cuda-optimizer-prompt}]
[SYSTEM]
You are the CUDA Optimizer.
Start from History Best and test exactly one hypothesis.

[INPUT]
plan: <frozen PlanDSL>
history_best: <fastest eligible complete source>
measurement: <same-digest timing and NCU evidence>
recommendation: <one bottleneck and physical mapping>
history: <recent measured and rejected changes>

[REQUIREMENTS]
- Preserve PlanDSL, semantics, ABI, and the caller stream.
- Do not repeat a measured non-improvement.
- Return a complete source, not a diff.

[OUTPUT]
<complete optimized CUDA source; no prose>
\end{lstlisting}

\subsection{Compact Gates and Stopping Rules}

\begin{table}[H]
\centering
\caption{Lower verification gates.}
\label{tab:app-lower-verification}
\small
\setlength{\tabcolsep}{5pt}
\begin{tabular}{@{}lp{0.68\textwidth}@{}}
\toprule
\textbf{Gate} & \textbf{Admission condition} \\
\midrule
Alignment & The exact source digest semantically realizes every frozen logical PlanDSL obligation; micro-tiling, physical mapping, workspace layout, synchronization, and helper-launch decomposition are permitted refinements when they preserve the logical stage and observable dataflow. \\
Compilation & The candidate builds through the official extension or loader path without changing its source or ABI. \\
Correctness & Every selected workload matches the reference within the required numerical tolerance. \\
Performance & Timing and NCU evidence are recorded only for the same aligned and correct digest. \\
Clean replay & The selected final digest passes correctness and timing again in a fresh process. \\
\bottomrule
\end{tabular}
\end{table}

\begin{table}[H]
\centering
\caption{Frozen Lower budgets and stopping rules for the reported experiments.}
\label{tab:app-lower-budgets}
\small
\setlength{\tabcolsep}{5pt}
\begin{tabular}{@{}p{0.35\textwidth}cp{0.40\textwidth}@{}}
\toprule
\textbf{Rule} & \textbf{Value} & \textbf{Meaning} \\
\midrule
Alignment / Correctness / NCU versions & 3 / 10 / 10 & Maximum new source versions by stage \\
NCU executions & 10 & Maximum profiling runs \\
Reviewer retries & 2 & Same-evidence retries without a new source \\
Convergence & 3 / \(2\%\) & Stop after three eligible sub-threshold proposals \\
Wall-clock limit & 5400 s & Limit for the complete Lower run \\
\bottomrule
\end{tabular}
\end{table}

Only a measurement across all evaluated workloads that passes Alignment and Correctness may establish or update History Best.
At termination by convergence, exhausted budget, wall time, or reviewer stop, Lower restores the fastest eligible source and performs clean replay.

\clearpage
\section{Experimental Protocol and Benchmark}
\label{app:experimental-protocol}

\subsection{Selection and Benchmark Coverage}

To ensure a \textbf{fair and comprehensive evaluation}, we fix both representative benchmark suites before examining final outcomes, cover \textbf{all major operator families and execution patterns} targeted by our evaluation, and evaluate every method on exactly the same tasks and inputs.

FlashInferBench represents production inference kernels, while KernelBench spans individual operators, fused chains, and complete graphs. The selected tasks cover diverse shapes and difficulty levels, and final performance is never a selection criterion. A800 and H100 are evaluated as separate targets, each using the same matching hardware profile and physical device across methods throughout generation and replay.

\paragraph{FlashInferBench: 10  definitions and 426 workloads.}

FlashInferBench-10 (FB-10) provides complete within-definition coverage: it includes all 426 official workload records attached to the 10 selected definitions and requires one source artifact to serve every workload of a definition (Table~\ref{tab:app-fb10-inventory}). No workload or shape is filtered after generation. Workloads are identified by UUID: repeated axis tuples denote distinct serialized inputs, listed axes are not Cartesian products, and ranges show only observed minima and maxima.

\begin{table}[h]
\centering
\caption{Exact FB-10 definitions and complete attached workload scope.}
\label{tab:app-fb10-inventory}
\scriptsize
\setlength{\tabcolsep}{3pt}
\begin{tabular}{@{}>{\raggedright\arraybackslash}p{0.41\textwidth}rp{0.43\textwidth}@{}}
\toprule
\textbf{Definition} & \textbf{No.} & \textbf{Manifest scope} \\
\midrule
\nolinkurl{dsa_sparse_attention_h16_ckv512_kpe64_topk2048_ps64} & 23 & Decode tokens \(\{1,2,6,7,8\}\); 8462 pages; repeated data instances \\
\nolinkurl{gdn_decode_qk4_v8_d128_k_last} & 54 & Batch \(\{1,4,8,16,32,48,64\}\); distinct state/input instances \\
\nolinkurl{gdn_prefill_qk4_v8_d128_k_last} & 100 & Sequences 1--57; total sequence length 6--8192; 77 distinct axis tuples plus repeated inputs \\
\nolinkurl{gemm_n4096_k4096} & 43 & \makecell[l]{\(M\in\{1,2,4,7,8,15,16,24,32,35,40,48,\)\\\(56,64,70,72,80,88,96,104,112,120,128,136,\)\\\(144,152,160,168,176,184,192,200,208,216,224,\)\\\(232,240,248,256,972,2053,2379,8192\}\)} \\
\nolinkurl{gqa_paged_decode_h32_kv8_d128_ps1} & 48 & Batch \(\{1,16,64\}\); indptr length \(\{2,17,65\}\); 2--58966 KV indices and 11--81390 pages \\
\nolinkurl{gqa_paged_prefill_causal_h32_kv8_d128_ps1} & 38 & Total query tokens 1--16384; indptr length 2--53; 1--2560 KV indices and 2--716370 pages \\
\nolinkurl{gqa_ragged_prefill_causal_h32_kv8_d128} & 21 & Equal query/KV totals \(\{1,7,18,35,71,81,92,982,12571,12845,13557\}\); indptr length \(\{2,3,6,11,16,26,37\}\) \\
\nolinkurl{mla_paged_decode_h16_ckv512_kpe64_ps1} & 47 & Batch \(\{1,16,64\}\); indptr length \(\{2,17,65\}\); 8--75145 KV indices; 989669 pages \\
\nolinkurl{mla_paged_prefill_causal_h16_ckv512_kpe64_ps1} & 38 & Total query tokens 1--16384; indptr length 2--57; 5--17759 KV indices; 989669 pages \\
\nolinkurl{rmsnorm_h4096} & 14 & \makecell[l]{Batch \(\{1,7,15,16,34,63,64,79,170,\)\\\(8804,10827,11832,14418,14509\}\)} \\
\bottomrule
\end{tabular}
\end{table}

The 10 definitions cover all major production-inference patterns studied in this paper: sparse, paged, and ragged attention in decode and prefill; recurrent gated-delta computation; GEMM; and normalization. They expose irregular load balance and page traversal (DSA/GQA/MLA), recurrent state and sequence tiling (GDN), MatrixUnit utilization across \(M\) regimes (GEMM), and bandwidth-efficient reduction (RMSNorm). Retaining every attached workload covers the complete selected shape range and prevents specialization to a preferred reported shape.

\paragraph{KernelBench: 10 tasks.}

KernelBench-10 (KB-10) covers all three KernelBench task granularities: five Level-1, three Level-2, and two Level-3 tasks spanning individual operators, fused chains, attention, and complete graphs. Reporting preserves this 5/3/2 grouping, and every method uses the same fixed float32 configuration from each official task file (Table~\ref{tab:app-kb10-inputs}).

\begin{table}[h]
\centering
\caption{Exact KB-10 task names, input shapes, and fixed constructor parameters.}
\label{tab:app-kb10-inputs}
\scriptsize
\setlength{\tabcolsep}{3pt}
\begin{tabular}{@{}p{0.40\textwidth}p{0.25\textwidth}p{0.27\textwidth}@{}}
\toprule
\textbf{Official task} & \textbf{Input shape} & \textbf{Fixed parameters} \\
\midrule
L1-26: GELU & \([4096,393216]\) & None \\
L1-33: BatchNorm2D & \([64,64,512,512]\) & Features 64 \\
L1-35: GroupNorm & \([112,64,512,512]\) & 64 channels, 8 groups \\
L1-42: Max Pooling 2D & \([32,64,512,512]\) & Kernel 4, stride 1, padding 1, dilation 1 \\
L1-57: Transposed Conv2D, square input and kernel & \([8,64,1024,1024]\) & 64 output channels, kernel 3 \\
L2-1: Conv2D + ReLU + Bias & \([128,64,128,128]\) & 128 output channels, kernel 3, bias \([128,1,1]\) \\
L2-17: Conv2D + InstanceNorm + Divide & \([128,64,128,128]\) & 128 output channels, kernel 3, divisor 2 \\
L2-27: Conv3D + HardSwish + GroupNorm + Mean & \([1024,3,16,32,32]\) & 16 output channels, kernel 4, 4 groups \\
L3-4: LeNet-5 & \([4096,1,32,32]\) & 20 output classes \\
L3-50: ReLU Self-Attention & \([16,1024,768]\) & 12 heads, maximum sequence length 1024 \\
\bottomrule
\end{tabular}
\end{table}

Together, the three levels cover optimization granularities from individual kernels to complete graphs. Level-1 exercises elementwise throughput, reductions, spatial reuse, and conflicting output ownership; Level-2 tests heterogeneous fusion and intermediate materialization; and Level-3 tests graph partitioning, cross-layer reuse, and multi-stage attention dataflow.

\subsection{Evaluation and Reproducibility Protocol}

Experiments are conducted on NVIDIA A800 and H100 GPUs. On A800, FlashInferBench uses PyTorch 2.13.0+cu130 with CUDA 12.4, while KernelBench uses PyTorch 2.12.0+cu130 with CUDA 13.0. On H100, both benchmarks use PyTorch 2.12.0+cu130 with CUDA 13.0.

For FlashInferBench, correctness uses \(\operatorname{atol}=\operatorname{rtol}=10^{-2}\); each trial has 10 warm-up runs and 50 timed runs, and each workload is evaluated over 3 trials. For KernelBench, the strict correctness check uses \(\operatorname{atol}=\operatorname{rtol}=10^{-5}\), with a relaxed threshold of \(10^{-3}\); each artifact has 5 warm-up runs and 20 timed runs, while \texttt{torch.compile} receives 3 additional warm-up runs.

\paragraph{LLM setup and budgets.}

GPT-5.5 serves as the base model for all agents in \workname; external methods retain their declared models. Upper planning uses temperature 0.35 and at most three attempts per round, with the prompt payload and full-system-prompt SHA-256 archived. Role prompts appear in Listings~\ref{lst:app-performance-agent-prompt}--\ref{lst:app-upper-repair-prompt} and~\ref{lst:app-cuda-generator-prompt}--\ref{lst:app-cuda-optimizer-prompt}. Per-call output caps are 32,768 tokens for generation/review, 4,096 for schedule proposals, and 512 for case selection. Total token consumption is recorded across all calls without a cross-call token cutoff. Benchmark input generation and replay use a fixed seed (42).

\begin{table}[h]
\centering
\caption{End-to-end search budgets used by \workname.}
\label{tab:app-end-to-end-budgets}
\scriptsize
\setlength{\tabcolsep}{3pt}
\begin{tabular}{@{}p{0.25\textwidth}p{0.24\textwidth}p{0.43\textwidth}@{}}
\toprule
\textbf{Stage} & \textbf{Frozen budget} & \textbf{Stopping behavior} \\
\midrule
Upper & 20 rounds; 3 attempts per round & Stop after 3 valid candidates each improve the historical best by less than 2\%, or when the iteration/attempt limit is exhausted \\
Lower source revisions & 3 / 10 / 10 Alignment, Correctness, and NCU versions & Stop on convergence, exhausted stage budget, reviewer stop, or the wall-clock limit \\
Lower evidence & 10 NCU executions; 2 same-evidence reviewer retries & A retry does not create a new source version; only aligned and correct candidates are eligible \\
Lower wall clock & 5400 s per complete Lower run & Restore the fastest eligible source and perform clean replay at every terminal condition \\
\bottomrule
\end{tabular}
\end{table}

These limits match Tables~\ref{tab:app-upper-budgets} and~\ref{tab:app-lower-budgets}. Upper has no wall-clock cutoff, and token use cannot trigger selection or early stopping.

\subsection{Baselines, Fairness, and Metrics}

\paragraph{Baselines and comparable evaluation.}

We compare five categories: (1) FlashInfer and \texttt{torch.compile}; (2) direct generation with GPT-5.5, Claude Opus 4.8, and GLM-5.2; (3) Codex, Claude Code, and OpenCode; (4) KDA, AKO, CUDA-LLM, CUDAForge, and AKG; and (5) KSearch. Each baseline follows the stopping rule specified in its original paper and runs until convergence under that rule.

Fairness is enforced by giving every method on a device the exact same tasks and inputs, task semantics, target device, aggregation rules, and paired reference in the same evaluator process. Each system runs to convergence under its published protocol and stopping criterion so that complete end-to-end systems are compared under a unified measurement contract. Unsupported, unavailable, and invalid entries are reported distinctly.

For \workname, prompts, tools, task order, hardware profile, run ID, and the Upper/Lower limits in Tables~\ref{tab:app-upper-budgets} and~\ref{tab:app-lower-budgets} are frozen in the run manifest. Each task--device cell runs one search; the fastest eligible candidate is selected best-of-run and verified via independent clean replay. Baselines retain their native selection rules (FlashInferBench reports replay medians).

\rev{To assess search stability across stochastic LLM trajectories, we repeat end-to-end optimization five independent times from an empty search history under the same frozen manifest on four representative FlashInferBench tasks (DSA sparse attention, GQA ragged prefill, RMSNorm, and GDN decode). Table~\ref{tab:app-search-variance} reports the mean and standard deviation of the speedup over PyTorch Eager. Across all four tasks, the relative standard deviation remains within \(10.1\%\), confirming consistent performance across independent runs.}

\begin{table}[h]
\centering
\caption{Search stability: mean \(\pm\) standard deviation of the speedup over PyTorch Eager across five independent searches per task.}
\label{tab:app-search-variance}
\scriptsize
\setlength{\tabcolsep}{4pt}
\begin{tabular}{lccc}
\toprule
\textbf{Task} & \textbf{Speedup (mean \(\pm\) std)} & \textbf{Rel. std} & \textbf{Benchmark} \\
\midrule
DSA sparse attention & \(75.64\times \pm 5.49\times\) & 7.3\% & FB-10 \\
GQA ragged prefill & \(42.46\times \pm 3.12\times\) & 7.3\% & FB-10 \\
RMSNorm & \(8.38\times \pm 0.85\times\) & 10.1\% & FB-10 \\
GDN decode & \(702.13\times \pm 32.04\times\) & 4.6\% & FB-10 \\
\bottomrule
\end{tabular}
\end{table}

\paragraph{Speedup calculation.}

For method \(m\), task \(i\), and hardware \(H\), speedup over PyTorch Eager is
\begin{equation}
s_{m,i,H}=\frac{T_{\mathrm{eager},i,H}}{T_{m,i,H}},
\label{eq:app-raw-speedup}
\end{equation}
where \(T\) denotes latency. We then normalize by the expert or library baseline \(L\) and take the geometric mean over the valid task set \(V_{m,H}\):
\begin{equation}
r_{m,i,H}=\frac{s_{m,i,H}}{s_{L,i,H}},\qquad
R_{m,H}=\exp\!\left(\frac{1}{|V_{m,H}|}
\sum_{i\in V_{m,H}}\log r_{m,i,H}\right),
\label{eq:app-library-relative-geomean}
\end{equation}
Here, \(L\) is FlashInfer for FB-10 and \texttt{torch.compile} for KB-10. A value \(s_{m,i,H}>1\) means faster than Eager, while \(r_{m,i,H}>1\) and \(R_{m,H}>1\) mean faster than \(L\). \rev{Following KernelBench-Verified/KernelGenBench, missing and \texttt{invalid} implementations are excluded from \(V_{m,H}\); when \(L\) lacks support for a task (\texttt{N/A}), we use PyTorch Eager (\(s_{L,i,H}=1.0\)) as the denominator.}

\clearpage

\section{Additional Experimental Results}
\label{app:additional-results}

\subsection{Complete Per-Task Benchmark Results}
\label{app:complete-benchmark-results}

We refer to the ten selected FlashInferBench definitions collectively as \emph{FlashInferBench-10} (FB-10) and to the ten selected KernelBench tasks collectively as \emph{KernelBench-10} (KB-10).
Both complete appendix tables use PyTorch Eager as the denominator, placing expert libraries, generated kernels, and our method on the same per-task reference scale.
This differs from the main-paper presentation, which reports speedup over the corresponding expert implementation: FlashInfer Library for FlashInferBench-10 and \texttt{torch.compile} for KernelBench-10.

\subsubsection{Complete FlashInferBench-10 Results}

Table~\ref{tab:flashinfer_results} reports all ten FlashInferBench-10 definitions on A800 and H100.
Each valid cell is the geometric-mean speedup over PyTorch Eager across all evaluated workloads for the corresponding operator.
\textit{invalid} denotes a generated artifact that fails compilation, interface, or correctness checks.
N/A denotes an operator--hardware pair unsupported by the expert library (e.g., FlashInfer does not provide GDN Prefill on A800).
The \texttt{--} marker denotes a method--task pair with no recorded measurement artifact.
Thus this table provides per-definition results on the PyTorch-Eager reference scale, whereas the main paper presents results relative to the FlashInfer expert library.

\begingroup


\definecolor{sectiongray}{HTML}{ECECEC}
\definecolor{oursrow}{HTML}{ECEBFF}

\providecommand{\invalid}{}
\renewcommand{\invalid}{\textcolor{gray!65}{invalid}}
\providecommand{\napp}{}
\renewcommand{\napp}{\textcolor{gray!65}{N/A}}
\providecommand{\missing}{}
\renewcommand{\missing}{\textcolor{gray!65}{--}}

\providecommand{\best}{}
\renewcommand{\best}[1]{{\bfseries #1}}
\providecommand{\second}{}
\renewcommand{\second}[1]{\underline{#1}}

\providecommand{\speedup}{}
\renewcommand{\speedup}[1]{%
  \num[
    round-mode=places,
    round-precision=2,
    minimum-decimal-digits=2,
    number-mode=text,
    reset-text-series=false,
    reset-text-family=false
  ]{#1}\,$\times$%
}

\providecommand{\category}{}
\renewcommand{\category}[1]{%
  & \multicolumn{11}{@{}>{\columncolor{sectiongray}[0pt][0pt]}l@{}}{%
      \hspace{\tabcolsep}\textit{\textbf{#1}}%
    } \\
}

\providecommand{\hardwarecategory}{}
\renewcommand{\hardwarecategory}[3][18]{%
  \multirow{#1}{*}{\underline{\textit{\textbf{#2}}}}
  & \multicolumn{11}{@{}>{\columncolor{sectiongray}[0pt][0pt]}l@{}}{%
      \hspace{\tabcolsep}\textit{\textbf{#3}}%
    } \\
}

\begin{table}[H]
\centering
\caption{Comparison of speedup over PyTorch Eager on \textbf{FlashInferBench-10}
across \textbf{A800} and \textbf{H100}. }
\label{tab:flashinfer_results}
\scriptsize
\setlength{\tabcolsep}{3.0pt}
\renewcommand{\arraystretch}{1.02}
\resizebox{\textwidth}{!}{%
\begin{tabular}{@{}c|l *{10}{c}}
\toprule
\textbf{Hardware} & \textbf{Method} & \makecell{\textbf{DSA Sparse}\\\textbf{Attention}} & \makecell{\textbf{GDN}\\\textbf{Prefill}} & \makecell{\textbf{GDN}\\\textbf{Decode}} & \makecell{\textbf{GQA Paged}\\\textbf{Prefill}} & \makecell{\textbf{GQA Paged}\\\textbf{Decode}} & \makecell{\textbf{GQA Ragged}\\\textbf{Prefill}} & \makecell{\textbf{MLA Paged}\\\textbf{Prefill}} & \makecell{\textbf{MLA Paged}\\\textbf{Decode}} & \textbf{GEMM} & \textbf{RMSNorm} \\
\midrule

\hardwarecategory[20]{A800}{Expert / Library}
& FlashInfer & \speedup{8.73} & N/A & \speedup{210.37} & \speedup{154.55} & \speedup{213.16} & \speedup{6.88} & \speedup{152.04} & \speedup{39.24} & N/A  & \speedup{4.71} \\
\cmidrule(l){2-12}
\category{LLM-direct}
& GPT-5.5 & \speedup{9.02} & \second{\speedup{317.78}} & \speedup{131.23} & \invalid & \speedup{257.41} & \speedup{13.56} & \speedup{179.53} & \speedup{59.59} & \invalid & \speedup{4.80} \\
& Claude Opus 4.8 & \speedup{27.44} & \speedup{151.37} & \speedup{152.57} & \invalid & \speedup{90.40} & \invalid & \invalid & \speedup{43.92} & \speedup{0.52} & \speedup{3.80} \\
& GLM-5.2 & \invalid & \speedup{157.74} & \speedup{202.65} & \invalid & \speedup{578.04} & \speedup{3.65} & \speedup{92.31} & \speedup{39.94} & \speedup{0.537} & \speedup{4.13} \\
\cmidrule(l){2-12}
\category{Official Harness}
& Codex (GPT-5.5-xhigh) & \speedup{26.49} & \speedup{217.64} & \speedup{388.38} & \speedup{496.09} & \speedup{538.25} & \second{\speedup{33.49}} & \speedup{216.54} & \speedup{54.99} & \speedup{0.55} & \speedup{7.98} \\
& OpenCode (GLM-5.2) & \speedup{27.77} & \speedup{277.13} & \speedup{308.11} & \second{\speedup{1825.11}} & \speedup{489.16} & \speedup{6.85} & \second{\speedup{239.26}} & \speedup{35.94} & \speedup{0.65} & \speedup{7.96} \\
& Claude Code (Opus 4.8) & \speedup{30.4950} & \speedup{99.7154} & \speedup{297.4815} & \invalid & \speedup{296.1430} & \invalid & \invalid & \speedup{26.4431} & \speedup{0.6702} & \speedup{3.7825} \\
\cmidrule(l){2-12}
\category{Kernel Agent}
& KDA & \speedup{26.82} & \speedup{214.25} & \speedup{366.41} & \speedup{393.99} & \speedup{158.35} & \speedup{21.75} & \speedup{206.98} & \second{\speedup{66.96}} & \invalid & \second{\speedup{8.03}} \\
& AKO & \second{\speedup{46.78}} & \speedup{226.61} & \speedup{487.09} & \speedup{1081.36} & \speedup{623.17} & \speedup{17.45} & \speedup{132.48} & \speedup{31.83} & \invalid & \speedup{7.49} \\
& CUDA-LLM & \speedup{27.64} & \invalid & \second{\speedup{642.78}} & \speedup{911.34} & \second{\speedup{673.47}} & \speedup{6.30} & \speedup{11.96} & \speedup{32.08} & \invalid & \speedup{4.75} \\
& CUDAForge & \speedup{32.22} & \speedup{249.02} & \speedup{475.74} & \invalid & \speedup{555.37} & \speedup{10.30} & \speedup{89.81} & \speedup{7.33} & \invalid & \speedup{6.12} \\
& AKG & \speedup{32.83} & \speedup{224.82} & \speedup{283.49} & \invalid & \speedup{363.77} & \speedup{12.02} & \speedup{79.51} & \speedup{38.24} & \second{\speedup{0.71}} & \speedup{3.89} \\
\cmidrule(l){2-12}
\category{Evolve}
& KSearch & \speedup{34.94} & \speedup{37.25} & \speedup{375.24} & \invalid & \speedup{254.23} & \speedup{9.89} & \speedup{90.24} & \speedup{2.29} & \invalid & \speedup{7.87} \\
\cmidrule(l){2-12}
\category{Ours}
\rowcolor{oursrow}\cellcolor{white} & \textbf{\workname} & \best{\speedup{75.638}} & \best{\speedup{337.383415}} & \best{\speedup{703.071408}} & \best{\speedup{2051.191355}} & \best{\speedup{698.332141}} & \best{\speedup{42.460175}} & \best{\speedup{310.148164}} & \best{\speedup{74.074446}} & \best{\speedup{0.901828}} & \best{\speedup{8.144188}} \\

\midrule

\hardwarecategory[20]{H100}{Expert / Library}
& FlashInfer & \speedup{12.04} & \best{\speedup{626.471}} & \speedup{389.655} & \speedup{43.420} & \speedup{195.768} & \speedup{1.584} & \speedup{187.675} & \speedup{49.201} & N/A  & \second{\speedup{8.325}} \\
\cmidrule(l){2-12}
\category{LLM-direct}
& GPT-5.5 & \invalid & \speedup{115.889477} & \speedup{412.920806} & \missing & \speedup{155.504191} & \speedup{13.326919} & \missing & \invalid & \speedup{0.446748} & \speedup{3.030999} \\
& Claude Opus 4.8 & \speedup{24.059921} & \speedup{63.637864} & \speedup{265.362398} & \missing & \speedup{262.616293} & \speedup{6.756645} & \missing & \invalid & \speedup{0.408191} & \speedup{2.810820} \\
& GLM-5.2 & \speedup{6.086} & \invalid & \invalid & \invalid & \best{\speedup{642.709}} & \speedup{3.685} & \invalid & \invalid & \second{\speedup{0.655}} & \speedup{8.161} \\
\cmidrule(l){2-12}
\category{Official Harness}
& Codex (GPT-5.5-xhigh) & \speedup{25.629117} & \speedup{61.911802} & \speedup{844.926641} & \missing & \speedup{213.506211} & \speedup{14.188989} & \missing & \invalid & \missing & \speedup{5.087928} \\
& OpenCode (GLM-5.2) & \speedup{11.885960} & \invalid & \speedup{353.811496} & \speedup{732.896963} & \speedup{230.931798} & \speedup{14.771947} & \speedup{45.407318} & \second{\speedup{73.234226}} & \speedup{0.490484} & \speedup{4.521070} \\
& Claude Code (Opus 4.8) & \speedup{5.963} & \speedup{14.868} & \second{\speedup{1263.651}} & \speedup{268.306} & \speedup{56.702} & \second{\speedup{36.080}} & \speedup{15.721} & \speedup{25.718} & \speedup{0.483} & \speedup{3.011} \\
\cmidrule(l){2-12}
\category{Kernel Agent}
& KDA & \speedup{7.000417} & \speedup{274.980309} & \speedup{437.194483} & \speedup{1188.107060} & \speedup{269.507469} & \speedup{9.438044} & \missing & \invalid & \missing & \speedup{4.657583} \\
& AKO & \second{\speedup{26.824193}} & \speedup{332.650753} & \speedup{545.654401} & \missing & \speedup{70.089324} & \speedup{7.560344} & \missing & \invalid & \missing & \speedup{4.801867} \\
& CUDA-LLM & \speedup{10.834976} & \speedup{160.555938} & \speedup{593.423348} & \second{\speedup{2133.750665}} & \speedup{155.780370} & \speedup{15.648951} & \second{\speedup{115.339338}} & \speedup{15.862938} & \missing & \speedup{4.377178} \\
& CUDAForge & \speedup{26.767253} & \speedup{171.100195} & \speedup{758.814053} & \speedup{1387.053977} & \speedup{144.239199} & \speedup{11.641176} & \speedup{75.811413} & \speedup{10.724396} & \missing & \speedup{4.803275} \\
& AKG & \speedup{13.930051} & \missing & \speedup{58.481630} & \speedup{658.391650} & \speedup{357.747665} & \speedup{15.436931} & \missing & \speedup{21.424353} & \speedup{0.535994} & \speedup{2.944784} \\
\cmidrule(l){2-12}
\category{Evolve}
& KSearch & \speedup{4.231309} & \speedup{136.405484} & \speedup{493.570699} & \invalid & \speedup{98.461407} & \speedup{9.866772} & \missing & \speedup{2.128780} & \missing & \speedup{3.999785} \\
\cmidrule(l){2-12}
\category{Ours}
\rowcolor{oursrow}\cellcolor{white} & \textbf{\workname} & \best{\speedup{91.846662}} & \second{\speedup{394.243860}} & \best{\speedup{1391.994407}} & \best{\speedup{3607.681979}} & \second{\speedup{585.503681}} & \best{\speedup{87.404150}} & \best{\speedup{536.201039}} & \best{\speedup{185.824240}} & \best{\speedup{1.050317}} & \best{\speedup{8.549039}} \\
\bottomrule
\end{tabular}%
}
\end{table}

\endgroup

\clearpage
\subsubsection{Complete KernelBench-10 Results}

Table~\ref{tab:kernelbench_results} reports all ten fixed KernelBench-10 tasks on A800 and H100, grouped by the official three level split.
All numeric values are likewise speedups over PyTorch Eager, and \textit{invalid} and \texttt{--} retain the definitions above.
In contrast, the main-paper KernelBench-10 results use \texttt{torch.compile} as the expert implementation baseline.

\begingroup

\definecolor{sectiongray}{HTML}{ECECEC}
\definecolor{oursrow}{HTML}{ECEBFF}

\providecommand{\invalid}{}
\renewcommand{\invalid}{\textcolor{gray!65}{invalid}}
\providecommand{\napp}{}
\renewcommand{\napp}{\textcolor{gray!65}{N/A}}
\providecommand{\missing}{}
\renewcommand{\missing}{\textcolor{gray!65}{--}}

\providecommand{\best}{}
\renewcommand{\best}[1]{{\bfseries #1}}
\providecommand{\second}{}
\renewcommand{\second}[1]{\underline{#1}}

\providecommand{\speedup}{}
\renewcommand{\speedup}[1]{%
  \num[
    round-mode=places,
    round-precision=2,
    minimum-decimal-digits=2,
    number-mode=text,
    reset-text-series=false,
    reset-text-family=false
  ]{#1}\,$\times$%
}

\providecommand{\category}{}
\renewcommand{\category}[1]{%
  & \multicolumn{11}{@{}>{\columncolor{sectiongray}[0pt][0pt]}l@{}}{%
      \hspace{\tabcolsep}\textit{\textbf{#1}}%
    } \\
}

\providecommand{\hardwarecategory}{}
\renewcommand{\hardwarecategory}[2]{%
  \multirow{18}{*}{\underline{\textit{\textbf{#1}}}}
  & \multicolumn{11}{@{}>{\columncolor{sectiongray}[0pt][0pt]}l@{}}{%
      \hspace{\tabcolsep}\textit{\textbf{#2}}%
    } \\
}

\begin{table}[H]
\centering
\caption{Comparison of speedup over PyTorch Eager on \textbf{KernelBench-10} workloads across \textbf{A800} and \textbf{H100}.}
\label{tab:kernelbench_results}

\scriptsize
\setlength{\tabcolsep}{2.8pt}
\renewcommand{\arraystretch}{1.02}

\resizebox{\textwidth}{!}{%
\begin{tabular}{@{}c|l *{10}{c}@{}}
\toprule
\multirow{2}{*}{\textbf{Hardware}} & \multirow{2}{*}{\textbf{Method}} & \multicolumn{5}{c}{\textbf{Level 1}} & \multicolumn{3}{c}{\textbf{Level 2}} & \multicolumn{2}{c}{\textbf{Level 3}} \\
\cmidrule(lr){3-7}\cmidrule(lr){8-10}\cmidrule(l){11-12}
& & \textbf{GELU} & \textbf{BatchNorm} & \textbf{GroupNorm} & \textbf{MaxPool2D} & \textbf{ConvTranspose2D} & \makecell{\textbf{Conv2D + ReLU}\\\textbf{+ BiasAdd}} & \makecell{\textbf{Conv2D + IN}\\\textbf{+ Divide}} & \makecell{\textbf{Conv3D + HSwish}\\\textbf{+ GN + Mean}} & \textbf{LeNet5} & \textbf{ReLUSelfAttn.} \\
\midrule

\hardwarecategory{A800}{Expert / Library}
& torch.compile & \speedup{1.011613} & \speedup{1.328913} & \speedup{1.336914} & \speedup{2.882565} & \speedup{0.883671} & \second{\speedup{1.422813}} & \speedup{1.310046} & \speedup{1.387721} & \speedup{1.225264} & \speedup{1.34754} \\
\cmidrule(l){2-12}

\category{LLM-direct}
& GPT-5.5 & \speedup{1.014382} & \speedup{1.283154} & \speedup{1.149798} & \speedup{2.297204} & \speedup{0.386991} & \speedup{0.668516} & \speedup{0.159578} & \speedup{1.509607} & \speedup{2.902896} & \missing \\
& Claude Opus 4.8 & \speedup{1.013575} & \speedup{1.281363} & \speedup{1.351301} & \speedup{1.495685} & \speedup{0.015065} & \speedup{0.044294} & \speedup{0.067816} & \speedup{1.138301} & \speedup{0.851817} & \speedup{2.934276} \\
& GLM-5.2 & \speedup{0.995736} & \speedup{1.240118} & \speedup{1.31409} & \speedup{1.985914} & \speedup{0.04218} & \speedup{0.062326} & \speedup{0.061768} & \speedup{0.401858} & \missing & \missing \\
\cmidrule(l){2-12}

\category{Official Harness}
& Codex (GPT-5.5-xhigh) & \second{\speedup{1.019815}} & \speedup{1.279904} & \speedup{1.360404} & \speedup{4.471397} & \speedup{0.618918} & \speedup{1.133405} & \speedup{1.394714} & \speedup{1.895735} & \speedup{2.444379} & \invalid \\
& Claude Code (Opus 4.8) & \speedup{0.972555} & \speedup{0.999366} & \missing & \speedup{1.434528} & \missing & \missing & \missing & \missing & \speedup{2.336273} & \missing \\
& OpenCode (GLM-5.2) & \speedup{1.013267} & \second{\speedup{1.347828}} & \second{\speedup{1.37293}} & \speedup{2.851915} & \speedup{0.58119} & \speedup{1.221615} & \speedup{1.383962} & \speedup{1.568488} & \speedup{3.248721} & \speedup{1.898137} \\
\cmidrule(l){2-12}

\category{Kernel Agent}
& KDA & \speedup{1.013211} & \speedup{1.315049} & \speedup{1.362686} & \speedup{5.987734} & \speedup{0.959307} & \speedup{1.100293} & \speedup{0.961797} & \speedup{1.573941} & \speedup{2.038012} & \speedup{2.423186} \\
& AKO & \speedup{1.016863} & \speedup{1.265153} & \speedup{1.310495} & \speedup{4.435503} & \speedup{1.139834} & \speedup{1.263762} & \speedup{1.083578} & \speedup{1.087562} & \speedup{2.073652} & \speedup{3.10899} \\
& CUDA-LLM & \speedup{1.00559} & \speedup{1.287424} & \speedup{1.333365} & \speedup{5.480729} & \second{\speedup{1.14632}} & \speedup{1.385494} & \speedup{1.116274} & \speedup{1.29} & \speedup{1.340891} & \second{\speedup{3.226831}} \\
& CUDAForge & \speedup{0.062271} & \speedup{1.3107} & \speedup{1.063135} & \speedup{2.392543} & \speedup{0.122026} & \speedup{0.037398} & \speedup{0.280536} & \speedup{0.683781} & \speedup{2.141927} & \speedup{1.04835} \\
& AKG & \speedup{1.013755} & \speedup{1.328} & \speedup{1.36395} & \best{\speedup{6.949866}} & \missing & \speedup{0.431205} & \missing & \missing & \speedup{0.620601} & \speedup{1.235586} \\
\cmidrule(l){2-12}

\category{Evolve}
& KSearch & \speedup{1.013437} & \speedup{1.281319} & \speedup{1.321241} & \second{\speedup{6.523239}} & \speedup{1.051468} & \speedup{0.999591} & \second{\speedup{1.796787}} & \second{\speedup{2.858952}} & \second{\speedup{3.364716}} & \missing \\
\cmidrule(l){2-12}

\category{Ours}
\rowcolor{oursrow}\cellcolor{white} & \textbf{\workname} & \best{\speedup{1.023395}} & \best{\speedup{1.786192}} & \best{\speedup{1.666503}} & \speedup{6.349446} & \best{\speedup{1.331276}} & \best{\speedup{1.555908}} & \best{\speedup{2.060079}} & \best{\speedup{5.063862}} & \best{\speedup{4.187665}} & \best{\speedup{3.446678}} \\

\midrule

\hardwarecategory{H100}{Expert / Library}
& torch.compile & \speedup{0.991} & \second{\speedup{2.158}} & \speedup{1.503} & \speedup{2.921} & \best{\speedup{1.032}} & \best{\speedup{2.181}} & \best{\speedup{2.000}} & \speedup{1.158} & \speedup{1.120} & \speedup{1.4924} \\
\cmidrule(l){2-12}

\category{LLM-direct}
& GPT-5.5 & \speedup{0.957965} & \speedup{1.04884} & \speedup{1.29282} & \speedup{2.75424} & \invalid & \speedup{1.09274} & \speedup{1.15922} & \speedup{1.12195} & \speedup{2.58735} & \speedup{0.7556} \\
& Claude Opus 4.8 & \speedup{0.957778} & \speedup{1.03717} & \speedup{0.764706} & \speedup{1.40177} & \invalid & \speedup{1.18681} & \speedup{1.20816} & \speedup{0.69} & \speedup{0.578523} & \speedup{0.109707} \\
& GLM-5.2 & \speedup{0.923077} & \speedup{0.687692} & \speedup{1.09346} & \speedup{1.40351} & \invalid & \invalid & \speedup{1.13462} & \invalid & \invalid & \speedup{1.46154} \\
\cmidrule(l){2-12}

\category{Official Harness}
& Codex (GPT-5.5-xhigh) & \speedup{1.0000} & \speedup{2.0596} & \speedup{1.523688} & \speedup{3.693182} & \speedup{0.3068} & \speedup{1.5643} & \speedup{0.8952} & \speedup{2.7344} & \speedup{1.2159} & \speedup{3.1436} \\
& Claude Code (Opus 4.8) & \speedup{0.9657} & \speedup{2.0566} & \speedup{1.4962} & \speedup{2.3562} & \speedup{0.1072} & \speedup{0.3816} & \speedup{0.0484} & \speedup{1.1709} & \speedup{2.0394} & \speedup{1.4754} \\
& OpenCode (GLM-5.2) & \speedup{0.9841} & \speedup{2.059633} & \speedup{1.523688} & \speedup{4.9225} & \speedup{0.5448} & \speedup{1.1729} & \speedup{0.4669} & \speedup{3.9650} & \second{\speedup{3.3651}} & \speedup{1.6543} \\
\cmidrule(l){2-12}

\category{Kernel Agent}
& KDA & \speedup{0.9885} & \speedup{2.052273} & \second{\speedup{1.567065}} & \speedup{2.6434} & \speedup{0.3551} & \speedup{1.4153} & \speedup{0.2213} & \speedup{3.5401} & \speedup{2.2693} & \second{\speedup{3.4916}} \\
& AKO & \second{\speedup{1.0023}} & \speedup{2.029148} & \speedup{1.5305} & \speedup{3.7647} & \speedup{0.56797} & \speedup{1.74516} & \speedup{0.2595} & \second{\speedup{4.1390}} & \speedup{1.2159} & \speedup{3.1813} \\
& CUDA-LLM & \speedup{0.962222} & \speedup{2.081585} & \speedup{1.5426} & \speedup{4.5878} & \speedup{0.54962} & \speedup{0.0412} & \speedup{0.1204} & \speedup{2.9237} & \speedup{1.1117} & \speedup{3.1077} \\
& CUDAForge & \speedup{0.9977} & \speedup{1.624101} & \speedup{1.521739} & \speedup{3.342} & \speedup{0.035707} & \speedup{0.0572} & \speedup{0.1743} & \speedup{2.3064} & \speedup{2.3103} & \speedup{0.6481} \\
& AKG & \speedup{1.0000} & \speedup{2.1472} & \speedup{1.5650} & \second{\speedup{5.2227}} & \speedup{0.01634} & \invalid & \invalid & \speedup{2.1821} & \speedup{1.55596} & \speedup{1.37969} \\
\cmidrule(l){2-12}

\category{Evolve}
& KSearch & \second{\speedup{1.0023}} & \speedup{2.076212} & \speedup{1.558785} & \speedup{3.94} & \speedup{0.26426} & \speedup{0.0308} & \invalid & \speedup{1.8373} & \speedup{1.3770} & \speedup{2.8451} \\
\cmidrule(l){2-12}

\category{Ours}
\rowcolor{oursrow}\cellcolor{white} & \textbf{\workname} & \best{\speedup{1.0171179004}} & \best{\speedup{3.2309}} & \best{\speedup{1.6108}} & \best{\speedup{5.3988152423}} & \second{\speedup{0.6147316150}} & \second{\speedup{2.1617967674}} & \second{\speedup{1.4902534829}} & \best{\speedup{4.6327479073}} & \best{\speedup{3.4513856369}} & \best{\speedup{6.5114176609}} \\

\bottomrule
\end{tabular}%
}
\end{table}

\endgroup

\clearpage

\clearpage
\subsection{Validation of FPA against NCU Measurements}
\label{app:fpa-validation}

Formal Performance Analyzer(FPA) analyzes PlanDSL structure and cost before lowering, whereas NVIDIA Nsight Compute (NCU) profiles the hardware execution of the lowered CUDA kernels.
This section asks three questions: 
\begin{itemize}
    \item \textbf{Whether FPA preserves the measured ordering of candidate Plans;}
    \item \textbf{Whether its feedback guides PlanDSL changes that improve measured performance;}
    \item \textbf{Which complementary information is provided by FPA and NCU.}
\end{itemize}
Because FPA is designed for pre-lowering plan selection and structural diagnosis, our evaluation focuses on ranking fidelity and actionable optimization guidance.

\subsubsection{Evaluation Questions and Protocol}
\label{app:fpa-evaluation-protocol}

Each observation consists of a frozen PlanDSL program, a paired CUDA implementation expressing the same structure, an FPA result, a correctness result, CUDA Event samples, and a real NCU measurement.
Before measurement, we freeze 72 one-to-one PlanDSL--CUDA cases in eight controlled families that vary problem size, materialization depth, fusion partition at three chain lengths, EXP2 or FMA compute depth, and launch-dominated pipeline depth.
The FPA side uses estimated total time, while the NCU side uses \texttt{gpu\_\_time\_duration.sum} summed over every target kernel in a multi-kernel case.
During NCU profiling, only the target variant is executed, while initialization, reference, and correctness kernels are excluded.
All 72 cases pass compilation, full device-side correctness, FPA validity, and expected kernel-invocation checks.

\begin{table}[H]
\centering
\caption{Protocol for comparing FPA predictions with measured NCU results.}
\label{tab:app-fpa-evaluation-protocol}
\small
\setlength{\tabcolsep}{5pt}
\begin{tabularx}{0.96\linewidth}{@{}p{0.25\linewidth}X@{}}
\toprule
\textbf{Item} & \textbf{Definition} \\
\midrule
Hardware and profiler & NVIDIA A800-SXM4-80GB, CUDA 12.4, driver 580.105.08, and NCU 2024.1 \\
Population & 72 frozen cases in eight controlled families \\
CUDA Event protocol & 5 warm-ups, 12 independent trials, and 20 complete calls per trial \\
FPA input & The PlanDSL program before lowering \\
NCU input & The complete set of target kernels in the paired CUDA implementation \\
Comparison scope & Family-normalized relative cost, raw duration, within-family rank, and a semantics-preserving Plan subset \\
Metrics & Spearman's \(\rho\) with average ranks for ties and Kendall's \(\tau_b\) \\
\bottomrule
\end{tabularx}
\end{table}

To evaluate relative ordering across families with different latency scales, the primary comparison normalizes FPA and NCU durations by their respective minima within each family, complemented by a pooled metric over within-family percentile ranks.
Five families containing 39 cases preserve operator semantics while changing only materialization, fusion partition, or launch structure, and are therefore reported separately as the Plan-selection subset.

\subsubsection{Accuracy of FPA Modeling Feedback}
\label{app:fpa-ranking-accuracy}

The independent A800 run successfully measures all 72 cases frozen before measurement, and every case passes the complete correctness check.
Seven of the eight families have identical internal orderings, while the only exception is one adjacent swap between depths 3 and 4 in the FMA compute-depth family, whose Spearman's \(\rho\) is 0.9930 and Kendall's \(\tau_b\) is 0.9697.

\begin{table}[H]
\centering
\caption{Agreement between FPA-predicted Plan ordering and measured NCU ordering.}
\label{tab:app-fpa-ranking-correlation}
\small
\setlength{\tabcolsep}{3.5pt}
\begin{tabularx}{0.98\linewidth}{@{}Xcccc@{}}
\toprule
\textbf{Scope} & \textbf{Cases} & \textbf{Spearman's \(\rho\)} & \textbf{Kendall's \(\tau_b\)} & \textbf{Pair acc.} \\
\midrule
All cases, raw duration & 72 & 0.9166 & 0.8245 & 91.23\% \\
All cases, family-normalized & 72 & 0.9739 & 0.8991 & 95.04\% \\
Semantics-preserving subset, normalized & 39 & 0.9978 & 0.9801 & 99.31\% \\
Pooled within-family ranks & 72 & 0.9984 & 0.9903 & -- \\
CUDA Event versus NCU & 72 & 0.9977 & 0.9761 & 98.83\% \\
\bottomrule
\end{tabularx}
\end{table}

\begin{figure}[H]
    \centering
    \includegraphics[width=0.98\linewidth]{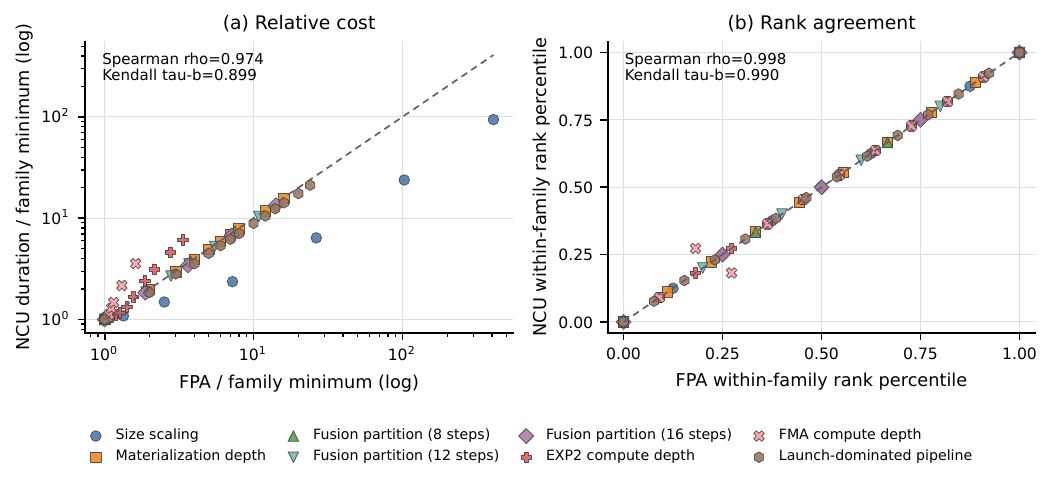}
    \caption{Agreement between FPA estimates and real NCU measurements over 72 controlled PlanDSL--CUDA pairs. Panel (a) compares family-normalized relative costs on logarithmic axes, and Panel (b) compares within-family rank percentiles; the dashed line denotes exact agreement.}
    \label{fig:app-fpa-ncu-ranking}
\end{figure}

Across all 72 controlled cases, FPA achieves strong ordering agreement with real NCU measurements (Spearman's \(\rho=0.9739\), Kendall's \(\tau_b=0.8991\)), reaching \(\rho=0.9978\) and \(\tau_b=0.9801\) on the 39 semantics-preserving Plan variants. Raw static estimates scale by a median factor of \(6.500\times\) relative to NCU duration while preserving candidate ranking, confirming FPA's role as an effective pre-lowering structural selector. CUDA Event timings closely match NCU (\(\rho=0.9977\)), and the minor residual rank differences correspond to Lower-level effects such as instruction scheduling, register allocation, and cache behavior.

\begin{tcolorbox}[
    colback=cyan!4,
    colframe=codefield,
    coltitle=white,
    fonttitle=\bfseries,
    title=Conclusion: Accurate Plan Ranking,
    arc=6pt,
    boxrule=1pt,
    left=4pt, right=4pt, top=4pt, bottom=4pt
]
FPA reliably preserves measured NCU ordering, reaching Spearman's \(\rho=0.9739\) and Kendall's \(\tau_b=0.8991\) over all 72 cases and \(\rho=0.9978\) and \(\tau_b=0.9801\) over the 39 semantics-preserving Plan variants.
\end{tcolorbox}

\subsubsection{Can FPA Guide Effective PlanDSL Optimization?}
\label{app:fpa-guided-gdn-case}

The case uses a FlashInferBench-10 GDN Decode workload with four query/key heads, eight value heads, head size 128, and a key layout contiguous in the last dimension.
The primary analysis uses \(B=64\), where task ownership and repeated reads are exposed clearly, while \(B=1\) and \(B=4\) test the shape trade-off.
The experiment compares two Plans that pass the same validity and correctness checks: the before Plan assigns one value row to each owner, while the after Plan assigns 16 consecutive value rows to each owner.
Both Plans implement the same mathematical dataflow, and the after Plan only introduces an explicit singleton row dimension for the query/key contractions to express tiled contractions.

\paragraph{Before PlanDSL: one value row per owner.}
The abridged excerpt below retains the statements that determine ownership, repeated reads, computation, and stores.

\noindent\begin{minipage}{\linewidth}
\begin{lstlisting}[language=PlanDSL,caption={Abridged row-owner PlanDSL before the GDN ownership revision.},label={lst:app-gdn-plan-before},aboveskip=0.6em,belowskip=0.8em]
kernel update_state_and_output_rows:
    parallel (
        batch_block in blocks(batch_size, 1),
        head_block in blocks(num_v_heads, 1),
        value_row in blocks(head_size, 1)
    ) on Cores:
        %q = async load q[batch_block, 0, head_block // 2, :]
            from GlobalMemory to CoreMemory
        %k = async load k[batch_block, 0, head_block // 2, :]
            from GlobalMemory to CoreMemory
        %state = async load state[
            batch_block, head_block, value_row, :]
            from GlobalMemory to CoreMemory
        wait [%q, %k, %state]
        compute old_v = dot(k_f32, old_state_row) on MatrixUnit
        compute new_v = beta * v_f32 + (1.0 - beta) * old_v
            on GeneralUnit
        compute new_state_row = old_state_row +
            (new_v - old_v) * k_f32 on GeneralUnit
        compute output = dot(q_f32, new_state_row) on MatrixUnit
        store new_state[batch_block, head_block, value_row, :] =
            new_state_row from Registers to GlobalMemory
        store output[batch_block, 0, head_block, value_row] =
            cast(output, bfloat16) from Registers to GlobalMemory
\end{lstlisting}
\end{minipage}\par

Because \texttt{value\_row} has block size one, the 128 independent owners of one head repeatedly acquire the query, key, and gate data.

\paragraph{Before FPA report.}
The experiment yields the following key FPA measurements for the before Plan.

\noindent\begin{minipage}{\linewidth}
\begin{lstlisting}[language=FPAReport,caption={Key fields from the real before-FPA report at batch 64.},label={lst:app-gdn-perf-before},aboveskip=0.6em,belowskip=0.8em]
estimated_total_time       3503.551092 us
lower_bound_time            225.254733 us
avoidable_time             3278.296359 us
global_load_bytes               65.12 MiB
global_store_bytes              32.12 MiB
reload_bytes                    32.87 MiB
materialization_bytes                0 B
max_parallel_tasks                   65536
max_waves                              607
wait_bubble                         480.30 ns
resource_queue_bubble                0.00 ns
plan_valid                           true
\end{lstlisting}
\end{minipage}\par

Table~\ref{tab:app-gdn-layer-feedback} organizes the FPA feedback into structural facts, bottleneck attribution, and an executable action.

\begin{table}[H]
\centering
\caption{Layer-by-layer FPA feedback for the real GDN ownership case.}
\label{tab:app-gdn-layer-feedback}
\footnotesize
\setlength{\tabcolsep}{4pt}
\begin{tabularx}{0.98\linewidth}{@{}p{0.14\linewidth}p{0.37\linewidth}X@{}}
\toprule
\textbf{Layer} & \textbf{Observation or attribution} & \textbf{Feedback} \\
\midrule
L1: structural facts & Valid one-kernel row Plan; 65,536 tasks; 607 waves; 65.12 MiB loads; 32.87 MiB reloads; no materialization & Repeated logical input acquisition is tied to the source-level value-row ownership. \\
L2: attribution & The independent value-row owners repeat query, key, and gate acquisition across the same head & Explore grouped output ownership while preserving complete and non-overlapping stores. \\
L3: action & The 16-row Plan passes the same validity checks & Change \texttt{blocks(head\_size,1)} to \texttt{blocks(head\_size,16)}, load state as a tile, and convert the row contractions to tile contractions. \\
\bottomrule
\end{tabularx}
\end{table}

This comparison is a controlled before--after ablation that changes only Plan-level ownership, with both alternatives executing the same workload under the same correctness criterion.

\paragraph{After PlanDSL: sixteen value rows per owner.}
The excerpt below retains the ownership, loads, computations, and stores corresponding to the before Plan.

\noindent\begin{minipage}{\linewidth}
\begin{lstlisting}[language=PlanDSL,caption={Abridged 16-row PlanDSL after the GDN ownership revision.},label={lst:app-gdn-plandiff},aboveskip=0.6em,belowskip=0.8em]
kernel fused_state_update_output:
    parallel (
        batch_block in blocks(batch_size, 1),
        head_block in blocks(num_v_heads, 1),
        value_block in blocks(head_size, 16)
    ) on Cores:
        %q = async load q[batch_block, 0, head_block // 2, :]
            from GlobalMemory to CoreMemory
        %k = async load k[batch_block, 0, head_block // 2, :]
            from GlobalMemory to CoreMemory
        %state = async load state[
            batch_block, head_block, value_block, :]
            from GlobalMemory to CoreMemory
        wait [%q, %k, %state]
        compute old_v = matmul(
            k_f32[None, :], transpose(old_state)) on MatrixUnit
        compute new_v = beta * v_f32 + (1.0 - beta) * old_v
            on GeneralUnit
        compute new_state = old_state +
            (new_v - old_v)[:, None] * k_f32[None, :]
            on GeneralUnit
        compute output = matmul(
            q_f32[None, :], transpose(new_state)) on MatrixUnit
        store new_state[batch_block, head_block, value_block, :] =
            new_state from Registers to GlobalMemory
        store output[batch_block, 0, head_block, value_block] =
            cast(output, bfloat16) from Registers to GlobalMemory
\end{lstlisting}
\end{minipage}\par

The revision changes shared-input acquisition from once per row to once per 16-row tile while preserving exactly one owner per output element and introducing no intermediate materialization.

\begin{table}[H]
\centering
\caption{Before--after FPA reports for the GDN ownership revision at batch 64.}
\label{tab:app-gdn-perf-before-after}
\small
\setlength{\tabcolsep}{4pt}
\begin{tabularx}{0.96\linewidth}{@{}Xrrr@{}}
\toprule
\textbf{FPA field} & \textbf{Before} & \textbf{After} & \textbf{Change} \\
\midrule
Plan valid & true & true & Preserved \\
Parallel tasks & 65,536 & 4,096 & \(16.00\times\) fewer \\
Waves & 607 & 38 & \(15.97\times\) fewer \\
Global loads & 65.12 MiB & 34.19 MiB & \(-47.50\%\) \\
Reload bytes & 32.87 MiB & 1.94 MiB & \(-94.11\%\) \\
Global stores / materialization & 32.12 MiB / 0 B & 32.12 MiB / 0 B & Unchanged \\
Estimated total time & 3503.551 \(\mu\)s & 287.855 \(\mu\)s & \(12.17\times\) ratio \\
\bottomrule
\end{tabularx}
\end{table}

Although the revised Plan slightly increases modeled wait and queue bubbles (to 5.840 \(\mu\)s and 11.522 \(\mu\)s), the \(16\times\) reduction in tasks and waves and the \(47.50\%\) cut in global loads dominate the overall execution cost.

\begin{table}[H]
\centering
\caption{Measured latency for the before and FPA-guided GDN Plans, with speedup over the corresponding row-CTA baseline in parentheses.}
\label{tab:app-gdn-fpa-measured}
\small
\setlength{\tabcolsep}{5pt}
\begin{tabularx}{0.96\linewidth}{@{}Xcccc@{}}
\toprule
\textbf{Plan} & \textbf{B=1} & \textbf{B=4} & \textbf{B=64} & \textbf{Correctness} \\
\midrule
Row-CTA baseline & 0.016759 ms & 0.021053 ms & 0.172414 ms & 3/3 pass \\
FPA-guided 16-row & 0.016876 ms (\(0.993\times\)) & 0.016807 ms (\(1.253\times\)) & 0.068144 ms (\(2.530\times\)) & 3/3 pass \\
\bottomrule
\end{tabularx}
\end{table}

At \(B=64\), the ownership revision derived from FPA feedback reduces measured latency from 0.172414 ms to 0.068144 ms, yielding a \(2.530\times\) speedup.
The FPA estimate predicts a \(12.17\times\) reduction and correctly identifies the structural revision that achieves the \(2.530\times\) measured speedup at \(B=64\). At \(B=1\), where total parallelism is small, the 16-row grouping matches the row baseline (\(0.993\times\)), highlighting the shape-dependent trade-off that motivates workload-aware planning across batch regimes.

\begin{tcolorbox}[
    colback=cyan!4,
    colframe=codefield,
    coltitle=white,
    fonttitle=\bfseries,
    title=Conclusion: Actionable Plan Optimization,
    arc=6pt,
    boxrule=1pt,
    left=4pt, right=4pt, top=4pt, bottom=4pt
]
FPA identifies an actionable ownership bottleneck whose PlanDSL revision yields a measured \(2.530\times\) speedup at \(B=64\) and \(1.253\times\) at \(B=4\), while reflecting shape-dependent parallelism trade-offs at \(B=1\).
\end{tcolorbox}

\subsubsection{Complementary Feedback from FPA and NCU}
\label{app:fpa-ncu-complementarity}

\begin{figure}[H]
\centering
\includegraphics[width=0.94\linewidth]{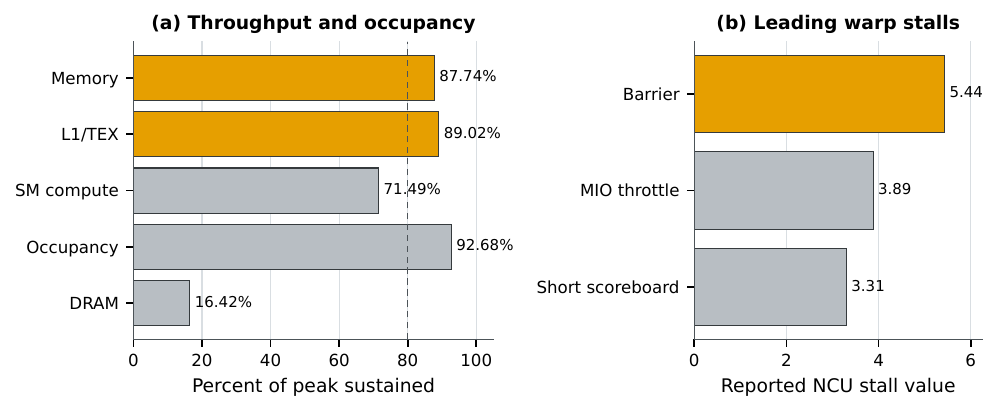}
\caption{Real NCU profile of the row-CTA GDN baseline at \(B=64\). The dashed line in (a) marks 80\% utilization; barrier is the largest reported warp-stall category in (b).}
\label{fig:app-gdn-ncu-profile}
\end{figure}

To isolate post-lowering hardware feedback in the same GDN setting, we profile the \(B=64\) row-CTA CUDA baseline (65,536 CTAs, profiled duration \(165.82\,\mu\mathrm{s}\)) with NCU. Figure~\ref{fig:app-gdn-ncu-profile} summarizes the measured utilization and warp-stall breakdown.

NCU additionally reports 92.68\% achieved occupancy and 0.68 issued warps per scheduler per cycle.
The high L1/TEX and memory throughput point to a busy L1/LSU path, while the barrier-stall metric of 5.44 is the largest among the three recorded stall categories.
The two 128-thread shared-memory reduction trees in the baseline execute 16 block barriers in total, so the NCU evidence directly supports a local reduction edit that preserves ownership.

\paragraph{NCU-guided CUDA edit.}
The following abridged code shows the baseline and NCU-guided reductions evaluated in the experiment.

\noindent\begin{minipage}{\linewidth}
\begin{lstlisting}[language=C++,caption={Abridged real CUDA edit guided by the baseline NCU profile.},label={lst:app-gdn-ncu-cuda-edit},aboveskip=0.6em,belowskip=0.8em]
// Baseline: shared-memory tree, eight barriers per reduction.
scratch[lane] = k_val * state_val;
__syncthreads();
for (int offset = HEAD_SIZE / 2; offset > 0; offset >>= 1) {
    if (lane < offset) scratch[lane] += scratch[lane + offset];
    __syncthreads();
}

// NCU-guided: warp shuffles, two barriers per reduction.
static __device__ __forceinline__ float reduce_sum_128(
    float value, float* warp_sums) {
    const int lane = threadIdx.x & 31;
    const int warp = threadIdx.x >> 5;
    for (int offset = 16; offset > 0; offset >>= 1)
        value += __shfl_down_sync(0xffffffff, value, offset);
    if (lane == 0) warp_sums[warp] = value;
    __syncthreads();
    if (warp == 0) {
        float total = lane < 4 ? warp_sums[lane] : 0.0f;
        for (int offset = 16; offset > 0; offset >>= 1)
            total += __shfl_down_sync(0xffffffff, total, offset);
        if (lane == 0) warp_sums[0] = total;
    }
    __syncthreads();
    return warp_sums[0];
}
\end{lstlisting}
\end{minipage}\par

The NCU-guided branch retains 65,536 row CTAs, operator semantics, and row ownership while reducing the total number of barriers across the two reductions from 16 to four.
This edit reduces \(B=64\) latency from 0.172414 ms to 0.130068 ms, yielding a \(1.326\times\) speedup.
The NCU-guided variant is a controlled local optimization that preserves row ownership and workload semantics, thereby isolating the effect of the reduction implementation.

\begin{figure}[H]
\centering
\includegraphics[width=0.92\linewidth]{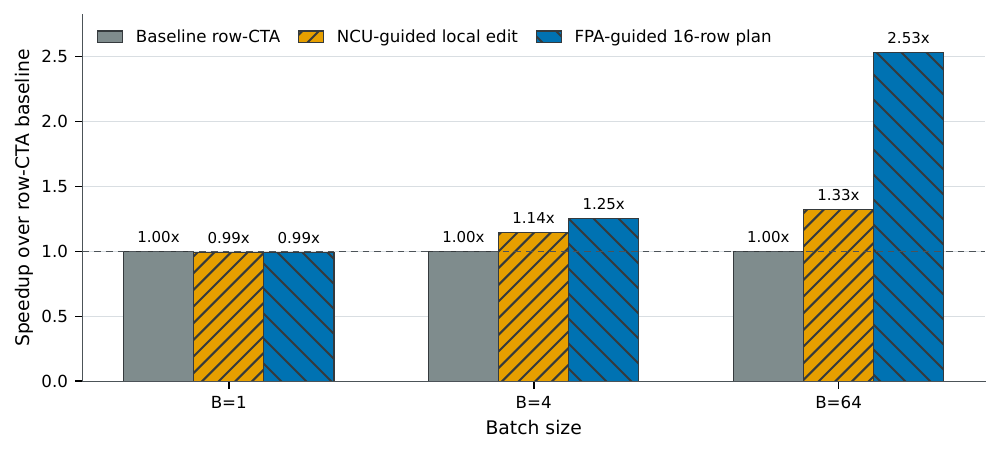}
\caption{Measured GDN speedup in the controlled experiment. NCU improves the local reduction while preserving row ownership, whereas FPA changes the Plan to group 16 value rows per owner.}
\label{fig:app-perf-vs-ncu-gdn}
\end{figure}

\begin{table}[H]
\centering
\caption{Complementary feedback and supported one-step actions for the GDN setting at batch 64.}
\label{tab:app-gdn-feedback}
\footnotesize
\setlength{\tabcolsep}{4pt}
\begin{tabularx}{0.98\linewidth}{@{}p{0.11\linewidth}p{0.20\linewidth}p{0.27\linewidth}X@{}}
\toprule
\textbf{Source} & \textbf{Stage} & \textbf{Direct evidence} & \textbf{Supported action and measured result} \\
\midrule
NCU & Lowered CUDA & 89.02\% L1/TEX, 87.74\% memory throughput, and barrier as the largest reported stall category & Replace shared-memory trees with warp shuffles while preserving row ownership: 0.130068 ms, \(1.326\times\). \\
FPA & PlanDSL before lowering & 65,536 tasks, 607 waves, and 32.87 MiB reloads become 4,096 tasks, 38 waves, and 1.94 MiB reloads & Group 16 value rows per owner while preserving one kernel and zero materialization: 0.068144 ms, \(2.530\times\). \\
\bottomrule
\end{tabularx}
\end{table}

At \(B=64\), the FPA-guided Plan outperforms the NCU-guided local edit by \(1.909\times\), reflecting the distinct scope of each feedback source.
NCU precisely characterizes physical symptoms in generated CUDA kernels and is suited to validating local instruction, synchronization, occupancy, and cache behavior.
FPA connects performance problems to semantic axes, ownership, data movement, and valid structural counterfactuals before lowering.
\begin{tcolorbox}[
    colback=cyan!4,
    colframe=codefield,
    coltitle=white,
    fonttitle=\bfseries,
    title=Conclusion: Complementary FPA and NCU Feedback,
    arc=6pt,
    boxrule=1pt,
    left=4pt, right=4pt, top=4pt, bottom=4pt
]
NCU supports post-lowering local hardware optimization, producing a \(1.326\times\) speedup in this case, whereas FPA supports pre-lowering structural revision, producing a \(2.530\times\) speedup; the two forms of feedback are complementary rather than interchangeable.
\end{tcolorbox}

\clearpage
\subsection{Per-Task Token Consumption}
\label{app:per-task-token-consumption}

The per-task audit counts end-to-end prompt plus completion tokens, and cached input is already a subset of input tokens and is therefore not added again.
Baseline completion counts include provider-reported hidden reasoning.
The per-task table reports token counts in millions to two decimal places.
The final-GM column follows the main paper by taking the geometric mean of relative speedups over correct tasks, while reporting the number of correct tasks alongside it so that low-token but incomplete methods are not interpreted as uniformly efficient.

\subsubsection{Per-Task Token Consumption across Methods}
\label{app:per-task-token-across-methods}

Table~\ref{tab:app-fb10-token-by-task} compares \workname{} with the agentic optimization workflows in the Official Harness and Kernel Agent categories, following the task order of the main FlashInferBench-10 performance table.

\begin{table*}[h]
\centering
\caption{Per-task token consumption and final performance on FlashInferBench-10. Tokens are reported in millions (M), and Final GM is normalized to FlashInfer or PyTorch Eager when FlashInfer is unavailable; parentheses show correctness. Bold marks the best value in each column.}
\label{tab:app-fb10-token-by-task}
\scriptsize
\setlength{\tabcolsep}{2.6pt}
\renewcommand{\arraystretch}{1.08}
\resizebox{\textwidth}{!}{%
\begin{tabular}{@{}l*{12}{c}@{}}
\toprule
\textbf{Method} & \textbf{DSA} & \makecell{\textbf{GDN}\\\textbf{Prefill}} & \makecell{\textbf{GDN}\\\textbf{Decode}} & \makecell{\textbf{GQA Paged}\\\textbf{Prefill}} & \makecell{\textbf{GQA Paged}\\\textbf{Decode}} & \makecell{\textbf{GQA Ragged}\\\textbf{Prefill}} & \makecell{\textbf{MLA Paged}\\\textbf{Prefill}} & \makecell{\textbf{MLA Paged}\\\textbf{Decode}} & \textbf{GEMM} & \textbf{RMSNorm} & \makecell{\textbf{Avg.}\\\textbf{/ Task}} & \makecell{\textbf{Final GM}\\\textbf{/ Correctness}} \\
\midrule
\multicolumn{13}{@{}l}{\textit{\textbf{Official Harness}}} \\
Codex (GPT-5.5-xhigh) & 41.58M & 11.10M & 8.76M & 3.83M & 11.03M & 23.69M & 10.71M & 28.71M & 0.86M & 5.45M & 14.57M & 3.01\(\times\) (\textbf{10/10}) \\
OpenCode (GLM-5.2) & 18.16M & 20.76M & 9.34M & 13.01M & 4.77M & 0.82M & \textbf{0.27M} & 1.11M & 1.30M & 4.16M & 7.37M & 2.98\(\times\) (\textbf{10/10}) \\
\cmidrule(l){1-13}
\multicolumn{13}{@{}l}{\textit{\textbf{Kernel Agent}}} \\
KDA & 7.28M & 7.50M & 3.57M & 3.56M & 6.08M & 8.25M & 8.92M & 11.35M & 16.48M & 5.78M & 7.88M & 3.14\(\times\) (9/10) \\
AKO & 20.84M & 9.35M & 8.33M & 5.44M & 25.98M & 15.38M & 13.37M & 6.96M & 25.14M & 8.07M & 13.89M & 3.83\(\times\) (9/10) \\
CUDA-LLM & 2.73M & 5.45M & 3.36M & 18.29M & 7.81M & 8.59M & 7.38M & 4.48M & 15.12M & 2.25M & 7.54M & 1.35\(\times\) (8/10) \\
CUDAForge & \textbf{1.86M} & \textbf{0.21M} & \textbf{0.23M} & \textbf{0.41M} & \textbf{0.22M} & \textbf{0.23M} & 0.29M & \textbf{0.18M} & \textbf{0.21M} & \textbf{0.17M} & \textbf{0.40M} & 1.94\(\times\) (8/10) \\
AKG & 2.73M & 0.58M & 0.49M & 0.81M & 1.85M & 0.83M & 1.12M & 0.67M & 0.86M & 0.37M & 1.03M & 2.13\(\times\) (9/10) \\
\cmidrule(l){1-13}
\multicolumn{13}{@{}l}{\textit{\textbf{Ours}}} \\
\rowcolor{gray!10}\textbf{\workname} & 2.52M & 3.79M & 1.57M & 3.50M & 3.04M & 3.33M & 2.49M & 3.17M & 2.85M & 3.26M & 2.95M & \textbf{5.24\(\times\) (10/10)} \\
\bottomrule
\end{tabular}%
}
\end{table*}

\paragraph{Average Token Reduction.}
Within the retained agentic comparison, \workname{} uses an average of 2.95M tokens per task on FlashInferBench-10, compared with 14.57M for Codex, 7.37M for OpenCode, 7.88M for KDA, 13.89M for AKO, and 7.54M for CUDA-LLM.
These averages correspond to reductions of 79.7\%, 60.0\%, 62.5\%, 78.7\%, and 60.9\%, respectively.
This average reduction across multiple agent families shows that the token efficiency is not specific to the DSA case: PlanDSL and the FPA replace unconstrained exploration in the coupled CUDA space with explicit execution plans whose bottlenecks can be attributed to particular decisions in parallel decomposition, dataflow, and pipelining.
Consequently, each upper-layer iteration can translate feedback into a targeted PlanDSL revision rather than another undirected code sample.

\paragraph{Final Performance and Correctness.}
These token reductions do not trade away final performance: \workname{} reaches a \(5.24\times\) geometric-mean speedup with 10/10 tasks correct, compared with \(3.01\times\), \(2.98\times\), \(3.14\times\), \(3.83\times\), and \(1.35\times\) for Codex, OpenCode, KDA, AKO, and CUDA-LLM, respectively.
The lower token cost therefore does not come from stopping optimization early; the Upper Layer first identifies a high-performance \rev{execution plan}, and the Lower Layer preserves and realizes that structure through its alignment, correctness, and performance gates.
The combination of lower token cost, higher speedup, and complete correctness validates that the dual-layer loop converts model reasoning into effective optimization rather than trading one objective for another.

\paragraph{Where the Savings Come From.}
The gap is not a uniform shortening of every task; it primarily avoids the long iterative traces incurred by Codex and kernel agents on tasks such as DSA, GQA ragged prefill, MLA decode, and GEMM.
These tasks couple algorithmic dataflow with low-level mappings, so direct code-space search can repeatedly reopen structural and implementation decisions that have already been explored.
\workname{} instead resolves structural decisions in the Upper Layer, freezes the selected PlanDSL program, and restricts the Lower Layer to physical choices such as thread mapping, layouts, instructions, and resource usage.
This separation aligns structural feedback with structural actions and NCU feedback with local implementation actions, reducing redundant iterations at both levels.

\paragraph{Interpreting Low-Token Agents.}
CUDAForge and AKG use lower raw averages of 0.40M and 1.03M tokens per task, respectively, but reach only \(1.94\times\) and \(2.13\times\) final geometric-mean speedups with 8/10 and 9/10 tasks correct.
Raw token count alone cannot distinguish early termination, incorrect tasks, ineffective exploration, and feedback iterations that produce measured gains, so it is not a sufficient measure of optimization efficiency.
As the DSA audit below shows, \workname{} allocates 52.35\% of its complete-run budget to NCU-guided implementation optimization, where measured feedback is interpreted and converted into local revisions on top of an already strong PlanDSL \rev{program}.
Thus, \workname{} targets effective tokens---a moderate budget that produces sustained, correct, and measurable performance improvements---rather than the smallest raw count in isolation.

\begin{tcolorbox}[
  colback=cyan!4,
  colframe=codefield,
  coltitle=white,
  fonttitle=\bfseries,
  title=Conclusion: Performance-Aware Token Efficiency,
  arc=6pt,
  boxrule=1pt,
  left=4pt, right=4pt, top=4pt, bottom=4pt
]
On FlashInferBench-10, \workname{} averages 2.95M tokens per task, \(60.0\%\)--\(79.7\%\) fewer than high-budget agents, while achieving the best \(5.24\times\) geometric-mean speedup with 10/10 tasks correct.
This result shows that feedback-aligned PlanDSL optimization and plan-consistent lowering convert tokens into effective performance gains.
\end{tcolorbox}

\subsubsection{Detailed Token Consumption of the DSA Case}
\label{app:dsa-detailed-token-consumption}

The complete DSA audit retains prompt and completion tokens for every major stage and therefore supports the detailed accounting referenced by the main-paper case study.

\begin{table}[h]
\centering
\caption{Exact DSA token breakdown; shares are computed against the complete-run total of 2,522,143 tokens.}
\label{tab:app-dsa-token-breakdown}
\small
\setlength{\tabcolsep}{5pt}
\begin{tabular}{@{}lrrrr@{}}
\toprule
\textbf{Stage} & \textbf{Prompt} & \textbf{Completion} & \textbf{Total} & \textbf{Share} \\
\midrule
Plan generation & 189,080 & 26,506 & 215,586 & 8.55\% \\
Reflection & 194,128 & 21,636 & 215,764 & 8.55\% \\
\textbf{Plan Agent subtotal} & \textbf{383,208} & \textbf{48,142} & \textbf{431,350} & \textbf{17.10\%} \\
\midrule
\textbf{Performance Agent} & \textbf{291,767} & \textbf{73,216} & \textbf{364,983} & \textbf{14.47\%} \\
\midrule
Alignment & 220,293 & 105,035 & 325,328 & 12.90\% \\
Correctness & 59,849 & 20,400 & 80,249 & 3.18\% \\
NCU optimization & 988,178 & 332,055 & 1,320,233 & 52.35\% \\
\textbf{Implementation subtotal} & \textbf{1,268,320} & \textbf{457,490} & \textbf{1,725,810} & \textbf{68.43\%} \\
\midrule
\textbf{Complete run} & \textbf{1,943,295} & \textbf{578,848} & \textbf{2,522,143} & \textbf{100.00\%} \\
\bottomrule
\end{tabular}
\end{table}

\begin{figure}[h]
\centering
\includegraphics[width=0.5\columnwidth]{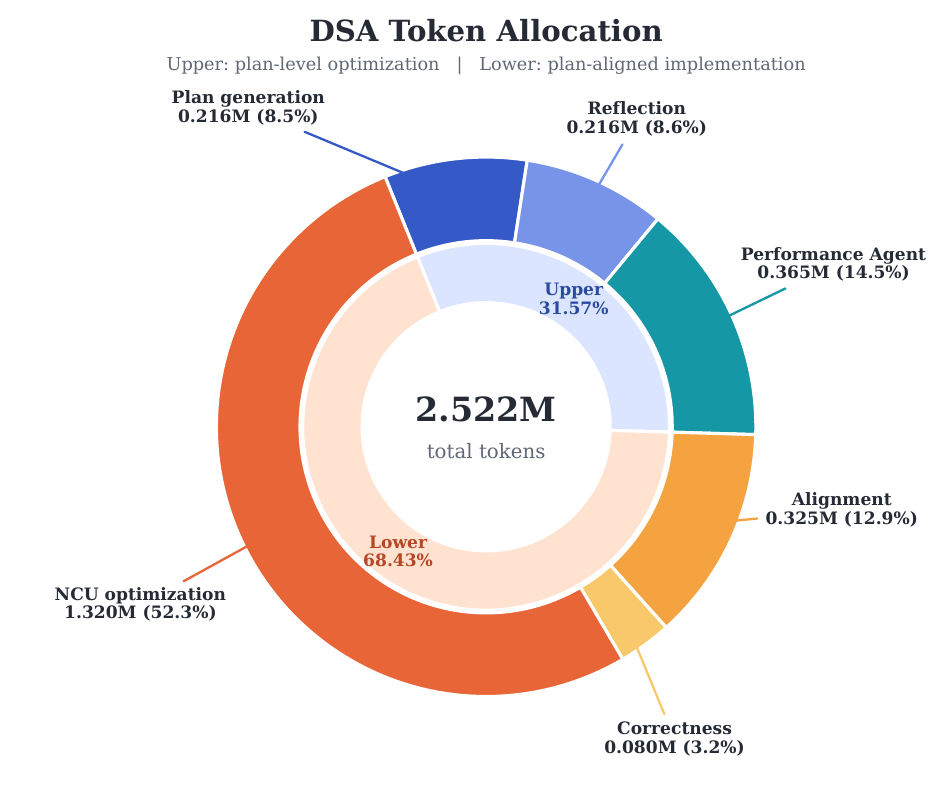}
\caption{DSA token allocation across the dual-layer workflow.}
\label{fig:app-dsa-token-breakdown}
\end{figure}

\paragraph{Where the Token Budget Goes.}
Figure~\ref{fig:app-dsa-token-breakdown} directly annotates all six stages and their Upper/Lower aggregation: the Lower Layer consumes 1,725,810 tokens, or 68.43\% of the complete run, and NCU-guided optimization is the dominant component at 1,320,233 tokens, or 52.35\%.
Consistent with the main-paper analysis, the largest share is spent interpreting measured NCU profiles, attributing local implementation bottlenecks, proposing revisions, and re-evaluating candidates rather than repeatedly regenerating complete kernels without a constrained direction.
Alignment and correctness account for 12.90\% and 3.18\%, respectively, so most of the implementation budget is concentrated on measured performance improvement after the candidate has entered the plan-aligned verification pipeline.

\paragraph{Efficient Upper-Layer Optimization.}
The Plan Agent and Performance Agent together use 796,333 tokens, or 31.57\% of the complete run.
This comparatively small budget supports four structural PlanDSL revisions and raises the FPA-predicted speedup from \(6.89\times\) to \(64.26\times\).
This result demonstrates the effectiveness of the Upper mechanism: PlanDSL makes parallel decomposition, dataflow, and pipelining explicit, while the FPA maps structural bottlenecks to concrete revisions, allowing tokens to drive a causal feedback--action loop before CUDA generation.
The first implementation admitted by the alignment and correctness gates already passes all correctness checks and reaches \(64.25\times\), further showing that the Upper \rev{PlanDSL plan} captures most of the performance-critical structure before low-level tuning.

\paragraph{Focused Lower-Layer Refinement.}
The Lower Layer freezes the selected PlanDSL program and restricts optimization to local realization choices such as thread mapping, layouts, instructions, and resource usage, so NCU evidence can be translated into scoped implementation actions without reopening the algorithmic dataflow.
This mechanism advances the best-so-far result from \(64.25\times\) to \(75.64\times\), showing that the dominant token share is spent on revisions that yield measured gains rather than redundant trial-and-error.
The \(75.64\times\) point is obtained during the subsequent NCU-guided optimization continuation.

\paragraph{Accounting Boundary.}
The 2.4M value summarized in the main paper stops at the final NCU checkpoint of 2,388,684 tokens; Table~\ref{tab:app-dsa-token-breakdown} also includes the last 133,459-token candidate and therefore reports an exact complete-run total of 2,522,143 tokens.

\begin{tcolorbox}[
  colback=cyan!4,
  colframe=codefield,
  coltitle=white,
  fonttitle=\bfseries,
  title=Conclusion: Feedback-Focused Token Allocation,
  arc=6pt,
  boxrule=1pt,
  left=4pt, right=4pt, top=4pt, bottom=4pt
]
In the DSA case, the Upper Layer uses 31.57\% of the token budget to raise the FPA-predicted speedup from \(6.89\times\) to \(64.26\times\).
The Lower Layer concentrates 52.35\% of the total budget on NCU-guided revisions, raising the measured best-so-far speedup from \(64.25\times\) to \(75.64\times\) and demonstrating effective cross-layer optimization.
\end{tcolorbox}

\clearpage
\subsection{Case Study of End-to-End DSA Optimization}
\label{app:dsa-case-study}

This section reconstructs the complete planning, implementation, feedback, and measurement chain behind the key nodes in the main-paper DSA trajectory.
Upper and Lower aggregate their planning estimates, correctness results, and measured performance across all evaluated workloads.
Throughout this case study, \textbf{U} denotes an Upper planning-stage transformation in PlanDSL, whereas \textbf{L} denotes a Lower implementation-stage refinement in CUDA.

\subsubsection{How to Read the End-to-End Trajectory}
\label{app:dsa-reading-trajectory}

\begin{figure}[h]
\centering
\includegraphics[width=\linewidth]{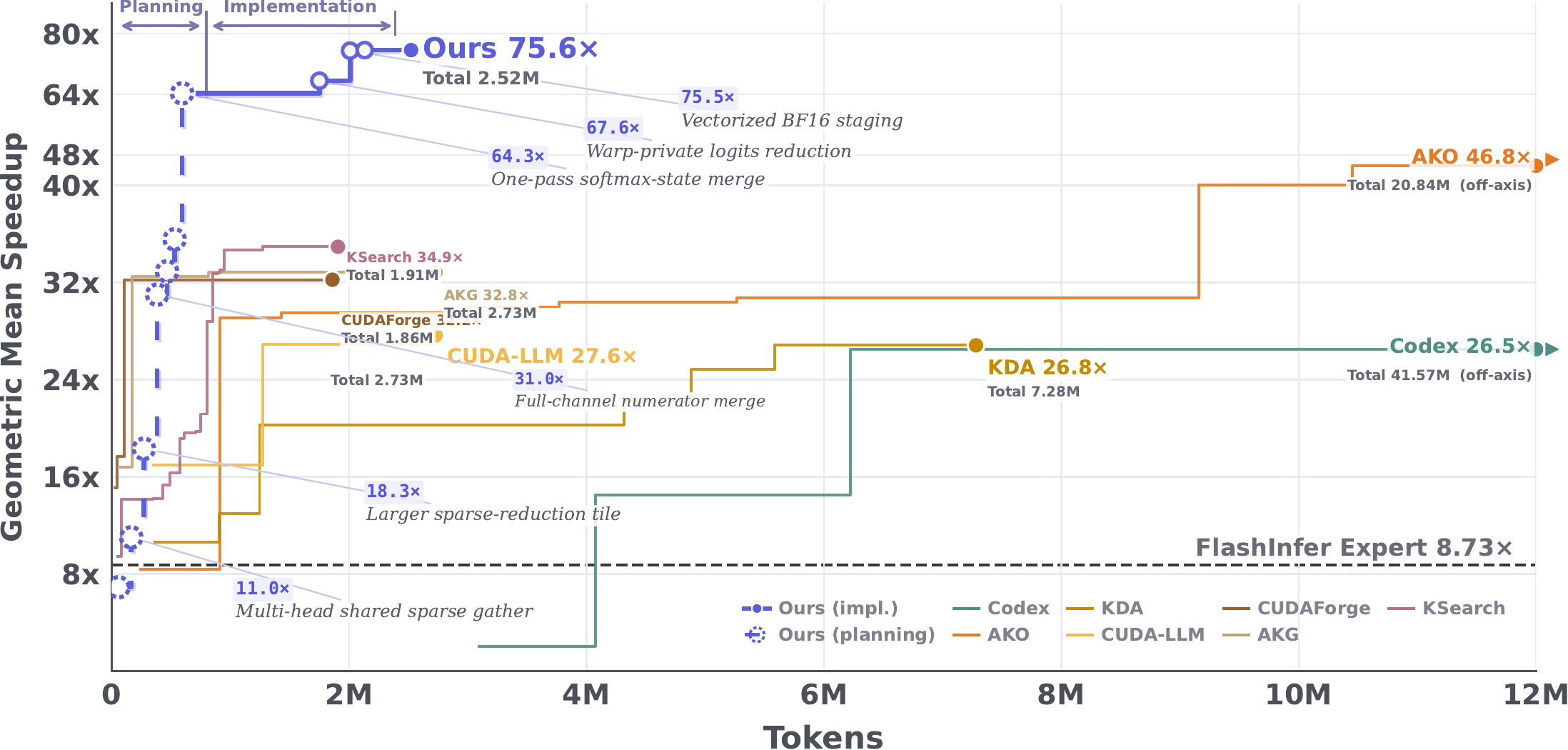}
\caption{DSA sparse-attention optimization trajectory on NVIDIA A800, reproduced here to connect every annotated node to its PlanDSL or CUDA evidence and the feedback that triggered the next change.}
\label{fig:app-dsa-trajectory}
\end{figure}

The dashed blue curve in Figure~\ref{fig:app-dsa-trajectory} reports FPA planning-stage estimates, while the solid blue curve reports the best-so-far values of CUDA candidates that reached benchmarking.
The horizontal axis counts cumulative prompt and completion tokens over the complete run.
Figure~\ref{fig:app-dsa-trajectory} reports the best-so-far geometric-mean speedup across all evaluated workloads during DSA optimization.
Upper freezes the \rev{PlanDSL plan} at 796,333 tokens, and the blank interval before 1,201,910 tokens is consumed by Alignment and correctness repair, so it contains no admitted measurement point.
The first aligned and correct benchmark reaches \(64.25\times\), and the final plotted point at 2,522,143 tokens reports the retained \(75.64\times\) best-so-far value.
The CUDA cases below report both the geometric-mean speedup shown in the trajectory and the measured latency used to explain each local change.

\subsubsection{Upper: FPA-Guided PlanDSL Evolution}
\label{app:dsa-upper-evolution}

Table~\ref{tab:app-dsa-upper-trace} expands all ten FPA checkpoints represented by the dashed blue curve.
The Candidate column is the estimate for the current Plan, and the Best column is the best estimate observed up to that iteration.

\begin{table}[H]
\centering
\caption{Complete FPA-estimated DSA planning checkpoints on A800.}
\label{tab:app-dsa-upper-trace}
\footnotesize
\setlength{\tabcolsep}{4pt}
\begin{tabularx}{0.98\linewidth}{@{}rrccX@{}}
\toprule
\textbf{Iter.} & \textbf{Tokens} & \textbf{Candidate} & \textbf{Best} & \textbf{Recorded structural decision} \\
\midrule
1 & 57,796  & 6.89 & 6.89 & Initial valid split--merge PlanDSL family \\
2 & 164,838 & 11.01 & 11.01 & Multi-head shared sparse gather \\
3 & 270,616 & 18.30 & 18.30 & Larger sparse-reduction tile \\
4 & 383,197 & 31.00 & 31.00 & Full-channel numerator merge \\
5 & 466,723 & 32.92 & 32.92 & BF16 MatrixUnit operands with FP32 state \\
6 & 530,316 & 35.55 & 35.55 & Stats--output fusion \\
7 & 593,743 & 64.26 & 64.26 & One-pass softmax-state merge \\
8 & 658,549 & 64.26 & 64.26 & Valid near-tie revision \\
9 & 729,669 & 62.92 & 64.26 & Valid revision without a best update \\
10 & 796,333 & 64.25 & 64.26 & \rev{PlanDSL plan} selected and frozen \\
\bottomrule
\end{tabularx}
\end{table}

Table~\ref{tab:app-dsa-planning-event-scope} maps every annotated planning node to its effect on the complete execution graph, including owner topology, the partial-state graph, kernel boundaries, and terminal dataflow.
All reported times are FPA mean robust modeled times aggregated across all evaluated workloads with their population weights.
Throughout this case study, diff listings shade deleted lines in light red and added lines in light green.

\begin{table}[H]
\centering
\caption{Figure-aligned DSA planning events and their program-level scope.}
\label{tab:app-dsa-planning-event-scope}
\footnotesize
\setlength{\tabcolsep}{3.5pt}
\begin{tabularx}{0.99\linewidth}{@{}lrrXX@{}}
\toprule
\textbf{Event} & \textbf{Tokens} & \textbf{Speedup} & \textbf{Complete execution consequence} & \textbf{Scope/display} \\
\midrule
Shared sparse producer & 164,838 & 11.01 & Eight independent two-head producer owners become one 16-head owner, so sparse indices and paged-cache gathers feed all heads once. & Ownership and reuse; expanded in U1. \\
Larger sparse reduction & 270,616 & 18.30 & Sparse partitions and materialized partial records decrease from 32 to 16, shortening every downstream merge traversal. & Reduction partitioning; summarized here while detailed displays focus on ownership and dataflow. \\
Full-channel completion & 383,197 & 31.00 & Eight 64-channel terminal owners become one 512-channel owner, so the global softmax state and partition scales are shared across the complete output vector. & Terminal ownership; forms the consumer topology used in U2. \\
Stats--output fusion & 530,316 & 35.55 & The three-kernel chain becomes a two-kernel chain and the \texttt{final\_m}/\texttt{final\_d} GlobalMemory boundary disappears. & Kernel-topology rewrite; expanded in U2. \\
One-pass state merge & 593,743 & 64.26 & Three metadata traversals become one bulk metadata reduction followed by one numerator-payload traversal. & Dataflow rewrite; expanded in U3. \\
\bottomrule
\end{tabularx}
\end{table}

The three detailed examples below expand program-level changes to producer sharing, kernel topology, and terminal dataflow, directly exposing the complete execution transformations behind the most important milestones.
The feedback names follow the actual loop contract: the FPA produces deterministic static facts, the Performance Agent performs evidence-grounded bottleneck attribution, and the Plan Agent uses planner-owned reflection to select a revision direction.

\paragraph{U1: Consolidating eight sparse producers into one shared producer.}
The first structural example expands the complete execution consequence of the \(11.01\times\) node instead of displaying only the numeric change to \texttt{qo\_head\_block}.

\begin{lstlisting}[language=PlanDSL,linebackgroundcolor={\lstDiffBackground{2,3,4,5,6,7,8}{11,12,13,14,15,16,17}},caption={Program-level expansion of the multi-head ownership change from eight repeated sparse producers to one shared producer.},label={lst:app-dsa-upper-shared-producer},aboveskip=0.6em,belowskip=0.8em]
% Before: eight two-head owners repeat the sparse producer.
- parallel (token_block, qo_head_block in blocks(num_qo_heads, 2), sparse_block):
-     load sparse_idx for sparse_block from GlobalMemory
-     async load kc_tile, kp_tile for sparse_idx to CoreMemory
-     wait for the gathered cache tile
-     compute logits and local softmax state for qo_head_block
-     compute local_num for qo_head_block on MatrixUnit
-     store partial_m, partial_d, partial_num for two heads

% After: one 16-head owner shares the producer across all heads.
+ parallel (token_block, qo_head_block in blocks(num_qo_heads, 16), sparse_block):
+     load sparse_idx for sparse_block once from GlobalMemory
+     async load kc_tile, kp_tile once to CoreMemory
+     wait once before all head consumers
+     compute logits and local softmax state for all 16 heads
+     compute local_num for all 16 heads on MatrixUnit
+     store partial_m, partial_d, partial_num for all 16 heads
\end{lstlisting}

\begin{itemize}
\item \textbf{Layer 1---Deterministic Static Facts (FPA).} The evaluated counterfactual changes the sparse-producer owner count from eight to one, raises the minimum MatrixUnit packing efficiency from \(0.125\) to \(1.0\), and reduces representative global-load traffic from \(164{,}954{,}112\) to \(32{,}367{,}616\) bytes without increasing materialization.
\item \textbf{Layer 2---Evidence-Grounded Bottleneck Attribution (Performance Agent).} The dominant loss is repeated producer-bearing index and cache acquisition across undersized head owners, combined with under-packed logical matrix operations.
\item \textbf{Layer 3---Planner-Owned Reflection and Revision Direction (Plan Agent).} Consolidate the eight independent two-head producer instances into one 16-head owner, co-locate the sparse gather with all head consumers, preserve the sparse partition and split--merge semantics, and forbid any output split that re-duplicates the producer.
\end{itemize}

This restructuring reduces the weighted FPA time from \(451.250726\,\mu\mathrm{s}\) to \(282.648431\,\mu\mathrm{s}\), corresponding to the \(6.89\times\) to \(11.01\times\) jump.

\paragraph{U2: Fusing the terminal reduction and output completion.}
The \(31.00\times\) node first establishes one terminal owner over all 512 output channels, after which the structural revision fuses stats into that terminal owner and removes the intermediate GlobalMemory boundary.
Listing~\ref{lst:app-dsa-upper-terminal-fusion} therefore shows the complete three-kernel-to-two-kernel transformation rather than the local numeric edit to \texttt{ckv\_dim\_block}.

\begin{lstlisting}[language=PlanDSL,linebackgroundcolor={\lstDiffBackground{2,3,4,5,6,7,8,9,10,11,12}{15,16,17,18,19,20,21,22,23}},caption={PlanDSL kernel-topology rewrite that fuses softmax statistics into full-channel output completion.},label={lst:app-dsa-upper-terminal-fusion},aboveskip=0.6em,belowskip=0.8em]
% Before: three kernels communicate through final_m and final_d.
- kernel sparse_attention_stats:
-     traverse partial_m and partial_d to compute global_m, global_d
-     store final_m, final_d, lse to GlobalMemory
- kernel sparse_attention_output:
-     load final_m, final_d from GlobalMemory
-     traverse partial_num and merge the complete 512-channel output vector
-     store output to GlobalMemory
- execution:
-     sparse_attention_partials
-     sparse_attention_stats
-     sparse_attention_output

% After: one full-channel terminal kernel completes both reductions.
+ kernel sparse_attention_output:
+     traverse partial_m and partial_d to compute global_m, global_d
+     compute and store lse without materializing final_m or final_d
+     traverse partial_num with the same local softmax state
+     merge and store the complete 512-channel output vector
+ execution:
+     sparse_attention_partials
+     sparse_attention_output
+ % No final_m/final_d GlobalMemory handoff remains.
\end{lstlisting}

\begin{itemize}
\item \textbf{Layer 1---Deterministic Static Facts (FPA).} The valid execution changes from three active kernels to two, the \texttt{final\_m}/\texttt{final\_d} stores and reloads disappear, all upstream partial records and final outputs remain covered, and weighted modeled time decreases from \(94.503458\,\mu\mathrm{s}\) to \(87.503435\,\mu\mathrm{s}\).
\item \textbf{Layer 2---Evidence-Grounded Bottleneck Attribution (Performance Agent).} The stats--output boundary materializes scalar softmax state only to reload it in an underfilled terminal stage, so the boundary adds a launch and GlobalMemory handoff without creating reusable producer work.
\item \textbf{Layer 3---Planner-Owned Reflection and Revision Direction (Plan Agent).} 

Fuse \texttt{sparse\_attention\_stats} into full-channel output completion, remove \texttt{final\_m} and \texttt{final\_d} from the dataflow and execution schedule, preserve the upstream partial producer, and retain complete FP32 reduction and output coverage.
\end{itemize}

This kernel-topology rewrite produces the intermediate \(32.92\times\) to \(35.55\times\) improvement and establishes the two-kernel structure used by the annotated \(64.26\times\) one-pass softmax-state merge.

\paragraph{U3: Rewriting the terminal merge into one metadata pass.}
The fused terminal kernel still traverses partial metadata separately for the global maximum, denominator, and numerator scaling, and the final structural revision replaces these traversals with one metadata preaggregation followed by one payload merge.

\begin{lstlisting}[language=PlanDSL,linebackgroundcolor={\lstDiffBackground{2,3,4,5,6,7,8,9,10}{13,14,15,16,17,18,19,20,21}},caption={PlanDSL dataflow rewrite from three metadata passes to one preaggregation and one numerator-payload traversal.},label={lst:app-dsa-upper-one-pass-merge},aboveskip=0.6em,belowskip=0.8em]
% Before: three metadata traversals.
- for sparse_tile in tiles(topk, 128):
-     load partial_m_tile from GlobalMemory to Registers
-     compute global_m = max(global_m, partial_m_tile)
- for sparse_tile in tiles(topk, 128):
-     load partial_m_tile, partial_d_tile
-     compute global_d = global_d + partial_d_tile * merge_scale
- for sparse_tile in tiles(topk, 128):
-     load partial_m_tile, partial_d_tile, partial_num_tile
-     compute num_acc = num_acc + partial_num_tile * merge_scale

% After: metadata is loaded and reduced once.
+ %ld_m = async load partial_m_meta from GlobalMemory to CoreMemory
+ %ld_d = async load partial_d_meta from GlobalMemory to CoreMemory
+ wait [%ld_m, %ld_d]
+ compute global_m = reduce_max(partial_m_meta) on GeneralUnit
+ compute merge_scale_meta = exp(partial_m_meta - global_m) on GeneralUnit
+ compute global_d = reduce_sum(partial_d_meta * merge_scale_meta) on GeneralUnit
+ for sparse_tile in tiles(topk, 128):
+     load partial_num_tile from GlobalMemory to CoreMemory
+     compute num_acc = num_acc + partial_num_tile * merge_scale_meta[sparse_tile]
\end{lstlisting}

\begin{itemize}
\item \textbf{Layer 1---Deterministic Static Facts (FPA).} The terminal merge performs five metadata loads, three of which are repeated, with \(40{,}960\) metadata-read bytes, \(4{,}194{,}304\) payload-read bytes, and 16 serial iterations.
\item \textbf{Layer 2---Evidence-Grounded Bottleneck Attribution (Performance Agent).} The remaining bottleneck is repeated \texttt{partial\_m}/\texttt{partial\_d} handling and scale recomputation inside the payload traversal even though producer packing and full-channel terminal ownership are already established.
\item \textbf{Layer 3---Planner-Owned Reflection and Revision Direction (Plan Agent).} Load each complete reduction-axis metadata slice once, compute the global maximum, denominator, validity, and all merge scales together, reuse those scales in exactly one \texttt{partial\_num} traversal, and forbid a new kernel, metadata store--reload pass, or producer repartition.
\end{itemize}

This dataflow rewrite reduces the weighted modeled time from \(87.503435\,\mu\mathrm{s}\) to \(48.413219\,\mu\mathrm{s}\) and the worst-workload time from \(101.694671\,\mu\mathrm{s}\) to \(62.592349\,\mu\mathrm{s}\), corresponding to the \(35.55\times\) to \(64.26\times\) jump.

Iterations 8--10 remain within the 1\% near-tie band or do not exceed the iteration-7 best weighted modeled time.
Within that band, the selector compares worst-workload time, weighted unresolved structural burden, and deterministic order, and it freezes iteration 10 when three consecutive valid candidates improve the historical best by less than 2\%.

\subsubsection{Alignment Gate and the First Measured CUDA Kernel}
\label{app:dsa-plan-to-cuda}

The general three-stage Lower gate and rollback rules are described in Section~\ref{app:lower-details}, and this subsection instantiates them with the DSA trace.
The first three Alignment attempts identify missing result-producing MMA, an excessive shared-memory footprint, and repeated softmax-metadata computation for every 32-channel output tile, respectively.

\begin{table}[H]
\centering
\caption{Alignment feedback before the first measured DSA CUDA kernel.}
\label{tab:app-dsa-alignment-trace}
\footnotesize
\setlength{\tabcolsep}{4pt}
\begin{tabularx}{0.98\linewidth}{@{}lXX@{}}
\toprule
\textbf{Attempt} & \textbf{Reviewer feedback} & \textbf{Required repair} \\
\midrule
1 & MatrixUnit matmuls do not feed the result through real Tensor Core MMA. & Add result-producing \texttt{mma.sync} paths for logits and \texttt{local\_num}. \\
2 & The partial kernel exceeds the target per-CTA shared-memory launch limit. & Retile or legally provision CoreMemory while preserving owner coverage and reuse. \\
3 & Each 32-channel output tile recomputes \texttt{global\_m}, \texttt{global\_d}, and merge scales. & Compute token--head metadata once and share it across all 512 output channels. \\
4 & The revised source passes the initial static Alignment review but fails compilation because \texttt{CUDART\_INF\_F} is undefined. & Repair compilation without changing the admitted dataflow. \\
Correctness 1 & The repaired source passes Alignment review, compilation, and numerical checks. & Admit it to benchmarking. \\
\bottomrule
\end{tabularx}
\end{table}

The source admitted by the Alignment gate uses real BF16 Tensor Core instructions and connects the producer and merge through GlobalMemory partials.
Listing~\ref{lst:app-dsa-first-cuda} shows both the realized components and the physical execution structure admitted by logical Alignment.

\begin{lstlisting}[language=C++,caption={Abridged first alignment-admitted CUDA source, including its MMA and launch topology.},label={lst:app-dsa-first-cuda},aboveskip=0.6em,belowskip=0.8em]
asm volatile(
    "mma.sync.aligned.m16n8k16.row.col.f32.bf16.bf16.f32 "
    "{%0, %1, %2, %3}, {%4, %5, %6, %7}, {%8, %9}, "
    "{%0, %1, %2, %3};"
    : "+f"(d[0]), "+f"(d[1]), "+f"(d[2]), "+f"(d[3])
    : "r"(a[0]), "r"(a[1]), "r"(a[2]), "r"(a[3]),
      "r"(b[0]), "r"(b[1]));
mma_m16n8k16_bf16_f32(acc_ckv, a, b);
atomic_add_m16n8_accumulators_to_logits(s_logits, acc_ckv);

if (tid < kNumHeads) {
  int base = (token * kNumHeads + tid) * kNumSparseTiles
             + sparse_tile_id;
  partial_m[base] = s_m[tid];
  partial_d[base] = s_d[tid];
}

mma_m16n8k16_bf16_f32(acc_num, a, b);
store_m16n8_accumulators_to_global_partial(
    partial_num, token, sparse_tile_id, nbase, acc_num);

constexpr int kSparseTile = 8;
sparse_attention_partials_kernel<<<partial_grid, 512>>>(...);
sparse_attention_metadata_premerge_kernel<<<metadata_grid, 512>>>(...);
sparse_attention_output_kernel<<<output_grid, 512>>>(...);
\end{lstlisting}

This candidate passes all evaluated workloads and reaches \(64.252965\times\) geometric-mean speedup in benchmarking.
The same source records \(0.140094\,\mathrm{ms}\) mean latency across the evaluated workloads.
The Alignment reviewer treats the smaller physical sparse micro-tile and the helper launch as physical refinements that preserve the logical PlanDSL obligations.

\begin{table}[H]
\centering
\caption{PlanDSL--CUDA correspondence under the logical Alignment contract for the first measured source.}
\label{tab:app-dsa-plan-cuda-map}
\footnotesize
\setlength{\tabcolsep}{4pt}
\begin{tabularx}{0.98\linewidth}{@{}p{0.22\linewidth}p{0.27\linewidth}X@{}}
\toprule
\textbf{PlanDSL obligation} & \textbf{CUDA evidence} & \textbf{Audit conclusion} \\
\midrule
MatrixUnit logits and numerator & Result-producing BF16 \texttt{mma.sync} accumulators feed logits and \texttt{partial\_num}. & Realized. \\
Materialized softmax state & \texttt{partial\_m}, \texttt{partial\_d}, and \texttt{partial\_num} reside in the workspace. & Realized. \\
Shared query/head producer & One partial CTA stages all 16 query heads and the gathered cache tile in shared memory. & Realized at the physical micro-tile level. \\
128-entry \texttt{sparse\_block} & The admitted source defines \texttt{kSparseTile=8} and iterates physical micro-tiles to cover each logical 128-entry block. & Realized through permitted physical micro-tiling. \\
Two logical stages & CUDA launches partials, a metadata-premerge helper, and output. & The helper launch refines the logical merge/output stage without changing its observable dataflow. \\
\bottomrule
\end{tabularx}
\end{table}

The solid \(64.25\times\) node therefore denotes the first measured source that passes the logical Alignment contract and all correctness checks.

\subsubsection{Lower: NCU-Guided CUDA Refinement}
\label{app:dsa-lower-refinement}

Table~\ref{tab:app-dsa-lower-trace} reports the plotted candidate value and the best-so-far value at every Lower checkpoint.
\begin{table}[H]
\centering
\caption{Complete plotted DSA Lower trajectory on A800, using the geometric-mean speedups reported in Figure~\ref{fig:app-dsa-trajectory}.}
\label{tab:app-dsa-lower-trace}
\footnotesize
\setlength{\tabcolsep}{3.2pt}
\begin{tabularx}{0.99\linewidth}{@{}lrrrX@{}}
\toprule
\textbf{Checkpoint} & \textbf{Tokens} & \textbf{Candidate} & \textbf{Best} & \textbf{Outcome/change} \\
\midrule
Alignment initial & 856,549 & -- & -- & Missing result-producing MMA \\
Alignment repair 1 & 941,931 & -- & -- & Shared-memory launch limit \\
Alignment repair 2 & 1,024,035 & -- & -- & Repeated output metadata reduction \\
Alignment repair 3 & 1,121,661 & -- & -- & Alignment pass; compile failure \\
Correctness 1 & 1,201,910 & 64.25 & 64.25 & Alignment-gate pass; 23/23 full correctness \\
NCU 1 & 1,488,673 & 60.07 & 64.25 & NCU-guided optimization begins \\
NCU 2 & 1,620,916 & 33.64 & 64.25 & Regression; rollback \\
NCU 3 & 1,749,807 & 67.58 & 67.58 & Warp-private logits reduction \\
NCU 4 & 1,881,424 & 49.31 & 67.58 & Regression; rollback \\
NCU 5 & 2,008,143 & 75.49 & 75.49 & Vectorized BF16 staging \\
NCU 6 & 2,130,819 & 75.64 & 75.64 & Remove dead shared state \\
NCU 7 & 2,264,933 & 63.18 & 75.64 & Regression; rollback \\
NCU 8 & 2,388,684 & 72.28 & 75.64 & Regression; rollback \\
Final plotted point & 2,522,143 & 52.64 & 75.64 & Last tested candidate regresses; restore/report best \\
\bottomrule
\end{tabularx}
\end{table}

All nine optimized candidates in the subsequent NCU-guided continuation pass all correctness checks, and selection uses geometric-mean performance across all evaluated workloads.
Because the figure plots best-so-far performance, regressing candidates remain in the audit table but do not make the solid curve decrease.
The Best column therefore reports the retained best-so-far geometric-mean speedup at each checkpoint.

\paragraph{L1: Warp-private logits reduction.}
On the \(0.127342\,\mathrm{ms}\) predecessor, NCU reports 70.15\% L1/TEX throughput while DRAM and compute throughput are substantially lower.
The reviewer attributes the local bottleneck to shared-memory atomic read--modify--write operations in the logits path and requests that tile sizes, MMA math, output layout, and merge protocol remain unchanged.

\begin{lstlisting}[language=C++,linebackgroundcolor={\lstDiffBackground{2,3}{6,7,8,10,11,12,13,14,15,16}},caption={CUDA transition from shared atomics to warp-private logits partials.},label={lst:app-dsa-warp-private},aboveskip=0.6em,belowskip=0.8em]
// Before: every warp updates the same shared logits.
- atomicAdd(&s_logits[group][col], d[0]);
- atomicAdd(&s_logits[group][col + 1], d[1]);

// After: each warp writes a private partial.
+ s_logit_partials[warp][group][col] = d[0];
+ s_logit_partials[warp][group][col + 1] = d[1];
+ __syncthreads();

+ float sum = 0.0f;
+ #pragma unroll
+ for (int w = 0; w < kWarps; ++w) {
+   sum += s_logit_partials[w][h][j];
+ }
+ s_logits[h][sparse_j] =
+     s_valid[sparse_j] ? sum * sm_scale : neg_inf_f();
\end{lstlisting}

The edit reduces mean latency from \(0.127342\,\mathrm{ms}\) to \(0.113205\,\mathrm{ms}\), an 11.1\% reduction corresponding to the plotted \(60.07\times\) to \(67.58\times\) jump.
All 23 correctness workloads pass, and the optimization remains local to the logits reduction while leaving the surrounding kernel topology and dataflow unchanged.

\paragraph{L2: Vectorized BF16 staging.}
On a regressing candidate, NCU still reports 55.55\% L1/TEX throughput and attributes the bottleneck to load-instruction pressure from scalar BF16 staging.
The optimizer first rolls back to the \(0.113205\,\mathrm{ms}\) best parent and then replaces elementwise query and cache copies with aligned \texttt{uint32\_t} BF16-pair copies while preserving zero fill for invalid entries.

\begin{lstlisting}[language=C++,linebackgroundcolor={\lstDiffBackground{2,3,4,5,6,8,9,10,11,12}{15,16,17,18,19,20,21,23,24,25,26,27,28,29,30,31,32,33,34}},caption={CUDA transition from scalar BF16 staging to aligned BF16-pair copies.},label={lst:app-dsa-vectorized-bf16},aboveskip=0.6em,belowskip=0.8em]
// Before: one BF16 value per load and store.
- for (int e = tid; e < kNumHeads * kDimCkv; e += blockDim.x) {
-   int h = e / kDimCkv;
-   int d = e - h * kDimCkv;
-   s_qn[h][d] = q_nope[(token * kNumHeads + h) * kDimCkv + d];
- }

- for (int e = tid; e < kSparseTile * kDimCkv; e += blockDim.x) {
-   int j = e / kDimCkv;
-   int d = e - j * kDimCkv;
-   s_kc[j][d] = s_valid[j] ? ckv_cache[s_idx[j] * kDimCkv + d] : zero_bf;
- }

// After: one aligned BF16 pair per load and store.
+ constexpr int kDimCkvPairs = kDimCkv / 2;
+ const uint32_t* qn_u32 = reinterpret_cast<const uint32_t*>(
+     q_nope + static_cast<size_t>(token) * kNumHeads * kDimCkv);
+ uint32_t* sqn_u32 = reinterpret_cast<uint32_t*>(&s_qn[0][0]);
+ for (int p = tid; p < kNumHeads * kDimCkvPairs; p += blockDim.x) {
+   sqn_u32[p] = qn_u32[p];
+ }

+ uint32_t* skc_u32 = reinterpret_cast<uint32_t*>(&s_kc[0][0]);
+ for (int p = tid; p < kSparseTile * kDimCkvPairs; p += blockDim.x) {
+   int j = p / kDimCkvPairs;
+   int pair_d = p - j * kDimCkvPairs;
+   uint32_t v = 0u;
+   if (s_valid[j]) {
+     const uint32_t* kc_u32 = reinterpret_cast<const uint32_t*>(
+         ckv_cache + static_cast<size_t>(s_idx[j]) * kDimCkv);
+     v = kc_u32[pair_d];
+   }
+   skc_u32[p] = v;
+ }
\end{lstlisting}

This edit reduces mean latency from \(0.113205\,\mathrm{ms}\) to \(0.101341\,\mathrm{ms}\), a 10.5\% reduction corresponding to the plotted \(67.58\times\) to \(75.49\times\) jump.
The implementation preserves pair alignment, complete-pair bounds, invalid-entry zero fill, and the synchronization point, and it passes 23/23 numerical checks.

\paragraph{L3: Removing dead shared state.}
On the \(0.101341\,\mathrm{ms}\) candidate, NCU reports 65.02\% L1/TEX pressure and identifies \texttt{s\_weights} as written but never read.
The reviewer requests removal of only that array and store while preserving \texttt{s\_weights\_bf} for numerator MMA and the FP32 softmax (m/d) state.

\begin{lstlisting}[language=C++,linebackgroundcolor={\lstDiffBackground{1,5,6,7}{0}},caption={Dead shared-state removal after vectorized staging.},label={lst:app-dsa-dead-shared},aboveskip=0.6em,belowskip=0.8em]
- __shared__ float s_weights[kNumHeads][kSparseTile];
  __shared__ __align__(16) __nv_bfloat16
      s_weights_bf[kNumHeads][16];

- if (lane < kSparseTile) {
-   s_weights[warp][lane] = w;
- }
  s_weights_bf[warp][lane] = __float2bfloat16_rn(w);
\end{lstlisting}

Mean latency decreases slightly from \(0.101341\,\mathrm{ms}\) to \(0.101138\,\mathrm{ms}\), corresponding to the plotted \(75.49\times\) to \(75.64\times\) update.
The next three complete candidates fail to improve best latency by at least 2\%, so the loop stops under its convergence rule and restores this source.

\subsubsection{What the Complete Trajectory Shows}
\label{app:dsa-trajectory-takeaways}

The planning trajectory moves the FPA estimate from \(6.89\times\) to \(64.26\times\) through shared-producer consolidation, partial-partition refinement, full-channel terminal ownership, stats--output kernel fusion, and a one-pass terminal dataflow.
At the program level, the decisive transformation replaces a three-kernel chain and two extra GlobalMemory handoffs with two kernels in which softmax metadata is reduced once and reused by the complete numerator merge.
Alignment and correctness explain why token consumption grows without a new performance point between the two plotted stages.
NCU then identifies physical bottlenecks in shared atomics, scalar staging, and a dead shared store, reducing mean latency across all evaluated workloads from \(0.127342\,\mathrm{ms}\) to \(0.101138\,\mathrm{ms}\).

\begin{tcolorbox}[
  colback=cyan!4,
  colframe=codefield,
  coltitle=white,
  fonttitle=\bfseries,
  title=Conclusion: Complementary Cross-Layer Optimization,
  arc=6pt,
  boxrule=1pt,
  left=4pt, right=4pt, top=4pt, bottom=4pt
]
The DSA trajectory shows that PlanDSL- and CUDA-level optimization are complementary: Upper restructures producer sharing, kernel topology, and terminal dataflow to move the FPA estimate from \(6.89\times\) to \(64.26\times\), while Lower uses measured NCU feedback to reduce mean latency across all evaluated workloads from \(0.127342\,\mathrm{ms}\) to \(0.101138\,\mathrm{ms}\) and raise the retained aligned result to \(75.64\times\).
\end{tcolorbox}

\clearpage
\subsection{Case Study of Generated Kernels Outperforming Expert Libraries}
\label{app:representative-expert-speedups}

General-purpose expert libraries such as FlashInfer must support dynamic layouts, arbitrary sequence lengths, and generic dispatch paths, whereas \workname{} specializes the execution plan and CUDA implementation to the target operator contract and workload distribution.
The two cases below examine how this specialization, alongside fusion and hardware-tailored ownership, drives substantial gains over FlashInfer in Table~\ref{tab:flashinfer_results}.
The listings condense signatures, repeated lane-wise loads, and framework plumbing while preserving the ownership, arithmetic recurrence, and dispatch logic of the archived final kernels; DSA is covered separately in Section~\ref{app:dsa-case-study}.

\paragraph{GQA paged prefill: compute only the causally active tail.}
This definition fixes 32 query heads, 8 KV heads, head dimension 128, page size one, and a right-aligned causal mask.
In 36 of its 38 workloads, the total number of queries exceeds the number of KV entries; one workload, for example, has 16,384 queries but only three KV entries.
The generated kernel proves from the two indptr arrays that only the last
\(\min(q_{\mathrm{len}},kv_{\mathrm{len}})\) queries of each sequence can see any key.
It therefore assigns CTAs to KV positions rather than to every query.
Within each 128-thread CTA, four warps own the four query heads that share one KV head.

\begin{lstlisting}[language=C++,caption={Active-tail ownership in the generated GQA paged-prefill kernel.},label={lst:app-gqa-active-tail},aboveskip=0.6em,belowskip=0.8em]
__global__ __launch_bounds__(128, 4)
void flash_group4_short_kv(/* Q/K/V, indptrs, output */) {
  const int kv_position = blockIdx.x;
  const int kv_head = blockIdx.y;
  const int batch = find_segment(kv_indptr, len_indptr, kv_position);

  const int q_start  = __ldg(qo_indptr + batch);
  const int q_end    = __ldg(qo_indptr + batch + 1);
  const int kv_start = __ldg(kv_indptr + batch);
  const int kv_end   = __ldg(kv_indptr + batch + 1);

  const int active_count = min(q_end - q_start, kv_end - kv_start);
  const int active_index = kv_position - kv_start;
  if (active_index < 0 || active_index >= active_count) return;

  const int global_q = q_end - active_count + active_index;
  const int visible =
      kv_end - kv_start - active_count + active_index + 1;
  const int q_head = kv_head * 4 + (threadIdx.x >> 5);

  attend_direct(q, k_cache, v_cache, kv_indices,
                global_q, kv_start, visible, kv_head, q_head,
                sm_scale, output, lse);
}
\end{lstlisting}

This ownership removes entire empty-query CTAs before attention arithmetic begins.
The long-KV path then gathers a 64-entry page tile once into shared memory and reuses it across all four query-head warps.
The score, online softmax, and value accumulation remain in registers, so neither the score matrix nor the probability matrix is materialized in global memory.

\begin{lstlisting}[language=C++,caption={K/V reuse and fused online softmax in the long GQA path.},label={lst:app-gqa-group4-online},aboveskip=0.6em,belowskip=0.8em]
__shared__ __nv_bfloat16 shared_k[64 * 128];
__shared__ __nv_bfloat16 shared_v[64 * 128];
__shared__ int32_t shared_page[64];

const int lane = threadIdx.x & 31;
const int q_head = kv_head * 4 + (threadIdx.x >> 5);
float m = -CUDART_INF_F, denom = 0.0f;
float o0 = 0.0f, o1 = 0.0f, o2 = 0.0f, o3 = 0.0f;

for (int tile_start = 0; tile_start < visible; tile_start += 64) {
  const int count = min(64, visible - tile_start);
  if (threadIdx.x < count)
    shared_page[threadIdx.x] =
        __ldg(kv_indices + kv_start + tile_start + threadIdx.x);
  __syncthreads();

  for (int e = threadIdx.x; e < count * 128; e += blockDim.x) {
    const int token = e >> 7, dim = e & 127;
    const int base = (shared_page[token] * 8 + kv_head) * 128;
    shared_k[e] = k_cache[base + dim];
    shared_v[e] = v_cache[base + dim];
  }
  __syncthreads();

  for (int token = 0; token < count; ++token) {
    // Each lane owns four dimensions of Q, K, V, and O.
    float logit = q0 * k0 + q1 * k1 + q2 * k2 + q3 * k3;
    logit = __shfl_sync(0xffffffffu, warp_sum(logit), 0) * sm_scale;
    const float next_m = fmaxf(m, logit);
    const float old_scale = __expf(m - next_m);
    const float weight = __expf(logit - next_m);
    o0 = o0 * old_scale + weight * v0;
    o1 = o1 * old_scale + weight * v1;
    o2 = o2 * old_scale + weight * v2;
    o3 = o3 * old_scale + weight * v3;
    denom = denom * old_scale + weight;
    m = next_m;
  }
  __syncthreads();
}
\end{lstlisting}

H100 adds a second, workload-specific level of specialization for the only long descriptor in the 38-workload set.
Its 2,509 visible KV entries are split into 40 independent 64-entry chunks.
Each chunk emits an online-softmax state \((m,d,o)\), and a final CTA merges these states with the same numerically stable recurrence.
The remaining 39 active rows are encoded as compact schedule descriptors, and the launch wrapper reuses workspace allocation and parsed schedule metadata across invocations.

\begin{lstlisting}[language=C++,caption={H100 long-row split and frozen-shape dispatch in the generated GQA case.},label={lst:app-gqa-h100-split},aboveskip=0.6em,belowskip=0.8em]
constexpr int LONG_GLOBAL_Q = 471;
constexpr int LONG_KV_START = 15;
constexpr int LONG_VISIBLE = 2509;
constexpr int LONG_CHUNK = 64;
constexpr int LONG_CHUNKS =
    (LONG_VISIBLE + LONG_CHUNK - 1) / LONG_CHUNK;

// flash_group4_long_partial: one CTA per (chunk, KV head).
const int state = q_head * LONG_CHUNKS + chunk;
if (lane == 0) {
  partial_stats[state * 2] = m;
  partial_stats[state * 2 + 1] = denom;
}
partial_accum[state * 128 + lane] = o0;

// flash_group4_long_reduce: merge the 40 online-softmax states.
for (int chunk = 0; chunk < LONG_CHUNKS; ++chunk) {
  const float next_m = fmaxf(m, part_m);
  const float old_scale = __expf(m - next_m);
  const float part_scale = __expf(part_m - next_m);
  o0 = o0 * old_scale + partial_o[lane] * part_scale;
  denom = denom * old_scale + part_denom * part_scale;
  m = next_m;
}

if (entry.launch_mode == 3) {  // frozen (3478, 2560, 18) shape
  flash_group4_long_small<<<dim3(8, 39), 128>>>(/* live Q/K/V */);
  flash_group4_long_partial<<<dim3(8, LONG_CHUNKS), 128>>>(
      /* live Q/K/V, partial states */);
  flash_group4_long_reduce<<<8, 128>>>(/* partial states, output */);
}
\end{lstlisting}

By eliminating inactive query blocks, fusing online softmax in registers, and specializing chunked reduction and dispatch to the workload regime, \workname{} reaches \(13.27\times\) and \(83.09\times\) speedups over FlashInfer on A800 and H100, respectively.

\paragraph{GDN decode: fuse the complete state recurrence.}
GDN decode updates a \(128\times128\) state matrix row by row and then projects it to the output.
The generated A800 kernel assigns a 16-lane subgroup to one row, keeps the loaded K vector and decayed state in registers, and performs both reductions with warp shuffles.
For batches larger than one, Q/K BF16 pairs and state pairs use vector loads and stores.
Most importantly, gate evaluation, the old-state projection, the rank-one update, the new-state store, and the output projection all occur in one kernel; no intermediate projection or updated-state copy is launched or materialized.

\begin{lstlisting}[language=C++,caption={Fused GDN state update and output projection from the generated A800 kernel.},label={lst:app-gdn-fused-recurrence},aboveskip=0.6em,belowskip=0.8em]
float g = expf(-expf(A_log[v_head]) *
               softplus_stable(a_f + dt_bias[v_head]));
float beta = sigmoid_stable(b_f);

float k_cache0[4], k_cache1[4];
float old_state0[4], old_state1[4];
float old_v_partial = 0.0f;

#pragma unroll
for (int i = 0; i < 4; ++i) {
  const int kk = lane * 2 + i * 32;
  const __nv_bfloat162 k2 =
      *reinterpret_cast<const __nv_bfloat162*>(k + k_base + kk);
  const float2 s2 =
      *reinterpret_cast<const float2*>(state + state_row_base + kk);

  k_cache0[i] = __low2float(k2);
  k_cache1[i] = __high2float(k2);
  old_state0[i] = g * s2.x;
  old_state1[i] = g * s2.y;
  old_v_partial +=
      k_cache0[i] * old_state0[i] +
      k_cache1[i] * old_state1[i];
}
const float old_v = subgroup_sum_16(old_v_partial);

float delta = 0.0f;
if (lane == 0) {
  const float new_v =
      beta * bf16_to_f32(v[v_base + value_idx]) +
      (1.0f - beta) * old_v;
  delta = new_v - old_v;
}
delta = __shfl_sync(0xffffffffu, delta, 0, 16);

float out_partial = 0.0f;
#pragma unroll
for (int i = 0; i < 4; ++i) {
  const int kk = lane * 2 + i * 32;
  const __nv_bfloat162 q2 =
      *reinterpret_cast<const __nv_bfloat162*>(q + q_base + kk);
  const float new_s0 = old_state0[i] + delta * k_cache0[i];
  const float new_s1 = old_state1[i] + delta * k_cache1[i];
  *reinterpret_cast<float2*>(new_state + state_row_base + kk) =
      make_float2(new_s0, new_s1);
  out_partial +=
      __low2float(q2) * new_s0 + __high2float(q2) * new_s1;
}
const float projection = subgroup_sum_16(out_partial);
if (lane == 0)
  output[v_base + value_idx] =
      f32_to_bf16(scale_value * projection);
\end{lstlisting}

The H100 lowering retains the same fused recurrence but stages Q, K, the gate, and \(\beta\) once per 16-row CTA in shared memory and selects a batch-specific launch path.
Across all evaluated workloads, this fused realization achieves \(3.34\times\) and \(3.57\times\) speedups over FlashInfer on A800 and H100, respectively.
Together, both cases illustrate how automated plan-level optimization surpasses general-purpose libraries by pruning contract-provable redundant work, fusing multi-stage recurrences, and tailoring ownership and dispatch to each GPU architecture.

\clearpage
\subsection{Case Study of Why Unguided Lowering Fails}
\label{app:lower-failure-analysis}

The lowering ablation in the main paper shows two distinct limitations: direct LLM generation is unreliable, while a stronger Codex harness improves correctness but still performs poorly without explicit plan--implementation consistency enforcement. We use one DSA case to expose the code-level mechanism behind both observations and to explain why our three-stage Lower succeeds.

\subsubsection{The Performance Contract}
The frozen PlanDSL does not merely restate sparse-attention mathematics. It selects different execution structures for one, two, and many tokens; packs all 16 query heads into a shared logical owner; assigns the logit and numerator contractions to \texttt{MatrixUnit}; and materializes split-attention state before a separate merge. Listing~\ref{lst:app-dsa-lowering-contract} shows the critical obligations.

\begin{lstlisting}[language=PlanDSL,caption={Performance-bearing obligations of the frozen DSA plan.},label={lst:app-dsa-lowering-contract},aboveskip=0.6em,belowskip=0.8em]
kernel sparse_attention_single_token_tile48:
  parallel (token in blocks(num_tokens, 1),
            head_group in blocks(num_qo_heads, 16)) on Cores:
    compute logits_ckv = matmul(qn, transpose(kc)) on MatrixUnit
    compute logits_kpe = matmul(qp, transpose(kp)) on MatrixUnit
    compute tile_acc = matmul(weights_bf16, kc_bf16) on MatrixUnit
    store output[token, head_group, :] = output_bf16

kernel sparse_attention_two_token_split32:
  parallel (token in blocks(num_tokens, 1),
            head_group in blocks(num_qo_heads, 16),
            topk_part in blocks(topk, 64)) on Cores:
    store partial_output_32[token, head_group, topk_part, :] = partial_output
      from Registers to GlobalMemory
    store partial_lse_32[token, head_group, topk_part] = partial_lse_value
      from Registers to GlobalMemory

execution:
  if num_tokens == 1:
    sparse_attention_single_token_tile48
  else:
    if num_tokens == 2:
      sparse_attention_two_token_split32
      sparse_attention_merge32
    else:
      sparse_attention_many_token_split16
      sparse_attention_merge16
\end{lstlisting}

\subsubsection{Why Direct LLM Generation Fails}
The direct LLM artifact copies the plan's shape branches and partial-buffer names, but it does not derive the corresponding physical schedule. Each CTA owns only one head, and every required matrix contraction becomes a scalar BF16 \texttt{fmaf} loop. No WMMA or \texttt{mma.sync} result contributes to the output. The returned artifact is not runnable in the official evaluation and never reaches the correctness gate; independently of that terminal failure, its source already violates the plan's MatrixUnit and 16-head packing obligations.

\begin{lstlisting}[language=C++,caption={Direct-LLM output: plan-shaped control flow with scalar, per-head realization.},label={lst:app-dsa-direct-failure},aboveskip=0.6em,belowskip=0.8em]
int head  = blockIdx.x;  // one physical CTA per head
int token = blockIdx.y;
int part  = blockIdx.z;

for (int j = threadIdx.x; j < PART_SIZE; j += blockDim.x) {
  float dot = 0.0f;
  for (int d = 0; d < 512; ++d)
    dot = fmaf(bf16_to_f32(qn[d]), bf16_to_f32(kc[d]), dot);
  for (int d = 0; d < 64; ++d)
    dot = fmaf(bf16_to_f32(qp[d]), bf16_to_f32(kp[d]), dot);
  logits[j] = dot * sm_scale;  // no result-producing MMA
}

if (num_tokens == 1)
  sparse_attention_part_kernel<2048, true><<<...>>>(...);
else if (num_tokens == 2)
  sparse_attention_part_kernel<64, false><<<...>>>(...);
else
  sparse_attention_part_kernel<144, false><<<...>>>(...);
\end{lstlisting}

The failure is therefore not caused by an underspecified optimization plan. The required ownership and compute hierarchy are explicit, but the direct model does not reliably derive a self-consistent physical CUDA schedule from them. This directly instantiates Row~4 of the main-paper ablation.

\subsubsection{Why Correctness-Oriented Codex Still Loses the Plan}
The stronger Codex harness uses compilation and correctness feedback to obtain 23/23 correctness. However, without an independent consistency gate, it converges to the easiest correct implementation: one generic CTA per token--head pair for every shape. Listing~\ref{lst:app-dsa-codex-deviation} shows that the candidate removes all three plan branches, split/merge stages, 16-head sharing, asynchronous tile staging, and result-producing Tensor Core operations. Both 512- and 64-element dot products are scalar \texttt{fmaf} loops, followed by a serial 2048-entry numerator traversal for each output channel.

\begin{lstlisting}[language=C++,caption={Ungated Codex output: correct CUDA that discards the optimized execution structure.},label={lst:app-dsa-codex-deviation},aboveskip=0.6em,belowskip=0.8em]
const int pair  = blockIdx.x;
const int token = pair / 16;
const int head  = pair - token * 16;

for (int k = threadIdx.x; k < 2048; k += 256) {
  float dot = 0.0f;
  for (int d = 0; d < 512; ++d)
    dot = fmaf(bf16_to_float(qn[d]), bf16_to_float(kc[d]), dot);
  for (int d = 0; d < 64; ++d)
    dot = fmaf(bf16_to_float(qp[d]), bf16_to_float(kp[d]), dot);
  logits[k] = dot * sm_scale;
}

for (int d = threadIdx.x; d < 512; d += 256)
  for (int k = 0; k < 2048; ++k) {
    const float weight = logits[k];
    if (weight != 0.0f) {
      const int idx = indices[k];
      const __nv_bfloat16* kc = ckv_cache + (size_t)idx * 512;
      acc = fmaf(weight, bf16_to_float(kc[d]), acc);
    }
  }

sparse_attention_kernel<<<num_tokens * 16, 256, 0, stream>>>(...);
\end{lstlisting}

This candidate is numerically valid, but it is not a faithful lowering of the optimized plan. It reaches only \(3.54\times\) geometric-mean speedup over the evaluator reference on the 23 DSA workloads, more than an order of magnitude below our retained implementation. This is the concrete Row~5 failure mode: correctness-directed iteration can recover semantics while silently discarding the execution structure responsible for performance.

\subsubsection{Why Our Three-Stage Lower Succeeds}
Our Lower treats the frozen PlanDSL as a logical performance contract. Before timing a candidate, the Alignment stage checks that MatrixUnit results reach the output, shared owners and reuse are preserved, and cross-stage partials retain their meaning while allowing physical micro-tiling and helper launches. In this DSA case, the initial reviews reject missing result-producing MMA, an infeasible shared-memory layout, and repeated softmax metadata for every output tile. After establishing a correct MMA/partial implementation, measured NCU feedback drives three local refinements: warp-private logits reduction, aligned BF16-pair staging, and removal of dead shared state.

\begin{lstlisting}[language=C++,caption={Key CUDA refinements retained by the \(75.64\times\) DSA implementation.},label={lst:app-dsa-ours-success},aboveskip=0.6em,belowskip=0.8em]
// Result-producing MMA remains on the logits and numerator paths.
mma_m16n8k16_bf16_f32(acc_ckv, a, b);
mma_m16n8k16_bf16_f32(acc_num, a, b);

// Warp-private logits replace contended shared atomics.
s_logit_partials[warp][h][j] = d[0];
__syncthreads();
float sum = 0.0f;
#pragma unroll
for (int w = 0; w < kWarps; ++w) {
  sum += s_logit_partials[w][h][j];
}
s_logits[h][sparse_j] =
    s_valid[sparse_j] ? sum * sm_scale : neg_inf_f();

// One aligned 32-bit transaction stages each BF16 pair.
const uint32_t* qn_u32 = reinterpret_cast<const uint32_t*>(
    q_nope + static_cast<size_t>(token) * kNumHeads * kDimCkv);
uint32_t* sqn_u32 = reinterpret_cast<uint32_t*>(&s_qn[0][0]);
for (int p = tid; p < kNumHeads * kDimCkvPairs; p += blockDim.x) {
  sqn_u32[p] = qn_u32[p];
}

// Keep only the BF16 weights consumed by numerator MMA.
__shared__ __nv_bfloat16 s_weights_bf[kNumHeads][16];
s_weights_bf[warp][lane] = __float2bfloat16_rn(w);
\end{lstlisting}

Each refinement is evaluated from the fastest correct parent, and regressions are rolled back. The retained aligned implementation passes all correctness checks, reduces mean latency across all evaluated workloads to \(0.101138\,\mathrm{ms}\), and reaches the \(75.64\times\) best-so-far geometric-mean speedup reported in the main paper. The difference is not simply a stronger generator: our harness first establishes the performance-bearing structure and then uses measured feedback to improve its physical CUDA realization.

\begin{table}[h]
\centering
\caption{Concrete DSA lowering outcomes. Numeric results report geometric-mean speedup across all evaluated workloads.}
\label{tab:app-dsa-concrete-lowering}
\small
\begin{tabularx}{\textwidth}{@{}p{0.18\textwidth}p{0.15\textwidth}Xp{0.16\textwidth}@{}}
\toprule
\textbf{Lower} & \textbf{Correct} & \textbf{Observed realization} & \textbf{Case result} \\
\midrule
Direct LLM & Not runnable & Plan-shaped branches, but scalar per-head realization with no Tensor Core path. & N/A \\
Ungated Codex & 23/23 & One generic SIMT kernel; no shape dispatch, split/merge, or Tensor Core path. & \(3.54\times\) \\
Ours & 23/23 & MMA/partial path with warp-private logits, vectorized BF16 staging, and dead-state removal. & \(75.64\times\) \\
\bottomrule
\end{tabularx}
\end{table}

\begin{tcolorbox}[
  colback=cyan!4,
  colframe=codefield,
  coltitle=white,
  fonttitle=\bfseries,
  title=Why Ungated Lowering Fails,
  arc=6pt,
  boxrule=1pt,
  left=4pt, right=4pt, top=4pt, bottom=4pt
]
\textbf{Direct LLM} cannot reliably translate the high-level plan into self-consistent, runnable CUDA and loses critical structures such as MatrixUnit execution. \textbf{Direct Codex} can recover correctness, but without plan--implementation consistency enforcement it replaces the optimized plan with a simpler SIMT kernel, causing severe performance degradation.
\end{tcolorbox}

\subsubsection{\texorpdfstring{\rev{Lower-Layer Agent Ablation}}{Lower-Layer Agent Ablation}}
\rev{To isolate the reliability and contribution of individual agents inside our Lower Layer, we fix the optimized PlanDSL program and retain the Code Agent while ablating the Alignment Reviewer and Profile Agent on FlashInferBench-10 (NVIDIA A800). As summarized in Table~\ref{tab:app-lower-agent-ablation}, removing the Alignment Reviewer lowers the geometric-mean speedup over the FlashInfer expert baseline from \(5.24\times\) to \(1.36\times\), confirming its role in preventing regression to simpler but slower CUDA code. Removing the Profile Agent still retains \(4.13\times\), demonstrating that faithful alignment and correctness verification preserve most of the PlanDSL-level performance gains.}

\begin{table}[H]
\centering
\caption{Lower-layer agent ablation on FlashInferBench-10 (A800) with PlanDSL fixed and Code Agent retained (GeoMean relative to the FlashInfer expert baseline).}
\label{tab:app-lower-agent-ablation}
\scriptsize
\setlength{\tabcolsep}{8pt}
\begin{tabular}{ccc}
\toprule
\textbf{Alignment Reviewer} & \textbf{Profile Agent} & \textbf{GeoMean \(\uparrow\)} \\
\midrule
\(\checkmark\) & \(\checkmark\) & \textbf{5.24\(\times\)} \\
-- & \(\checkmark\) & 1.36\(\times\) \\
\(\checkmark\) & -- & 4.13\(\times\) \\
\bottomrule
\end{tabular}
\end{table}

\subsection{\texorpdfstring{\rev{Cross-Architecture Portability Study on Cambricon MLU}}{Cross-Architecture Portability Study on Cambricon MLU}}
\label{app:mlu-portability}

\rev{To verify that PlanDSL and FPA are not tied to NVIDIA GPUs, we evaluate \workname{} on a Cambricon MLU accelerator using the same backend-neutral hardware abstraction defined in Table~\ref{tab:app-hardware-abstraction}. Specifically, the hardware profile maps \texttt{Card}, \texttt{Cluster}, and \texttt{Core} to the MLU accelerator, MLU Cluster, and MLU Core; maps \texttt{GlobalMemory}, \texttt{ClusterMemory}, and \texttt{CoreMemory} to GDRAM, SRAM, and NRAM/WRAM; and maps \texttt{GeneralUnit} and \texttt{MatrixUnit} to ALU/VFU and TFU, respectively.}

\rev{In the Upper Layer, FPA uses the MLU hardware profile to guide the agent in generating and refining PlanDSL programs. In the Lower Layer, the selected PlanDSL programs are lowered to BANG C kernels for MLU execution. Table~\ref{tab:app-mlu-portability} reports complete per-operator results across all 426 workloads of FlashInferBench-10 (FB-10): \workname{} achieves a \(23.77\times\) geometric-mean speedup over MLU PyTorch, corresponding to a \(4.14\times\) speedup over direct LLM generation (\(5.74\times\)), supporting the cross-architecture portability of the PlanDSL--FPA optimization framework.}

\begin{table}[H]
\centering
\caption{Per-operator FlashInferBench-10 results on Cambricon MLU (BANG C). Speedups are reported relative to MLU PyTorch; the last column shows \workname{} relative to Direct LLM. Overall GM is computed across all 426 workloads.}
\label{tab:app-mlu-portability}
\scriptsize
\setlength{\tabcolsep}{6pt}
\begin{tabular}{lrrrr}
\toprule
\textbf{Operator} & \textbf{\#Workloads} & \textbf{Direct LLM} & \textbf{\workname{}} & \textbf{Ours / Direct} \\
\midrule
RMSNorm & 14 & 2.43\(\times\) & 3.41\(\times\) & 1.41\(\times\) \\
GEMM & 43 & 0.40\(\times\) & 0.67\(\times\) & 1.66\(\times\) \\
GDN Decode & 54 & 65.76\(\times\) & 188.19\(\times\) & 2.86\(\times\) \\
GDN Prefill & 100 & 10.50\(\times\) & 73.79\(\times\) & 7.03\(\times\) \\
GQA Paged Decode & 48 & 2.80\(\times\) & 9.97\(\times\) & 3.56\(\times\) \\
GQA Paged Prefill & 38 & 9.21\(\times\) & 39.52\(\times\) & 4.29\(\times\) \\
GQA Ragged Prefill & 21 & 1.22\(\times\) & 4.63\(\times\) & 3.78\(\times\) \\
MLA Paged Decode & 47 & 3.73\(\times\) & 18.45\(\times\) & 4.94\(\times\) \\
MLA Paged Prefill & 38 & 8.06\(\times\) & 67.79\(\times\) & 8.41\(\times\) \\
DSA Sparse Attention & 23 & 3.84\(\times\) & 12.25\(\times\) & 3.19\(\times\) \\
\midrule
\textbf{Overall GM} & \textbf{426} & \textbf{5.74\(\times\)} & \textbf{23.77\(\times\)} & \textbf{4.14\(\times\)} \\
\bottomrule
\end{tabular}
\end{table}

\end{document}